\documentclass[11pt,a4paper]{article}
\usepackage[utf8]{inputenc}
\usepackage[T1]{fontenc}
\usepackage{lmodern}
\usepackage{amsmath,amssymb,amsthm,mathtools}
\usepackage{physics}
\usepackage[margin=1in]{geometry}
\usepackage{xcolor}
\usepackage{microtype}
\usepackage{enumitem}
\usepackage{tcolorbox}
\usepackage{tikz}
\usetikzlibrary{arrows.meta,positioning,shapes.geometric,fit,backgrounds,calc,decorations.pathreplacing}
\usepackage{hyperref}
\usepackage{cleveref}

\hypersetup{
    colorlinks=true,
    linkcolor=blue!70!black,
    citecolor=green!50!black,
    urlcolor=blue!80!black
}

\theoremstyle{plain}
\newtheorem{theorem}{Theorem}
\newtheorem{lemma}[theorem]{Lemma}
\newtheorem{proposition}[theorem]{Proposition}
\newtheorem{corollary}[theorem]{Corollary}
\newtheorem{fact}[theorem]{Fact}

\theoremstyle{definition}
\newtheorem{definition}[theorem]{Definition}

\newtcolorbox{takeaway}[1][]{
    colback=blue!5!white,
    colframe=blue!60!black,
    fonttitle=\bfseries,
    title=Key Principle #1,
    boxrule=0.8pt,
    arc=2mm,
    left=6pt, right=6pt, top=4pt, bottom=4pt
}

\newtcolorbox{roadmapbox}[1][]{
    colback=gray!5!white,
    colframe=gray!60!black,
    fonttitle=\bfseries,
    title=#1,
    boxrule=0.8pt,
    arc=2mm,
    left=6pt, right=6pt, top=4pt, bottom=4pt
}

\makeatletter
\newdimen\log@parenheight
\newcommand{\log@parentheses}[2]{\begingroup
  \setbox\z@=\hbox{$\m@th#1#2$}\setbox\tw@=\hbox{$\m@th#1()$}\log@parenheight=\dimexpr\ht\tw@+\dp\tw@\relax
  \ifdim\dimexpr\ht\z@+\dp\z@\relax>1.15\log@parenheight
    \mathopen{\left(\vcenter{\hrule width 0pt height 1.20\log@parenheight}\right.}#2\mathclose{\left.\vcenter{\hrule width 0pt height 1.20\log@parenheight}\right)}\else
    (#2)\fi
  \endgroup
}
\RenewDocumentCommand{\log}{o e{_^} d()}{\logarithm
  \IfValueT{#2}{_{#2}}\IfNoValueTF{#4}{\IfValueT{#3}{^{#3}}\IfValueT{#1}{[#1]}}{\IfValueTF{#3}{^{#3}}{\IfValueT{#1}{^{#1}}}\mathpalette\log@parentheses{#4}}}
\makeatother

\newcommand{\E}{\mathbb{E}}
\newcommand{\CP}{\mathrm{CP}}
\newcommand{\rel}{\mathrm{rel}}
\newcommand{\diag}{\operatorname{diag}}

\newcommand{\Mom}{\mathbf{M}}

\newcommand{\revision}[1]{{#1}}

\title{\textbf{Unstructured Random Circuits Form Unitary Designs Quickly}}
\author{Zhi Li\\\small IBM Research}
\date{}

\begin{document}

\maketitle

\begin{abstract}
    How fast can unstructured random unitary circuits approach unitary design?
    We establish bounds that are jointly optimal in the number of qubits $n$, the unitary design order $k$, and the relative error $\varepsilon$ across the entire range of $k$, for both all-to-all $2$-local and $1\mathrm{D}$ brickwall random circuits.
    In particular, for $2 \le k \le 3.99^n$, our results establish that all-to-all circuits form $\varepsilon$-approximate relative $k$-designs using $\Theta\bigl(n(k + \log(n/\varepsilon))\bigr)$ gates, whereas $1\mathrm{D}$ brickwall circuits achieve the same in depth $\Theta\bigl(k + \log(n/\varepsilon)\bigr)$.
\end{abstract}

\setcounter{tocdepth}{1}
\makeatletter
\patchcmd{\l@section}{1.0em}{0.3em}{}{}
\newcommand{\appendixtocformat}{\let\appendix@toc@section\l@section
  \patchcmd{\appendix@toc@section}
    {\setlength\@tempdima{1.5em}}
    {\settowidth\@tempdima{\bfseries\appendixname~M\enspace}}{}{}\renewcommand*{\l@section}[2]{\begingroup
    \let\appendix@toc@numberline\numberline
    \renewcommand*{\numberline}[1]{\appendix@toc@numberline{\appendixname~####1}}\appendix@toc@section{##1}{##2}\endgroup
  }}
\makeatother
\tableofcontents

\section{Introduction}

Random unitary is a basic tool across quantum information science, quantum computing, and many-body physics.
Because sampling a Haar-random unitary requires exponential circuit size, applications typically replace it with an approximate unitary design, an ensemble whose first few moments approximately match those of the Haar measure~\cite{EmersonEtAl2003,DankertCleveEmersonLivine}.
A particularly strong and operationally useful notion is a \emph{relative} (or multiplicative) approximate unitary design, which ensures that for any parallel or adaptive experiment \revision{whose number of forward queries does not exceed the design order}, the probability of every measurement outcome matches its Haar-random value up to a small multiplicative factor~\cite{BrandaoHarrowHorodecki,SchusterHaferkampHuang}.
In random circuit sampling, relative control of the first two moments of each output probability implies anticoncentration, a key ingredient in arguments for the hardness of classical simulation~\cite{HangleiterEtAl,DalzellHunterJonesBrandao}.
Relative control of higher moments helps prove circuit complexity growth by bounding the probability that a much shorter circuit can approximate the output state~\cite{BrandaoEtAlComplexity,ChenHaahHaferkampLiuMetgerTan,BaerHaah} (although this can also be established without using using designs~\cite{li2026one}).

A central question is how fast \emph{unstructured} random quantum circuits, built solely from independent Haar-random two-qubit gates, without ancilla qubits or structured block architectures, form relative approximate unitary designs.
In this paper, we resolve this question for the two canonical unstructured models: all-to-all random circuits and 1D brickwall random circuits.
For both models, we establish tight bounds in terms of the number of qubits, the design order, and the relative error. Over an exponential range of orders, the design order contributes additively alongside the system-size and precision term.

\subsection{Models and Main Results}

Consider an $n$-qubit register with Hilbert space $\mathcal{H} = (\mathbb{C}^2)^{\otimes n} \cong \mathbb{C}^N$ of dimension $N = 2^n$, and let $\eta$ denote the normalized Haar measure on $\mathbf{SU}(N)$.
We study two unstructured random quantum circuit models built from independent Haar-random two-qubit gates in $\mathbf{SU}(4)$ without ancilla qubits:
\begin{enumerate}[nosep]
    \item \emph{All-to-all random circuits.} At each step, select a pair of distinct qubits $e = \{i,j\} \subset \{1,\dots,n\}$ uniformly at random and apply an independent Haar-random gate $U_e \in \mathbf{SU}(4)$ to $e$, acting as the identity on the remaining $(n-2)$ qubits. Let $\mu_t$ denote the distribution of the circuit after $t$ gates.
    \item \emph{1D brickwall random circuits.} Arrange the $n$ qubits on a one-dimensional open chain $\{1,\dots,n\}$. 
    In each odd layer, apply independent Haar-random gates $U_e \in \mathbf{SU}(4)$ in parallel to the odd matching $E_{\mathrm{odd}} = \{\{1,2\}, \{3,4\}, \dots\}$; similarly, apply use the even matching $E_{\mathrm{even}} = \{\{2,3\}, \{4,5\}, \dots\}$ on even layers. Let $\mu_t^{\mathrm{bw}}$ denote the distribution of the circuit after $t$ matching layers.
\end{enumerate}

For any probability measure $\xi$ on $\mathbf{SU}(N)$ and integer $k \ge 1$, the degree-$k$ twirling channel $\Phi_{\xi,k} \colon \mathcal{B}(\mathcal{H}^{\otimes k}) \to \mathcal{B}(\mathcal{H}^{\otimes k})$ is defined by
\[
\Phi_{\xi,k}(X) \coloneqq \int_{\mathbf{SU}(N)} U^{\otimes k} X (U^*)^{\otimes k} \, d\xi(U).
\]
Writing $\Phi \preceq_\CP \Psi$ if $\Psi - \Phi$ is completely positive (CP), we say that $\xi$ is a \emph{relative $\varepsilon$-approximate unitary $k$-design} if
\[
(1-\varepsilon)\Phi_{\eta,k} \preceq_\CP \Phi_{\xi,k} \preceq_\CP (1+\varepsilon)\Phi_{\eta,k}.
\]
The relative design time (for all-to-all circuits) and relative design depth (for 1D brickwall circuits) are defined as the minimum number of gates and matching layers, respectively, needed to form a relative $\varepsilon$-approximate unitary $k$-design:
\[
t_k^\rel(n,\varepsilon) \coloneqq \min \bigl\{ t \ge 0 : (1-\varepsilon)\Phi_{\eta,k} \preceq_\CP \Phi_{\mu_t,k} \preceq_\CP (1+\varepsilon)\Phi_{\eta,k} \bigr\},
\]
\[
d_k^\rel(n,\varepsilon) \coloneqq \min \bigl\{ t \ge 0 : (1-\varepsilon)\Phi_{\eta,k} \preceq_\CP \Phi_{\mu_t^{\mathrm{bw}},k} \preceq_\CP (1+\varepsilon)\Phi_{\eta,k} \bigr\}.
\]

Our main results determine both quantities up to constant factors.

\begin{theorem}[Optimal Relative Design Time, all-to-all]\label{thm:main}
For all sufficiently large $n$, every design order $k\ge 1$, and every error tolerance $\varepsilon \in (0,1)$,
\[
t_k^\rel(n,\varepsilon) = \Theta\Bigl(n\bigl[4^n\log(1+\frac{k}{4^n}) + \log\frac{n}{\varepsilon}\bigr]\Bigr).
\]
In particular, for $1\leq k\leq 4^n$, we have
\[
t_k^\rel(n,\varepsilon) = \Theta\!\left(n \bigl(k + \log\frac{n}{\varepsilon} \bigr)\right).
\]
\end{theorem}

\begin{theorem}[Optimal Relative Design Depth, 1D brickwall]\label{thm:main-bw}
Let $D_k(p)=\binom{p^2+k-1}{k}$. For all sufficiently large $n$, every $k\ge 2$\footnote{For $k=1$, one layer suffices if the first matching covers all sites, and two suffice otherwise.}, and every $\varepsilon\in(0,1)$,
\[
d_k^\rel(n,\varepsilon)
=\Theta\!\left(\frac{\log D_k(2^n)}{\log (4^n+k)}+\log(n/\varepsilon)\right).
\]
In particular, for any fixed $0<\delta<1$,
\[
d_k^\rel(n,\varepsilon)
=
\begin{cases}
\Theta_\delta\!\left(k+\log(n/\varepsilon)\right),
& 2\le k\le 4^{(1-\delta)n},\\[4pt]
\Theta\!\left(4^n/n+\log(1/\varepsilon)\right),
& k=4^n,\\[4pt]
\Theta_\delta\!\left(4^n+\log(1/\varepsilon)\right),
& k\ge 4^{(1+\delta)n}.
\end{cases}
\]
\end{theorem}

From the above theorems, we see that, for $2\le k\le 4^{(1-\delta)n}$ with any fixed $\delta>0$, both bounds separate the dependence on the design order $k$ \emph{additively} from the dependence on $n/\varepsilon$. 
In fact, the two models have matching gate counts up to constant factors.

Interestingly, their behavior diverges for large $k$. 
Already at $k=4^n$, the brickwall circuit requires a factor of $\Theta(n)$ fewer gates for constant error. 
As $k\to\infty$, the brickwall design depth saturates at $\Theta(4^n+\log(1/\varepsilon))$; namely, at such depth, it form an \emph{approximate unitary $\infty$-design},
In contrast, the all-to-all design time continues to grow logarithmically in $k$.
This difference can be attributed to the fact that, in the all-to-all
model, any given qubit has a positive probability of remaining untouched
after arbitrarily many gates, an event that becomes increasingly
detectable by higher-degree tests.

\subsection{Prior Work}

Early work established that random quantum circuits form approximate $2$-designs~\cite{HarrowLow} and, in a landmark result~\cite{BrandaoHarrowHorodecki}, approximate $k$-designs in depth $O(n k^{10.5})$ for 1D brickwall circuits.
Subsequent spectral-gap analyses improved the $k$-dependence in 1D to $O(n k^{5+o(1)})$~\cite{Haferkamp} and extended design bounds to higher-dimensional lattices~\cite{HarrowMehraban}.
More recently, \cite{ChenHaahHaferkampLiuMetgerTan} proved that 1D random circuits have spectral gap $\Omega(1/\log^7 k)$, yielding relative $k$-designs in depth $O\bigl((n k + \log(1/\varepsilon))\,\mathrm{poly}\log k\bigr)$ for $k=O(2^{2n/5})$.
\cite{BaerHaah} removed the $k$-dependence from the spectral gap altogether, establishing an unconditional $\Omega(1)$ spectral gap for 1D brickwall circuits in all finite-dimensional representations; directly converting this gap into a relative CP bound gives $O(nk + \log(1/\varepsilon))$ depth in 1D and $O(n^2 k + n \log(1/\varepsilon))$ gates in the all-to-all model.
The exact brickwall gap was subsequently determined in~\cite{DongFan}, which showed that the second moment~\cite{DenerisEtAl} attains the gap for $n\ge 4$.

In parallel, \cite{SchusterHaferkampHuang} and \cite{LaRacuenteLeditzky} showed that \emph{structured} 1D circuits achieve depth $O_k(\log(n/\varepsilon))$ without ancillas.
The authors of~\cite{SchusterHaferkampHuang} asked whether depth $O(k+\log(n/\varepsilon))$ is possible and whether standard brickwall circuits can match their depth bound.
Further structured constructions improved the depth to $O\bigl(\log(n/\varepsilon) + k\log k\bigr)$ in 1D without ancillas \revision{for $k=O(n)$}~\cite{LiuHelsen}, and to $O(\log k \log\log(nk/\varepsilon))$ with ancillas and long-range gates under the measurable error criterion~\cite{CuiSchusterBrandaoHuang}.
For a structured family of all-to-all random circuits without ancillas, \cite{SchusterMaLombardiBrandaoHuang} established strong $k$-designs under the same criterion in depth $O\bigl(k\,\mathrm{poly}\log k \cdot \log(n/\varepsilon) + \log n \cdot \log(n/\varepsilon)\bigr)$.
\cite{LaRacuente} obtained nearly logarithmic depth for standard 1D brickwall circuits at fixed design order and \emph{additive} error.

However, extending these logarithmic-depth bounds from structured constructions to standard, unstructured random circuits is non-trivial: because adding gates can in fact increase the design error~\cite{BelkinAllenClarkCensoring}, a structured circuit cannot simply be embedded into a deeper unstructured one.
In the unstructured setting, $O(n\log n)$ gates were conjectured to suffice for approximate unitary $2$-designs in the all-to-all model~\cite{HarrowMehraban}, and matching $\Theta(n\log n)$ gate and $\Theta(\log n)$ depth bounds are known for anticoncentration~\cite{DalzellHunterJonesBrandao}---which, under mild symmetry assumptions, yields a relative \emph{state} $2$-design for a fixed product state input~\cite{HeinrichEtAlAnticoncentration}.
Yet bridging the gap from a fixed-input state $2$-design (or from additive-error bounds~\cite{LaRacuente}) to a full relative unitary $2$-design has remained a challenge~\cite{BelkinAllenClarkMoments,HunterJonesHaferkampLXEB}.
A recent manuscript~\cite{Kang2026} gives an $O_k(\log(n/\varepsilon))$ depth bound for relative unitary $k$-designs in the 1D brickwall model for every \emph{fixed} $k$, with an implicit dependence on $k$.
Prior to this work, the optimal joint dependence on $n$, $k$, and $\varepsilon$, remained open in 1D, and it was unknown whether unstructured all-to-all random circuits achieve relative unitary $2$-designs at the conjectured scale.

\subsection{Conceptual Overview}

To understand our proof strategy, it is instructive to see where the standard conversion from spectral-gap to unitary-design~\cite{BrandaoHarrowHorodecki} is suboptimal.
In an all-to-all random circuit of $t$ gates, the spectral gap is $\Theta(1/n)$, so the moment operator converges in operator norm at rate $e^{-\Theta(t/n)}$.
The standard argument converts this decay into relative error by multiplying by a global dimension factor of $e^{O(nk)}$, without distinguishing how strongly different modes can actually amplify a degree-$k$ test, yielding an upper bound of $O(n^2 k)$ gates even for constant error.

However, slow mixing and a large dimension factor need not occur simultaneously.
For example, the event that a fixed qubit remains untouched occurs with probability $e^{-\Theta(t/n)}$, matching the global spectral-gap rate.
Once the remaining $n-1$ qubits have scrambled, the circuit acts effectively as $I_2 \otimes V$ with $V$ Haar random on $n-1$ qubits.
Since $\operatorname{Tr}(I_2 \otimes V) = 2\operatorname{Tr} V$, a degree-$k$ test such as $|\operatorname{Tr} U|^{2k}$ satisfies
\[
\E_V\bigl[|\operatorname{Tr}(I_2 \otimes V)|^{2k}\bigr]
= 4^k\,\E_V\bigl[|\operatorname{Tr} V|^{2k}\bigr]
\le 4^k\,\E_U\bigl[|\operatorname{Tr} U|^{2k}\bigr],
\]
where $U$ is Haar random on $n$ qubits.
Thus, on this slow mode, the test exceeds its Haar expectation by a factor of at most $4^k$ rather than $e^{O(nk)}$.
Combining this factor with the probability $e^{-\Theta(t/n)}$ gives $4^k e^{-\Theta(t/n)}$, which is already small at $t = O(nk)$ gates.

Our proof formalizes this intuition by \textbf{exploiting the randomness that the circuit has already generated}.
First, we use a Markov chain (on partitions) to track the formation and growth of effective Haar-random blocks in an unstructured random circuit.
This shares the local-to-global perspective of the gluing construction in~\cite{SchusterHaferkampHuang} and the recursive entropy-contraction argument in~\cite{LaRacuente}, both of which build randomness on increasingly large subsystems while keeping the design order fixed.
Our key additional ingredient is that the randomness already present within these blocks can also be used to \textbf{reduce the degree of the test polynomial} without applying any additional gates.

These two mechanisms \textbf{complement} each other across scales.
Early on, the circuit rapidly spreads randomness across the system. As the circuit approaches equilibrium and mixing slows down, the accumulated randomness makes it increasingly inexpensive to reduce the degree. By dynamically combining these two mechanisms, we obtain the optimal dependence.

In 1D brickwall circuits, we refine this framework by tracking the number of cuts (instead of the number of qubits outside the largest block in the all-to-all case), supported by a new \textbf{irrep-dependent spectral gap} that vanishes with the degree of the representation (the smallest moment order at which the irreducible representation occurs).

\subsection{Implications for Implementing Unitary Designs}
Although the primary objective of this work is to study natural random walks on the unitary group, our results also have direct implications for the practical implementation of unitary designs.

Our bounds show that the most natural, unstructured random circuits are already quite efficient and even optimal in certain parameter regimes and resource metrics, where structured constructions and ancillas offer little to no advantage. 
In particular, for constant or inverse-polynomial error, we obtain the following guarantees.
\begin{itemize}[nosep]
    \item In one dimension, for $2\le k=O(\log n)$, standard brickwall random circuits achieve optimal gate count and depth among all 1D circuit constructions, even with arbitrary structure and ancillas (see \cref{sec:1d-gate-counts}).
    \item For $2\le k\le 2^{n/2}$, both unstructured circuit models achieve gate counts within an $O(\log(nk))$ factor of optimal, even among arbitrary circuit constructions with unrestricted connectivity and ancillas, due to a lower bound in \cite{BrandaoHarrowHorodecki}.
\end{itemize}

On the other hand, all-to-all structured constructions can offer substantial advantages in circuit depth. 
Ref.~\cite{Du–Cheng–Ma} constructs a circuit with $O\bigl(k\log k(\log k+\log\log n)\bigr)$ (again, for constant or inverse polynomial error), which outperforms our $O(k+\log n)$-depth circuit at $k=o(\log n/(\log\log n)^2)$.
In \cref{app:shallow-ancilla}, we show that depth 
\begin{equation*}
    O(\log k+\log\log n)
\end{equation*}
can be achieved with ancillas for constant or inverse polynomial error and all $k$.
Optimizing architectures across all parameters is worth further study.\footnote{After completing this work, the author prompted GPT-6.3 Astra to optimize the gate count toward the known lower bounds while maintaining the depth of \cref{app:shallow-ancilla}. 
In a single attempt, it produced a candidate construction that reportedly achieves optimal gate count $\Theta\bigl(n + nk/\log(nk)\bigr)$ and optimal depth $\Theta\bigl(\log k + \log\min\{n, \log(n/\varepsilon)\}\bigr)$ for all $0 \le \varepsilon < 1$. The author has not verified its correctness. This footnote is intended simply as an informational update; the author claims neither credit nor priority for generating this output and is happy to share it with anyone interested.}

\paragraph{Organization of the paper}
We provide a roadmap for the proof of all-to-all circuits in \cref{sec:roadmap}, followed by the full proof in \crefrange{sec:pos-reduction}{sec:all-to-all-upper-bounds}.
Although the latter can be read independently, we recommend reading the roadmap first.
\Cref{sec:brickwall} sketches the proof for 1D brickwall circuits and highlights how it differs from the all-to-all proof.
\Cref{sec:lower-bounds} establishes the matching lower bounds for both circuit models.
Technical proofs for the 1D brickwall circuits are collected in \cref{app:spectral-gap,app:markov-step,app:degree-reduction}.

\paragraph{Acknowledgement on AI use}
Most of the proofs presented here were discovered by AI (GPT-6 Astra). 
During the proof-discovery stage, the author's role was restricted to conceptual oversight.
In retrospect, the most useful inputs were likely just two open-ended prompts: (1) an intuition that the degree of the polynomials should not matter significantly for an already randomized block, and (2) an insistence on exploring further ways to utilize the irrep-dependent spectral gap, after the AI failed to generalize the all-to-all proof to the 1D brickwall.
The author then simplifies and distills the proof to make it hopefully more accessible, while striving to ensure that existing ideas are properly attributed. Other AI models (GPT-6.2 Astra and Gemini 4 Neon) helped during this stage.

\section{Roadmap (for All-to-All Circuits)}\label{sec:roadmap}

Denote $v= C n (k + \log n + \log \varepsilon^{-1})$ with a large enough constant $C$.
We want to show that after $t = 2v$ random 2-qubit gates, the circuit twirl $\Phi_{\mu_t, k}$ approximates the global Haar twirl $\Phi_{\eta,k}$ within relative error $\varepsilon$.

\paragraph{0. Definition and notations.}

For degree $d$, the twirling channel $\Phi_{\xi,d}$ is represented by its moment operator:
\[
\Mom_{\xi,d} \coloneqq \E_{U \sim \xi} \bigl[ U^{\otimes d} \otimes \overline{U}^{\otimes d} \bigr],
\]
acting on $\mathcal H^{\otimes d}\otimes\overline{\mathcal H}^{\otimes d}$. We suppress the degree index on moment operators and Haar projections when the degree is fixed.
For global Haar measure $\eta$, $\Mom_\eta = P_{[n]}$ is the orthogonal projection onto the $\mathbf{SU}(N)$-invariant subspace of $\mathcal H^{\otimes d}\otimes\overline{\mathcal H}^{\otimes d}$.
Similarly, for a single 2-qubit gate on pair $e = \{i,j\}$, the moment operator $P_e$ is the orthogonal projection onto the subspace invariant under $\mathbf{SU}(4)_e$ (acting as the identity on the other $n-2$ qubits). 
Because each step of the circuit selects a pair $e$ uniformly at random, the single-step moment operator is the average
\[
\Mom \coloneqq \frac{1}{\binom{n}{2}} \sum_{e} P_e = \E_e [P_e],
\]
and the moment operator of a $2v$-gate circuit is the matrix power $\Mom_{\mu_{2v}} = \Mom^{2v}$.

\paragraph{1. Two-Sided Bounds from One-Sided Bounds.}
Using Choi–Jamiołkowski isomorphism, we can test the CP-order of quantum channels via the Loewner order ($A\preceq B$ iff $B-A$ is PSD) of the Choi matrices.
After straightforward calculation, the relative $k$-design condition becomes: for every $X \in \mathcal{B}(\mathcal{H}^{\otimes k})$,
\begin{equation}    \label{eq:moment-expectation-difference}
\abs{\E_{\mu_t} \abs{q_X(U)}^2 - \norm{q_X}_\eta^2}
\le \varepsilon \norm{q_X}_\eta^2.
\end{equation}
Here, for every $X$, we defined a homogeneous polynomial of degree $k$ in the matrix entries of $U$ and its $L^2$ norm:
\begin{equation*}
    \begin{aligned}
        q_X(U) &\coloneqq \Tr(X^* U^{\otimes k}),\\
        \norm{q_X}_\eta^2 &= \E_\eta \abs{q_X(U)}^2.
    \end{aligned}
\end{equation*}
While by definition we need to prove a two-sided bound \cref{eq:moment-expectation-difference}, we will show that, if the moment operator for the unitary is \emph{positive semidefinite} (which is the case for the circuits considered in this work), then it is enough to prove a one-sided bound
\begin{equation*}
    \E_{\mu_t} \abs{q_X}^2 \le (1+\varepsilon)\norm{q_X}_\eta^2
\end{equation*}
for all \emph{positive semidefinite} matrices $X \succeq 0$.

For convenience, we define, for any probability measure $\xi$ on $\mathbf{SU}(N)$ with $\mathbf M_\xi\succeq 0$, a \emph{worst-case ratio at degree-$d$} by
\[
K_{d}(\xi)
\coloneqq \sup_{\substack{X \succeq 0\\ \norm{q_X}_\eta = 1}} \E_\xi \abs{q_X}^2
= \sup_{\substack{X \succeq 0 \\ \norm{q_X}_\eta = 1}} \Tr\bigl( (X \otimes \bar{X}) \Mom_\xi \bigr),
\]
where the supremum runs over all matrices $X \succeq 0$ on $(\mathbb{C}^N)^{\otimes d}$.
The goal is then to prove
\begin{equation*}
    K_k(\mu_t) \leq 1+\epsilon.
\end{equation*}

We will combine two complementary methods (part 2 and 4 below), to upper bound $K_{d}$ for $d\leq k$.

\paragraph{2. A Markov Chain interpolation.}

Note that $X \otimes \bar{X}$ is then also positive semidefinite, so we can upper-bound $K_{d}$ by upper-bounding the  moment operator $\Mom^{2v}$.
Eventually, we wish to relate it to the moment operator of the Haar measure.

To do so, we consider a larger family of random unitaries.
For any subset of qubits $B \subseteq \{1,\dots,n\}$ and every $0 \le \ell \le v$, let $\xi_{B,\ell}$ be the distribution of the random unitary
\begin{equation*}
U = L \,\bigl(I_{\bar{B}} \otimes V_B\bigr)\, R,
\end{equation*}
where $L$ and $R$ are independent random circuits each with $\ell$ gates, and $V_B \sim \mathbf{SU}(2^{|B|})$ is an independent Haar unitary on $B$.

Its moment operator is 
\begin{equation*}
    \Mom_{\xi_{B,\ell}} = \Mom^\ell P_B \Mom^\ell,
\end{equation*}
where $P_B$ denote the Haar projection on region $B$.

\begin{figure}[htbp]
\centering
\begin{tikzpicture}[
    gate/.style={rectangle, draw=blue!80!black, fill=blue!10, thick, rounded corners=2pt, minimum width=1.1cm, minimum height=1.8cm, align=center, font=\small\bfseries},
    block/.style={rectangle, draw=green!60!black, fill=green!15, thick, rounded corners=3pt, minimum width=1.8cm, minimum height=1.3cm, align=center, font=\small\bfseries},
    arrow/.style={-{Stealth[scale=1.1]}, thick, draw=gray!80!black}
]
    \node[gate] (ML) at (0, 0) {$\Mom^{\ell-1}$};
    \node[gate, fill=orange!15, draw=orange!80!black] (M1) at (1.4, 0) {$\Mom$};
    \node[block] (FB) at (3.0, 0.3) {Haar\\Block\\$P_B$};
    \node[gate, fill=orange!15, draw=orange!80!black] (M2) at (4.6, 0) {$\Mom$};
    \node[gate] (MR) at (6.0, 0) {$\Mom^{\ell-1}$};
    
    \draw[thick] (-0.8, 0.6) -- (ML.west |- 0,0.6);
    \draw[thick] (-0.8, 0.0) -- (ML.west |- 0,0.0);
    \draw[thick] (-0.8, -0.6) -- (ML.west |- 0,-0.6);
    
    \draw[thick] (ML.east |- 0,0.6) -- (M1.west |- 0,0.6);
    \draw[thick] (ML.east |- 0,0.0) -- (M1.west |- 0,0.0);
    \draw[thick] (ML.east |- 0,-0.6) -- (M1.west |- 0,-0.6);

    \draw[thick] (M1.east |- 0,0.6) -- (FB.west |- 0,0.6);
    \draw[thick] (M1.east |- 0,0.0) -- (FB.west |- 0,0.0);
    \draw[thick] (M1.east |- 0,-0.6) -- (FB.west |- 0,-0.6);

    \draw[thick] (FB.east |- 0,0.6) -- (M2.west |- 0,0.6);
    \draw[thick] (FB.east |- 0,0.0) -- (M2.west |- 0,0.0);
    \draw[thick] (FB.east |- 0,-0.6) -- (M2.west |- 0,-0.6);

    \draw[thick] (FB.west |- 0,-0.6) -- (FB.east |- 0,-0.6);

    \draw[thick] (M2.east |- 0,0.6) -- (MR.west |- 0,0.6);
    \draw[thick] (M2.east |- 0,0.0) -- (MR.west |- 0,0.0);
    \draw[thick] (M2.east |- 0,-0.6) -- (MR.west |- 0,-0.6);

    \draw[thick] (MR.east |- 0,0.6) -- (6.8, 0.6);
    \draw[thick] (MR.east |- 0,0.0) -- (6.8, 0.0);
    \draw[thick] (MR.east |- 0,-0.6) -- (6.8, -0.6);

\end{tikzpicture}
\caption{Peeling one moment operator from each side of the central Haar block $P_B$.}\label{fig:sandwich_peel}
\end{figure}
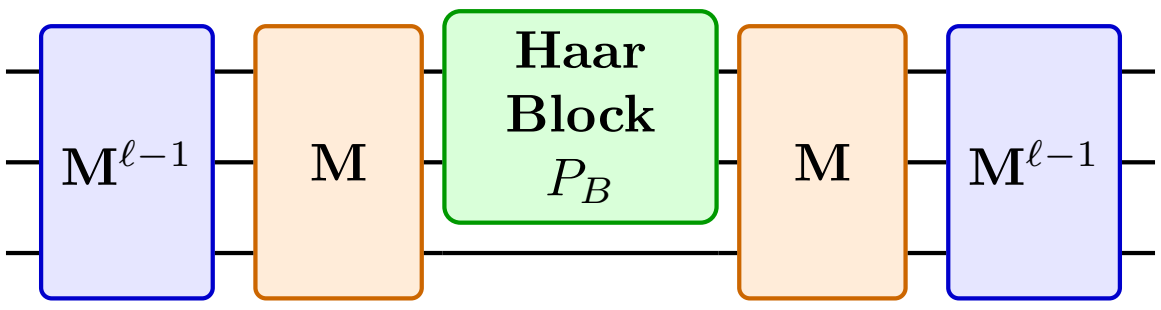

The original random circuit corresponds to $B=\varnothing$ and $\ell=v$.
At the other extreme, when $B$ is the full set, we exactly get the Haar measure on $\mathbf{SU}(N)$ for every $\ell$.
We wish to obtain an interpolation between $\varnothing$ and $[n]$ by trading the gates in the two sides for a bigger Haar block $B$ in the middle.
Instead of multiplying $\Mom^{2v}$ in one direction, we ``peel'' one operator $\Mom$ from the left side and one $\Mom$ from the right side at each step. 
An operator Cauchy–Schwarz inequality gives
\begin{equation*}
\Mom \, P_B \, \Mom \preceq \E_e \bigl[ P_e \, P_B \, P_e \bigr].
\end{equation*}

When the random pair $e = \{i,j\}$ is entirely inside or outside $B$, we can upper bound the r.h.s. by $P_B$.
When the random pair $e = \{i,j\}$ crosses the boundary of $B$ (e.g., with $i \in B$ and $j \notin B$), the operator $P_e P_B P_e$ is no longer a projection, but we will show that it can be upper bounded by a convex sum of $P_{B \cup \{j\}}$ and $P_{B \setminus \{i\}}$:
\begin{equation}\label{eq:roadmap_branch}
P_e \, P_B \, P_e \;\preceq\; p \, P_{B \cup \{j\}} + (1 - p) \, P_{B \setminus \{i\}}.
\end{equation}
This allows us to stay in the family $\xi_{B,\ell}$. 

In other words, we are motivated to consider a Markov process of the middle block $B$.
At each step, a boundary gate $e$ either absorbs the external qubit $j$ into the block ($B \to B \cup \{j\}$) with probability $p$, or removes the internal boundary qubit $i$ ($B \to B \setminus \{i\}$) with probability $1-p$. 
Under this Markov process, each step uses one gate from each side. For $1 \le \ell \le v$, we have
\begin{equation}\label{eq:roadmap_markov_step}
    K_{d}(\xi_{B, \ell}) \le \E_{B' } \bigl[ K_{d}(\xi_{B', \ell-1}) \mid B \bigr].
\end{equation}

\paragraph{3. Controlling the behaviour of the Markov Chain.}

The parameter $p$ in \cref{eq:roadmap_branch} measures how Haar average over an edge $e$ can project things into the Haar invariant subspace of the entire $B+\{j\}$.
Therefore, at least intuitively, this question is related to the spectral gap of the random circuits.
Indeed, by placing $B$ and $\{j\}$ in order, we can use the spectral gap bounds in~\cite{BaerHaah,DongFan} to obtain $p\geq 1/5$. 

However, as our goal is to make connection with the genuine Haar measure, we wish the block $B$ to grow, which requires $p>1/2$.
Luckily, using the permutation symmetry of $P_B$ across multiple sites in $B$, we can improve the estimation of $p$ by a constant factor and achieving $p> 1/2$ at least for large $B$.

Let $r \coloneqq n - |B|$ be the number of remaining qubits outside $B$.
That $p>1/2$ ensures that $r$ typically decreases exponentially after $B$ is large enough.
To take care of the case of small $B$ (e.g., initially), in the full proof, we track a partition $\mathcal{P}$ of $[n]$ (rather than a single block $B$) and introduce a potential $Z(\mathcal{P})$ as an proxy of $r$ but contracts in exponential moment at every single step even if $r$ is large:
\begin{equation}\label{eq:roadmap_contraction}
\E\bigl[ e^{\alpha Z(\mathcal{P}')} \;\big|\; \mathcal{P} \bigr] \le e^{(\alpha - c_1/n) Z(\mathcal{P})},
\end{equation}
for absolute constants $\alpha, c_1 > 0$.

\paragraph{4. Degree reduction.}
In good events where $r=0$ after $v$ steps, we get the Haar measure on $\mathbf{SU}(N)$ and hence $K_{d}(\xi_{[n], \ell}) = 1$.
However, there is always a probability that $r>0$.
When using a degree-$k$ polynomial $q$ to test the $k$-design condition, this can amplify $\E_{\xi_{B, \ell}}|q|^2$ by up to $\sim 4^{rk}$ relative to $\norm{q}_\eta^2 = 1$, which is too large for getting an $\epsilon$-approximation\footnote{Roughly, after $v$ steps, $r$ follows a distribution $\exp(-\Theta(v/n+r))$, and the averaged blow-up will exceed $\epsilon$ unless $v=\Omega(n^2k)$.}.

We overcome this difficulty by making use of another mechanism for upper bounding $K_{d}$.
That is, the Haar randomness in $B$ can be leveraged to reduce the polynomial degree without consuming any gates.
This idea, while powerful, is not unexpected: at least in the extreme case where $B=[n]$, the $K_{d}(\xi_{B,\ell})$ is independent of $d$.

Formally, by spliting a degree-$d$ polynomial into degree $h$ and degree $d-h$, and restricting the degree-$h$ part to the subgroup $\mathbf{SU}(2^{|B|})$, we will prove that for any $1 \le h \le d$,
\begin{equation}\label{eq:roadmap_deletion}
K_{d}(\xi_{B, \ell}) \;\le\; \binom{d}{h}^2 (e 4^r)^h \, K_{d-h}(\xi_{B, \ell}).
\end{equation}

\paragraph{5. Combining two bounds via iteration.}
We now combine the Markov step bound \cref{eq:roadmap_markov_step} and the degree reduction \cref{eq:roadmap_deletion} to prove $K_k(\mu_{2v}) \le 1 + \varepsilon$.

Because \cref{eq:roadmap_markov_step} only shows that $K_d$ is non-increasing in expectation while \cref{eq:roadmap_contraction} gives a quantitative decay of $e^{\alpha Z}$, we bound the former by the latter via the worst-case log-ratio
\[
b_d(\ell) \coloneqq \log \max\left\{1,\; \sup_{\mathcal{P}:\, r(\mathcal{P}) \ge 1} \frac{K_d(\xi_{\mathcal{P},\ell})}{e^{\alpha Z(\mathcal{P})}}\right\},
\qquad b_0(\ell) = 0.
\]
Two bounds \cref{eq:roadmap_markov_step,eq:roadmap_deletion} then give rise to upper bounds on $b_d(\ell)$ in terms of smaller $\ell$ or smaller $d$.

Starting from the initial condition at $\ell=0$ and $d=0$, using the above two bounds in a dynamical way, we can then upper bound $b_k(T)$ for some $T = O\bigl(n(k + \log n)\bigr)$, and this is exactly what we want.

\section{Reduction to Positive Test Matrices}\label{sec:pos-reduction}

This section gives an alternative characterization of approximated relative $k$-designs. 
We will show that the two-sided relative CP condition is equivalent to a one-sided bound involving a monotonic quantity in the moment operator $\Mom_\xi$.

For any integers $d \ge 1$ and $p\geq 1$, let $\operatorname{Poly}_d(p)$ be the space of homogeneous degree-$d$ polynomials in the entries of a $p \times p$ matrix. 
When taking $p=N$ and evaluating on $\mathbf{SU}(N)$, any polynomial in $\operatorname{Poly}_d(p)$ can be written as 
\begin{equation*}
    q_X(U) \coloneqq \Tr\bigl( X^* U^{\otimes d} \bigr),\quad X\in \mathcal{B}(\mathcal{H}^{\otimes d})
\end{equation*}
due to the fact that matrix elements of $U^{\otimes d}$ are all degree-$d$ monomials of matrix elements of $U$.
Furthermore, without loss of generality, we may project $X$ to 
\begin{equation*}
    \mathcal{A}_{d} \coloneqq \mathrm{span}\{ U^{\otimes d} : U \in \mathbf{SU}(N) \}.
\end{equation*}
Note that, due to the group property, $\mathcal A_d$ is a unital $*$-algebra.

For any $q = q_X \in \operatorname{Poly}_d(N)$ and any distribution $\xi$ on $\mathbf{SU}(N)$, we can express $\E_{U \sim \xi} \abs{q(U)}^2$ in terms of the moment operator $\Mom_{\xi,d}$ as
\begin{equation}\label{eq:test_moment}
\E_{U \sim \xi} \abs{q_X(U)}^2 = \Tr\bigl( (X \otimes \bar{X})^* \Mom_{\xi,d} \bigr),
\qquad \Mom_{\xi,d} \coloneqq \E_{U \sim \xi} \bigl[ U^{\otimes d} \otimes \overline{U}^{\otimes d} \bigr].
\end{equation}
In particular, when $\xi$ is the Haar measure $\eta$, we define 
\begin{equation*}
    \norm{q}_\eta \coloneqq \bigl(\E_{U \sim \eta} \abs{q(U)}^2\bigr)^{1/2} 
\end{equation*}
as the Haar $L^2$ norm of $q$ on $\mathbf{SU}(N)$.

\begin{lemma}\label{lem:choi_poly}
For any probability measure $\xi$ on $\mathbf{SU}(N)$, integer $d \ge 1$, and $\varepsilon > 0$,
\[
(1 - \varepsilon) \Phi_{\eta, d} \preceq_\CP \Phi_{\xi, d} \preceq_\CP (1 + \varepsilon) \Phi_{\eta, d}
\quad \Longleftrightarrow \quad
\abs{\E_{U \sim \xi} \abs{q_X(U)}^2 - \norm{q_X}_\eta^2} \le \varepsilon \norm{q_X}_\eta^2 \quad \forall X \in \mathcal{A}_{d}.
\]
\end{lemma}
\begin{proof}
The Choi matrix of the twirling channel $\Phi_{\xi, d}$ is
\[
\mathcal{CJ}(\Phi_{\xi, d}) = \int_{\mathbf{SU}(N)} \operatorname{vec}\bigl(U^{\otimes d}\bigr) \operatorname{vec}\bigl(U^{\otimes d}\bigr)^* \, d\xi(U).
\]
By Choi's theorem, the relative CP bound is equivalent to
\[
(1 - \varepsilon) \mathcal{CJ}(\Phi_{\eta, d}) \preceq \mathcal{CJ}(\Phi_{\xi, d}) \preceq (1 + \varepsilon) \mathcal{CJ}(\Phi_{\eta, d}).
\]
Testing this operator inequality by an arbitrary vector $\operatorname{vec}(X)$ for $X \in \mathcal{B}(\mathcal{H}^{\otimes d})$ gives
\[
\operatorname{vec}(X)^* \mathcal{CJ}(\Phi_{\xi, d}) \operatorname{vec}(X) = \E_{U \sim \xi} \abs{\Tr\bigl(X^* U^{\otimes d}\bigr)}^2 = \E_{U \sim \xi} \abs{q_X(U)}^2.
\]
Since any component of $X$ orthogonal to $\mathcal{A}_{d}$ yields $q_X \equiv 0$, restricting $X$ to $\mathcal{A}_{d}$ completes the proof.
\end{proof}

The above lemma is simply a rewriting of the $k$-design condition.
For our problem, however, we introduce an alternative characterization that works for distributions $\xi$ whose moment operators $\Mom_\xi$ are positive semidefinite:
\begin{equation}\label{eq:mom_above_haar}
    \Mom_\xi \succeq 0.
\end{equation}
Note that for any $\xi$, it always holds that $\Mom_\eta \Mom_\xi = \Mom_\xi \Mom_\eta = \Mom_\eta$, so $\Mom_\xi \succeq 0$ is equivalent to $\Mom_\xi \succeq \Mom_\eta$.

A sufficient condition for $\Mom_\xi\succeq 0$ is that the random unitary has the form
\begin{equation*}
    U=LVR,
\end{equation*}
where $L,V,R$ are independent, $L$ and $R^{-1}$ have the same distribution, and the distribution of $V$ has PSD moments (e.g., $V$ is Haar, or $V=I$).
All distributions in our paper have this form.
In particular, all-to-all random circuits fall into this form.

\revision{For a related reduction at degree two under local invariance and positivity, see \cite{BelkinAllenClarkMoments}.}

\begin{lemma}\label{lem:polar_cs}
Let $d \ge 1$ and let $\xi$ be a distribution on $\mathbf{SU}(N)$ satisfying $\Mom_\xi \succeq 0$. 
For every $X \in \mathcal{A}_{d}$, the positive semidefinite parts in the polar decomposition $\abs{X} \coloneqq (X^* X)^{1/2}$ and $\abs{X^*} \coloneqq (X X^*)^{1/2}$ belong to $\mathcal{A}_{d}$ and satisfy
\begin{align}
\norm*{q_X}_\eta &= \norm*{q_{\abs{X}}}_\eta = \norm*{q_{\abs{X^*}}}_\eta, \label{eq:polar_norms} \\[4pt]
\abs{\E_{U \sim \xi} \abs{q_X(U)}^2 - \norm*{q_X}_\eta^2}^2
&\le \Bigl( \E_{U \sim \xi} \abs{q_{\abs{X}}(U)}^2 - \norm*{q_{\abs{X}}}_\eta^2 \Bigr)
    \Bigl( \E_{U \sim \xi} \abs{q_{\abs{X^*}}(U)}^2 - \norm*{q_{\abs{X^*}}}_\eta^2 \Bigr). \label{eq:polar_error_bound}
\end{align}
\end{lemma}
\begin{proof}
Since $\mathcal{A}_{d}$ is a finite-dimensional $C^*$-algebra, $X^* X$ and $X X^*$ lie in $\mathcal{A}_{d}$, and hence so do their square roots $\abs{X}$ and $\abs{X^*}$.

To prove \cref{eq:polar_norms}, define the Haar covariance map on $\mathcal{A}_{d}$ by
\[
\mathcal{C}(X) \coloneqq \int_{\mathbf{SU}(N)} U^{\otimes d} \Tr\bigl((U^{\otimes d})^* X\bigr) \, d\eta(U).
\]
By left and right Haar invariance, $\mathcal{C}$ commutes with left and right multiplication by all elements of $\mathcal{A}_{d}$, so 
\begin{equation*}
    \mathcal{C}(X) = \mathcal{C}(I) X = X \mathcal{C}(I).
\end{equation*}
This gives
\[
\norm{q_X}_\eta^2 = \Tr\bigl( X^* \mathcal{C}(X) \bigr) = \Tr(\mathcal{C}(I) X^* X) = \Tr(\mathcal{C}(I) \abs{X}^2) = \Tr(\mathcal{C}(I) \abs{X^*}^2).
\]

To prove \cref{eq:polar_error_bound}, we apply \cref{eq:test_moment} to rewrite the l.h.s. as
\begin{equation*}
    \E_{U \sim \xi} \abs{q_X(U)}^2 - \norm*{q_X}_\eta^2 
    = \Tr\bigl((X \otimes \bar{X})^* T\bigr),
 \end{equation*}
where $T \coloneqq \Mom_\xi - P_{[n]}$, which is also positive semidefinite.
Denote $Y \coloneqq X \otimes \bar{X}$. By Cauchy--Schwarz inequality,
\[
\abs{\E_\xi \abs{q_X}^2 - \norm{q_X}_\eta^2}^2
= \abs{\Tr(Y^* T)}^2
\le \Tr(\abs{Y} T) \cdot \Tr(\abs{Y^*} T).
\]
Since $\abs{Y} = \abs{X} \otimes \overline{\abs{X}}$ and $\abs{Y^*} = \abs{X^*} \otimes \overline{\abs{X^*}}$, the two factors on the right-hand side equal $\E_\xi \abs{q_{\abs{X}}}^2 - \norm{q_{\abs{X}}}_\eta^2$ and $\E_\xi \abs{q_{\abs{X^*}}}^2 - \norm{q_{\abs{X^*}}}_\eta^2$ respectively.
\end{proof}

For any probability measure $\xi$ on $\mathbf{SU}(N)$, we define the worst-case ratio at degree-$d$ as
\begin{equation}\label{eq:def_Kj}
K_{d}(\xi) \coloneqq \sup_{\substack{q \in \operatorname{Poly}_d(N) \\ \norm{q}_\eta = 1}} \E_{U \sim \xi} \abs{q(U)}^2 
=\sup_{\substack{X \in \mathcal{A}_{d} \\ \norm{q_X}_\eta = 1}} \E_{U \sim \xi} \abs{q_X(U)}^2
.
\end{equation}
In particular, $K_0(\xi)=1$.
The above lemma implies, when $\Mom_\xi\succeq 0$, that
\begin{equation}\label{eq:def_Kj2}
K_{d}(\xi) = \sup_{\substack{X \in \mathcal{A}_{d},\, X \succeq 0 \\ \norm{q_X}_\eta = 1}} \E_{U \sim \xi} \abs{q_X(U)}^2
= \sup_{\substack{X \in \mathcal{A}_{d},\, X \succeq 0 \\ \norm{q_X}_\eta = 1}} \Tr\bigl( (X \otimes \bar{X}) \Mom_\xi \bigr).
\end{equation}

The following proposition shows that, under \cref{eq:mom_above_haar}, this one-sided quantity controls the two-sided condition in \cref{lem:choi_poly}, and is monotone in $\Mom_\xi$.
\begin{proposition}[Reduction to positive test matrices]\label{prop:pos_reduction}
For any integer $d \ge 1$, any $\varepsilon > 0$, and any probability measure $\xi$ on $\mathbf{SU}(N)$ satisfying $\Mom_\xi \succeq 0$,
\[
(1 - \varepsilon) \Phi_{\eta, d} \preceq_\CP \Phi_{\xi, d} \preceq_\CP (1 + \varepsilon) \Phi_{\eta, d}
\quad \Longleftrightarrow \quad
K_{d}(\xi) \le 1 + \varepsilon.
\]
Consequently, for any two probability measures $\xi, \psi$ satisfying $\Mom_\xi \succeq 0$ and $\Mom_\psi \succeq 0$,
\[
\Mom_\xi \preceq \Mom_\psi \quad \Longrightarrow \quad K_{d}(\xi) \le K_{d}(\psi).
\]
\end{proposition}
\begin{proof}

The first conclusion follows from \cref{lem:choi_poly,eq:def_Kj2,eq:polar_norms,eq:polar_error_bound}.

For the second, notice that when $X \succeq 0$, the tensor product $X \otimes \bar{X}$ is also positive semidefinite. Thus $\Mom_\xi \preceq \Mom_\psi$ implies
\[
\Tr\bigl((X \otimes \bar{X}) \Mom_\xi\bigr) \le \Tr\bigl((X \otimes \bar{X}) \Mom_\psi\bigr),
\]
and taking the supremum over $X \succeq 0$ gives $K_{d}(\xi) \le K_{d}(\psi)$ by \cref{eq:def_Kj2}.
\end{proof}

\section{A Markov Chain of Partitions}
We consider an enlarged family of random circuits.
For any partition $\mathcal{P}$ of $[n]$ and any $0 \le \ell \le v$, let $\xi_{\mathcal{P}, \ell}$ denote the distribution of the random unitary
\[
U = L \, \Bigl( \bigotimes_{A \in \mathcal{P}} V_A \Bigr) \, R.
\]
Here $L, R \sim \mu_\ell$ are independent random circuits each with $\ell$ gates; each $A\in\mathcal P$ is a block in a partition $\mathcal P$, and the $V_A$ are independent Haar random unitaries in $\mathbf{SU}(2^{|A|})$.
As a convention, we demand $V_{\{i\}} = I_2$ on singletons: we do not put random unitaries on blocks with a single element.
The moment operator of the above defined random unitary is given by
\begin{equation}\label{eq:moment_xi_partition}
\Mom_{\xi_{\mathcal{P}, \ell}} = \Mom^\ell Q_{\mathcal{P}} \Mom^\ell,
\qquad \text{where} \quad
Q_{\mathcal{P}} \coloneqq \prod_{\substack{A \in \mathcal{P} \\ |A| \ge 2}} P_A.
\end{equation}
Here, $P_A$ is the orthogonal projection onto the subspace of $(\mathbb{C}^{2^n})^{\otimes d} \otimes \overline{(\mathbb{C}^{2^n})^{\otimes d}}$ that is invariant under $V^{\otimes d} \otimes \overline{V^{\otimes d}}$ for all unitaries $V \in \mathbf{SU}(2^{|A|})$, acting on the qubits in $A$ and as the identity on $\bar A$.

If $\mathcal P=\mathcal P_\varnothing$, the all-singleton partition $\bigl\{\{1\}, \dots, \{n\}\bigr\}$, the above ensemble is the original random quantum circuit with $2\ell$ gates.
On the other hand, if $\mathcal P=\{[n]\}$, then for any $\ell$, the above ensemble is always the same as Haar random unitaries.

Let $m_*(\mathcal{P}) \coloneqq \max_{A \in \mathcal{P}} |A|$ be the size of the largest block of $\mathcal{P}$ and let $r(\mathcal{P}) \coloneqq n - m_*(\mathcal{P})$.

\subsection{Spectral Gap}

Recall that $\Mom$ is an average of $P_e$ over random edges.
When evaluating the $\Mom_{\xi_{\mathcal{P}, \ell}}$ in \cref{eq:moment_xi_partition}, operators of the form $P_e Q P_e$ are useful, due to the following lemma.
\begin{lemma}\label{lem:peeling}
At every degree $d \ge 1$, any positive semidefinite operator $D_0 \succeq 0$ satisfies
\[
\Mom D_0 \Mom \preceq \E_e [P_e D_0 P_e].
\]
\end{lemma}
\begin{proof}
    This follows from an operator Cauchy–Schwarz inequality. To prove it, we simply expand:
\[
\E_e \bigl[ (P_e - \Mom) D_0 (P_e - \Mom) \bigr] = \E_e [P_e D_0 P_e] - \Mom D_0 \Mom, \qedhere
\]
using $\Mom = \E_e[P_e]$, then notice that $(P_e - \Mom) D_0 (P_e - \Mom)$ is PSD.
\end{proof}

Let us study operators of the form $P_eQP_e$ in greater detail. We wish to see if acting the projector $P_e$ could produce invariant subspaces corresponding to larger blocks.
\begin{lemma}\label{lem:path_gap}
Let $A, B \subseteq [n]$ be disjoint nonempty subsets, and let $e = \{i, l\}$ be a pair with $i \in A$ and $l \in B$. Define $Q \coloneqq P_A P_B$ and $P_* \coloneqq P_{A \cup B}$. For every degree $d \ge 1$, these projections satisfy
\begin{equation}\label{eq:fusion_rates}
1 - \norm{P_e Q P_e - P_*}_\infty \ge p(A, B) \coloneqq
\begin{cases}
c, & \text{if } \min(|A|, |B|) = 1 \text{ and } \max(|A|, |B|) \ge s_{\mathrm{th}}, \\
g, & \text{otherwise}.
\end{cases}
\end{equation}
Here we defined the absolute constants
\[
g \coloneqq \frac{1}{5}, \qquad s_{\mathrm{th}} \coloneqq \frac{2}{g} = 10, \qquad c \coloneqq \frac{2s_{\mathrm{th}}}{4s_{\mathrm{th}}-3} = \frac{20}{37} > \frac{1}{2}.
\]
\end{lemma}

\begin{figure}[htbp]
\centering
\begin{tikzpicture}
    \draw[thick, gray!60] (1.3,0) -- (7.6,0);
    
    \node[circle, draw=blue!80!black, fill=blue!20, thick, inner sep=4pt] (A1) at (1.3,0) {$1$};
    
    \node[circle, draw=green!60!black, fill=green!20, thick, inner sep=4pt] (B1) at (4,0) {$2$};
    \node[circle, draw=green!60!black, fill=green!20, thick, inner sep=4pt] (B2) at (5.2,0) {$3$};
    \node[circle, draw=green!60!black, fill=green!20, thick, inner sep=4pt] (B3) at (6.4,0) {$4$};
    \node[circle, draw=green!60!black, fill=green!20, thick, inner sep=4pt] (B4) at (7.6,0) {$5$};
    
    \node[draw=green!60!black, dashed, thick, rounded corners=4pt, fit=(B1) (B4), inner sep=6pt] (Bbox) {};
    \node[above=6pt, font=\small\bfseries, text=blue!80!black] at (A1 |- Bbox.north) {Block $A$ ($|A|=1$)};
    \node[above=6pt of Bbox, font=\small\bfseries, text=green!60!black] {Block $B$ ($|B| \ge s_{\mathrm{th}}$)};
    
    \coordinate (gate level) at ([yshift=-14pt]Bbox.south);
    \draw[black, <->, line width=1.5pt, rounded corners=4pt]
        (A1.south) -- (A1.south |- gate level)
        -- node[below=4pt, font=\small\bfseries] {Boundary Projection $P_e = P_{12}$} (B1.south |- gate level)
        -- (B1.south);
\end{tikzpicture}
\caption{Ordering $A \cup B$ along a 1D open chain. When a singleton $A = \{1\}$ interacts with a block $B$ of size $\ge s_{\mathrm{th}}$, symmetrizing a test vector across sites $1,\dots,s_{\mathrm{th}}$ boosts the gap from $g$ to $c > 1/2$.}\label{fig:fusion_chain}
\end{figure}
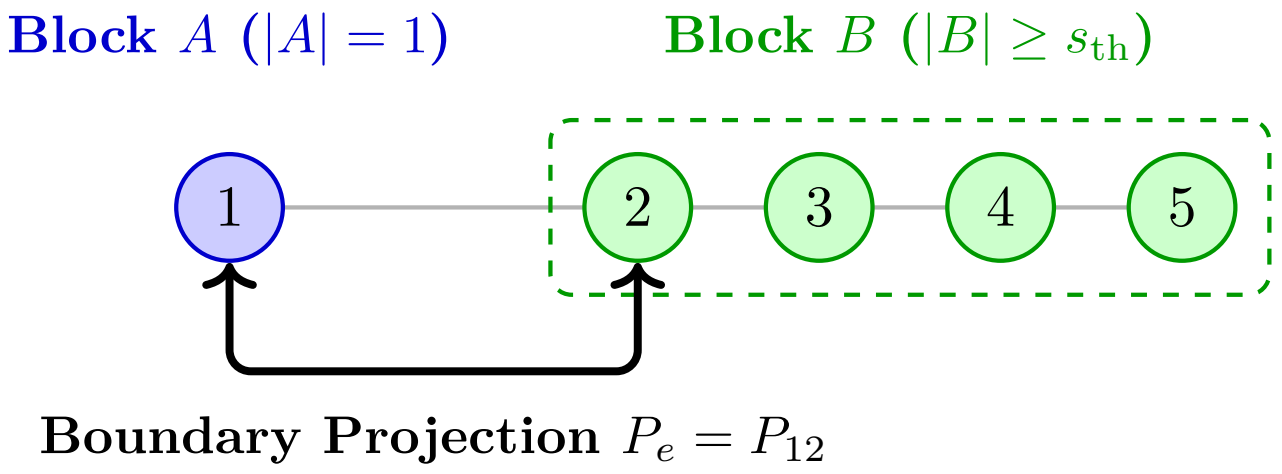

\begin{proof}
We first show that
\begin{equation*}
    \norm{P_e Q P_e - P_*}_\infty = \norm{Q P_e Q - P_*}_\infty.
\end{equation*}
Since $\mathrm{range}(P_*) \subseteq \mathrm{range}(P_e) \cap \mathrm{range}(Q)$, both $P'_e \coloneqq P_e - P_*$ and $Q' \coloneqq Q - P_*$ are orthogonal projections, and $P_e P_* = Q P_* = P_*$. 
It is straightforward to verify
\[
\begin{aligned}
P_e Q P_e - P_* &= P'_e Q' P'_e = (P'_e Q')(P'_e Q')^*, \\
Q P_e Q - P_* &= Q' P'_e Q' = (P'_e Q')^*(P'_e Q').
\end{aligned}
\]
Hence they have the same operator norm.

Order the $L = |A \cup B|$ qubits along an open 1D chain $\{1, \dots, L\}$.
For a 1D circuit that applies a random two-qubit gate to a uniformly chosen nearest-neighbor edge, the single-step moment operator is the average $\frac{1}{L-1}\sum_{m=1}^{L-1} P_{m, m+1}$.
By~\cite{BaerHaah,DongFan}, this average has spectral gap at least $\frac{g}{L-1}$, that is,
\begin{equation}\label{eq:baerhaahgap}
    \frac{1}{L-1} \sum_{m=1}^{L-1} P_{m, m+1} \preceq P_* + \left(1 - \frac{g}{L-1}\right)(I - P_*).
\end{equation}

To estimate $\norm{Q P_e Q - P_*}_\infty$, it suffices to consider an arbitary unit vector $x \in \mathrm{range}(Q) \cap \mathrm{range}(P_*)^\perp$.
This $x$ is invariant under all $P_{m,m+1}$ except $m=|A|$ (for which $P_{m,m+1}=P_e$), and is annihilated by $P_*$.
The above inequality then gives
\begin{equation*}
    1 - \matrixelement{x}{P_e}{x} \ge g.
\end{equation*}
This established the second line of \cref{eq:fusion_rates}.

Now consider the case $A = \{1\}$, $B = \{2, \dots, L\}$ with $|B| \ge s_{\mathrm{th}}$,  and $e = \{1, 2\}$ (see \cref{fig:fusion_chain}).
Again, pick a unit vector $x\in \mathrm{range}(Q) \cap \mathrm{range}(P_*)^\perp$.
For any permutation $\sigma \in S_L$, let $U_{\sigma}$ denote the unitary the permutes the tensor factors in the tensor product space.
Using $P_Bx=x$, it is easy to see that $U_\sigma x$ only depends on the $\sigma(1)$.

Denoting $x_i \coloneqq U_{(1,i)} x$ for $1 \le i \le L$ (with $x_1 = x$), we claim that
\begin{equation}\label{eq:permutation}
\begin{aligned}
\braket{x_i}{x_j} &= u \in \mathbb{R}, && i \neq j,\\
(I - P_{m, m+1}) x_l &= 0, && l \notin \{m, m+1\},\\
P_{m, m+1} x_m &= P_{m, m+1} x_{m+1}, \qquad
\norm{P_{m, m+1} x_m}^2 = w \coloneqq \matrixelement{x}{P_e}{x}.\\
\end{aligned}
\end{equation}
To prove \cref{eq:permutation}1, we use a permutation that sends $i$ to 1 and $j$ to 2, which gives the required $ u \coloneqq \matrixelement{x}{U_{(1,2)}}{x} \in \mathbb{R}$.
For \cref{eq:permutation}2, we can set $l=1$ by permutation and use $P_Bx=x$.
For \cref{eq:permutation}3, we again set $m=1$ by permutation, then use $P_{1,2} U_{(1,2)} = P_{1,2}=P_e$.

Now define the symmetrized vector 
\begin{equation*}
    y \coloneqq \sum_{i=1}^{s_{\mathrm{th}}} x_i \in \mathrm{range}(P_*)^\perp,
\end{equation*}
which has $\norm{y}^2 = s_{\mathrm{th}} + s_{\mathrm{th}}(s_{\mathrm{th}}-1)u$. 
Evaluating $\matrixelement{y}{I - P_{m, m+1}}{y}$ on each edge gives
\[
\matrixelement{y}{I - P_{m, m+1}}{y} =
\begin{cases}
\norm{x_m + x_{m+1}}^2 - \norm{2 P_{m, m+1} x_m}^2 = 2 + 2u - 4w, & 1 \le m \le s_{\mathrm{th}}-1, \\[4pt]
\norm{x_{s_{\mathrm{th}}}}^2 - \norm{P_{s_{\mathrm{th}}, s_{\mathrm{th}}+1} x_{s_{\mathrm{th}}}}^2 = 1 - w, & m = s_{\mathrm{th}}, \\[4pt]
0, & s_{\mathrm{th}} + 1 \le m \le L - 1.
\end{cases}
\]
Summing over $1 \le m \le L - 1$ and using \cref{eq:baerhaahgap} again, we get
\[
2 + 2(s_{\mathrm{th}}-1)u = \frac{2}{s_{\mathrm{th}}}\norm{y}^2 = g \norm{y}^2 \le \sum_{m=1}^{L-1} \matrixelement{y}{I - P_{m, m+1}}{y} = (s_{\mathrm{th}}-1)(2 + 2u - 4w) + (1 - w).
\]
Canceling $2(s_{\mathrm{th}}-1)u$ gives $1 - w \ge \frac{2s_{\mathrm{th}}}{4s_{\mathrm{th}}-3} = c$.
\end{proof}

\begin{lemma}[Branching]\label{lem:psd_branch}
For any disjoint nonempty subsets $A, B \subseteq [n]$, any pair $e = \{i, l\}$ with $i \in A$ and $l \in B$, and every degree $d \ge 1$,
\begin{equation}\label{eq:psd_rule}
P_e P_A P_B P_e \preceq p(A, B) \, P_{A \cup B} + \bigl( 1 - p(A, B) \bigr) \, P_{A \setminus \{i\}} P_{B \setminus \{l\}},
\end{equation}
where $p(A, B) \in \{g, c\}$ is defined in \cref{lem:path_gap}.
\end{lemma}
\begin{proof}
Set $Q \coloneqq P_A P_B$, $P_* \coloneqq P_{A \cup B}$, and $Q' \coloneqq P_{A \setminus \{i\}} P_{B \setminus \{l\}}$.
Since $Q'$ acts outside $e = \{i, l\}$, it commutes with $P_e$; combined with $P_* \preceq Q \preceq Q'$, this gives
\[
P_* \preceq P_e Q P_e \preceq P_e Q' P_e \preceq Q'.
\]
In particular, $P_e Q P_e - P_*$ is supported on $\mathrm{range}(Q' - P_*)$. By \cref{lem:path_gap}, its spectral norm is at most $1 - p(A, B)$, so
\[
P_e Q P_e - P_* \preceq \bigl( 1 - p(A, B) \bigr) (Q' - P_*).
\]
Rearranging terms yields \cref{eq:psd_rule}.
\end{proof}

\subsection{Partition Evolution and Bounds}

The inequality \cref{lem:psd_branch} allows us to restrict our attention of the class $\xi_{\mathcal P, \ell}$. 
We can intepret the r.h.s. as an average of a random process, where $A$ and $B$ combine or both shrink.
This motivate us to define the following Markov chain of partitions.
The way blocks merge here is loosely reminiscent of the local-to-global arguments in~\cite{SchusterHaferkampHuang,LaRacuenteLeditzky,LaRacuente}.

\begin{definition}[Markov chain of partitions]\label{alg:epoch}
In each step from a partition $\mathcal{P}$ of $[n]$, draw a uniform random pair $e$ and update $\mathcal{P} \to \mathcal{P}'$ as follows (omitting empty blocks throughout):
\begin{enumerate}[nosep]
    \item \emph{Internal pair:} If $e$ lies within a single block, set $\mathcal{P}' = \mathcal{P}$.
    \item \emph{Both blocks small or both large ($a \le b < s_{\mathrm{th}}$ or $s_{\mathrm{th}} \le a \le b$):} If $e$ joins two blocks of sizes $a \le b$ with $b < s_{\mathrm{th}}$ or $a \ge s_{\mathrm{th}}$, apply \cref{eq:psd_rule} at rate $g$: with probability $g$, merge the two blocks; with probability $1 - g$, remove the two endpoints of $e$ from their respective blocks and make each removed endpoint a singleton.
    \item \emph{One small block and one large block ($a < s_{\mathrm{th}} \le b$):} If $e$ joins a block of size $a < s_{\mathrm{th}}$ and a block of size $b \ge s_{\mathrm{th}}$, first separate the endpoint in the smaller block as a singleton, and then apply \cref{eq:psd_rule} at rate $c > 1/2$ to this singleton and the larger block: with probability $c$, absorb the singleton into the larger block; with probability $1 - c$, remove the endpoint of the larger block and make it a singleton.
\end{enumerate}
\end{definition}

\begin{lemma}\label{lem:partition_markov}
For every $n \ge 2$, every degree $d \ge 1$, every $1 \le \ell \le v$, and every partition $\mathcal{P}$ of $[n]$, the single-step output $\mathcal{P}'$ of \cref{alg:epoch} satisfies
\begin{equation}\label{eq:epoch_contraction1}
K_{d}(\xi_{\mathcal{P}, \ell}) \le \E\bigl[ K_{d}(\xi_{\mathcal{P}', \ell - 1}) \;\big|\; \mathcal{P} \bigr].
\end{equation}
\end{lemma}
\begin{proof}
We first verify that the single-step update $\mathcal{P} \to \mathcal{P}'$ in \cref{alg:epoch} satisfies 
\begin{equation}\label{eq:one_step_QP}
\Mom Q_{\mathcal{P}} \Mom \preceq \E\bigl[ Q_{\mathcal{P}'} \;\big|\; \mathcal{P} \bigr].
\end{equation}
By \cref{lem:peeling}, $\Mom Q_{\mathcal{P}} \Mom \preceq \E_e[P_e Q_{\mathcal{P}} P_e]$.
In Case~1, $P_e Q_{\mathcal{P}} P_e =Q_{\mathcal{P}} = Q_{\mathcal{P}'}$.
In Case~2, the branching inequality \cref{lem:psd_branch} applies directly\footnote{Although $Q_{\mathcal{P}}$ omits singleton blocks, whenever $e$ meets a singleton $\{i\} \in \mathcal{P}$ we may insert $P_{\{i\}}$ via $P_e = P_e P_{\{i\}}$, and whenever a block shrinks to a singleton $\{i'\}$ on the right-hand side of \cref{eq:psd_rule} we relax $P_{\{i'\}} \preceq I$. The same convention applies in Case~3.}, implying $P_e Q_{\mathcal{P}} P_e \preceq \E[Q_{\mathcal P'}\mid \mathcal P,e]$.
In Case~3 ($a < s_{\mathrm{th}} \le b$), we first use $P_A \preceq P_{A \setminus \{i\}}$ and $P_e = P_e P_{\{i\}}$ to factor out $P_{A \setminus \{i\}}$, and then apply \cref{lem:psd_branch} to $\{i\}$ and $B$ at rate $c$:
\[
P_e P_A P_B P_e
\preceq P_{A \setminus \{i\}} \bigl( P_e P_{\{i\}} P_B P_e \bigr)
\preceq P_{A \setminus \{i\}} \Bigl( c \, P_{B \cup \{i\}} + (1 - c) \, P_{B \setminus \{l\}} \Bigr).
\]
Multiplying by the projector corresponding to other blocks again gives $P_e Q_{\mathcal{P}} P_e \preceq \E[Q_{\mathcal P'}\mid \mathcal P,e]$.
Averaging over $e$ in all cases, we get \cref{eq:one_step_QP}.

Multiplying \cref{eq:one_step_QP} on the left and right by $\Mom^{\ell-1}$ yields
\[
\Mom^\ell Q_{\mathcal{P}} \Mom^\ell \preceq \E\bigl[ \Mom^{\ell-1} Q_{\mathcal{P}'} \Mom^{\ell-1} \;\big|\; \mathcal{P} \bigr],
\]
which implies \cref{eq:epoch_contraction1} by \cref{prop:pos_reduction}.
\end{proof}

However, notice that $r(\mathcal{P}) = n - m_*(\mathcal{P})$ itself may not decrease in expectation when all blocks have size $< s_{\mathrm{th}}$, since small blocks merge at rate $g < 1/2$ and lose boundary sites on failure.
To obtain a uniform single-step contraction from any partition $\mathcal{P}$, we introduce a proxy $Z(\mathcal{P})$ that well approximates $r(\mathcal{P})$ when $r$ is small, but is modified when there are only small blocks, so that it still decreases in expectation.

\begin{proposition}\label{prop:epoch}
There exist absolute constants $\delta \in (0, 1)$, $\alpha \in (0, 1/8]$, and $c_1 \in (0, \alpha/2]$, together with a function $Z(\mathcal{P})$ satisfying
\begin{equation}\label{eq:partition_deficit}
\delta \, r(\mathcal{P}) \le Z(\mathcal{P}) \le (1 + \delta) \, r(\mathcal{P}),
\qquad r(\mathcal{P}) = n - \max_{A \in \mathcal{P}} |A|,
\end{equation}
such that for every $n \ge 2$ and every partition $\mathcal{P}$ of $[n]$, the single-step output $\mathcal{P}'$ of \cref{alg:epoch} satisfies
\begin{equation}\label{eq:epoch_contraction2}
\E\bigl[ e^{\alpha Z(\mathcal{P}')} \;\big|\; \mathcal{P} \bigr] \le \exp\bigl( (\alpha - c_1/n) Z(\mathcal{P}) \bigr).
\end{equation}
\end{proposition}

\begin{proof}
\textbf{1. Defining $Z(\mathcal P)$.}
We assign to each block of size $m$ a weight $w(m)$ that grows exponentially when $m \le s_{\mathrm{th}}$ and linearly when $m > s_{\mathrm{th}}$.
Set $\Lambda \coloneqq 2s_{\mathrm{th}}$ and define
\[
w(m) \coloneqq
\begin{cases}
\Lambda^{1-s_{\mathrm{th}}}(\Lambda^{m-1} -1), & 1 \le m \le s_{\mathrm{th}}, \\[2pt]
w(s_{\mathrm{th}}) + m - s_{\mathrm{th}}, & m > s_{\mathrm{th}},
\end{cases}
\qquad
W(\mathcal{P}) \coloneqq \sum_{A \in \mathcal{P}} w(|A|).
\]
Notice that $w(1) = 0$, $w(s_{\mathrm{th}}) \le 1$, $w(m+1) \ge \Lambda w(m)$ for $m < s_{\mathrm{th}}$, and $w(m) - w(m-1) \le \Lambda^{-1}$ for $m < s_{\mathrm{th}}$.

We claim that if $e$ bridges two distinct blocks of $\mathcal{P}$, then there is a uniform positive drift:
\begin{equation}\label{eq:W_drift}
\E\bigl[ \Delta W \;\big|\; \mathcal{P}, e \bigr] \ge \kappa > 0.
\end{equation}
(For a pair $e$ inside a single block, $\Delta W = 0$.)
To prove it, we denote $a \le b$ to be the sizes of the two blocks joined by $e$.
According to \cref{alg:epoch}, there are 3 cases:
\begin{enumerate}[nosep]
    \item \emph{Case $a \le b < s_{\mathrm{th}}$:}
    If $a = b = 1$, then they merge with probability $g$, and 
    \begin{equation*}
        \E[\Delta W \mid \mathcal{P}, e] = g w(2) > 0.
    \end{equation*}
    If $2 \le b < s_{\mathrm{th}}$, they merge with probability $g$, producing a block of size $a + b \ge b + 1$ with weight
    \[
    w(a+b) \ge w(b+1) \ge \Lambda w(b),
    \]
    whereas the two blocks initially have total weight $w(a) + w(b) \le 2 w(b)$. Thus
    \[
    \E[\Delta W \mid \mathcal{P}, e] \ge (g \Lambda - 2) w(b).
    \]
        \item \emph{Case $s_{\mathrm{th}} \le a \le b$:}
    Since $w(m) = m - s_{\mathrm{th}} + w(s_{\mathrm{th}})$ for $m \ge s_{\mathrm{th}}$, a merge replaces $w(a) + w(b)$ by $w(a+b) = w(a) + w(b) + s_{\mathrm{th}} - w(s_{\mathrm{th}})$, while a failure removes at most $1$ unit of weight from each block. Thus
    \[
    \E[\Delta W \mid \mathcal{P}, e] \ge g\bigl(s_{\mathrm{th}} - w(s_{\mathrm{th}})\bigr) - 2(1 - g).
    \]

    \item \emph{Case $a < s_{\mathrm{th}} \le b$:}
    Separating the endpoint from the smaller block reduces its weight by $w(a) - w(a-1) \le \Lambda^{-1}$.
    The larger block then gains $1$ unit of weight with probability $c$ and loses at most $1$ unit with probability $1 - c$, giving
    \[
    \E[\Delta W \mid \mathcal{P}, e] \ge c - (1 - c) - \Lambda^{-1} = 2c - 1 - \Lambda^{-1}.
    \]
\end{enumerate}
Since $g\Lambda-2=2$, $g(s_{\mathrm{th}}-1)-2(1-g)=g$, and $2c-1=3/(4s_{\mathrm{th}}-3)>\Lambda^{-1}$, all three lower bounds are at least a common absolute constant $\kappa > 0$, which establishes \cref{eq:W_drift}. 

For later convenience, we remark that the single-step change $\Delta W\in [-2, s_{\mathrm{th}}]$ in all cases.

Fix $0 < \delta < \min(1, \kappa/2)$ and define
\[
Z(\mathcal{P}) \coloneqq w(n) - W(\mathcal{P}) + \delta \, r(\mathcal{P}),
\qquad r(\mathcal{P}) = n - m_*(\mathcal{P}).
\]
It is easy to check that the function $w$ is superadditive ($w(a+b) \ge w(a) + w(b)$) and $1$-Lipschitz.
Therefore,
\begin{equation*}
    0 \leq w(n) -W(\mathcal{P}) \le w(n) - w(m_*) \le n - m_* = r(\mathcal{P}).
\end{equation*}
This proves the bound \cref{eq:partition_deficit}.

\paragraph{2. Exponential moment contraction.}
In any step $\mathcal{P} \to \mathcal{P}'$, $r(\mathcal{P})$ increases by at most $1$.
The increment $\Delta Z \coloneqq Z(\mathcal{P}') - Z(\mathcal{P})$ is therefore at most $-\Delta W + \delta$. Using $\Delta W \in [-2,s_{\mathrm{th}}]$, this upper bound takes values in $[-s_{\mathrm{th}}-1,3]$ and, when $e$ crosses two blocks, satisfies
\[
\E\bigl[ -\Delta W + \delta \;\big|\; \mathcal{P}, e \bigr] \le -\kappa + \delta \le -\frac{\kappa}{2}.
\]
By Hoeffding's lemma applied to $-\Delta W + \delta$, choosing $\alpha \coloneqq \min\bigl(1/8,\, \frac{2\kappa}{(s_{\mathrm{th}}+4)^2}\bigr)$ gives
\[
\E\bigl[ e^{\alpha \Delta Z} \;\big|\; \mathcal{P}, e \bigr]
\le \E\bigl[ e^{\alpha(-\Delta W + \delta)} \;\big|\; \mathcal{P}, e \bigr]
\le \exp\!\left( -\frac{\kappa}{2}\alpha + \frac{(s_{\mathrm{th}}+4)^2}{8}\alpha^2 \right)
\le e^{-\kappa \alpha / 4} \eqcolon 1 - c_0.
\]

Finally, since $\sum_{A \in \mathcal{P}} |A|^2 \le m_* \sum_{A \in \mathcal{P}} |A| = m_* n$, a random pair $e$ crosses two distinct blocks with probability at least
\[
p_{\mathrm{cr}} = \frac{n^2 - \sum_{A \in \mathcal{P}} |A|^2}{n(n-1)} \ge \frac{n - m_*}{n - 1} = \frac{r(\mathcal{P})}{n - 1}.
\]
On the other hand, any internal pair has $\Delta Z = 0$. 
Averaging over $e$ gives
\[
\begin{aligned}
\E\bigl[ e^{\alpha Z(\mathcal{P}')} \;\big|\; \mathcal{P} \bigr]
&= e^{\alpha Z(\mathcal{P})} \Bigl( (1 - p_{\mathrm{cr}}) + p_{\mathrm{cr}} \, \E\bigl[ e^{\alpha \Delta Z} \;\big|\; \mathcal{P}, e \text{ crossing} \bigr] \Bigr) \\
&\le e^{\alpha Z(\mathcal{P})} \bigl( 1 - c_0 p_{\mathrm{cr}} \bigr) \\
&\le e^{\alpha Z(\mathcal{P})} \exp\bigl( - c_0 p_{\mathrm{cr}} \bigr) \\
&\le \exp\bigl( (\alpha - c_1/n) Z(\mathcal{P}) \bigr),
\end{aligned}
\]
where $c_1 \coloneqq \frac{c_0}{1+\delta}$. This proves \cref{eq:epoch_contraction2}.
\end{proof}

\section{Degree Reduction}

In this section, we derive a result that allows us to use the Haar randomness on blocks of the partition $\mathcal P$ to bound $K_d(\xi_{\mathcal P,\ell})$ in terms of $K_{d-h}(\xi_{\mathcal P,\ell})$, without using any gates from the two side circuits.
Then central result is \cref{prop:deletion}.

First, we bound how much the $L^2$ norm of a degree-$h$ polynomial on $\mathbf{SU}(N)$ can grow when restricting the polynomial to the subgroup $I_{2^r} \otimes \mathbf{SU}(2^{n-r})$.
Throughout this section, on $\operatorname{Poly}_h(p)$, we use $\norm{\cdot}_\eta$ for the Haar $L^2$ norm on $\mathbf{SU}(p)$.

\begin{lemma}\label{lem:restriction}
Let $D = 2^{n-r}$. Then for evert $g \in \operatorname{Poly}_h(N)$ such that $\norm{g}_\eta = 1$, 
\begin{equation}\label{eq:restriction_norm}
\int_{\mathbf{SU}(D)} \abs{g(I_{2^r} \otimes V)}^2 \, dV \le (e 4^r)^h,
\end{equation}
where $e=\exp(1)$.
\end{lemma}
\begin{proof}
Let $\mathcal R \colon \operatorname{Poly}_h(N) \to L^2(\mathbf{SU}(D))$ be the restriction map $(\mathcal R g)(V) = g(I_{2^r} \otimes V)$. The supremum in \cref{eq:restriction_norm} is 
\begin{equation*}
    \norm{\mathcal R}^2 = \norm{\mathcal R\mathcal R^*}.
\end{equation*}
Since $\operatorname{Poly}_h(N)$ is finite-dimensional, it has\footnote{Explicitly, $k_{h,N}(U, W) = \sum_{a} e_a(U)\, \overline{e_a(W)}$ for any orthonormal basis $\{e_a\}$ of $\operatorname{Poly}_h(N)$.} a reproducing kernel $k_{h,N}$ with respect to the Haar inner product such that
\begin{equation*}
    g(U) = \int_{\mathbf{SU}(N)} k_{h,N}(U, W)\, g(W)\, dW,\qquad g \in \operatorname{Poly}_h(N).
\end{equation*}
Consequently, $\mathcal R\mathcal R^*$ is the integral operator on $L^2(\mathbf{SU}(D))$:
\[
(\mathcal R\mathcal R^* f)(V) = \int_{\mathbf{SU}(D)} k_{h,N}\bigl(I_{2^r} \otimes V,\, I_{2^r} \otimes V'\bigr)\, f(V')\, dV'.
\]
We compute $k_{h,N}$ explicitly and find the eigenvalues of $\mathcal R\mathcal R^*$.

Fix an integer $p \ge 1$ and $U \in \mathbf{SU}(p)$. The entries of the matrix $U^{\otimes h}$ are precisely the degree-$h$ monomials in the entries of $U$, so these entries span $\operatorname{Poly}_h(p)$. 
By Schur--Weyl duality, the representation $U \mapsto U^{\otimes h}$ of $\mathbf{SU}(p)$ on $(\mathbb{C}^p)^{\otimes h}$ decomposes as
\[
(\mathbb{C}^p)^{\otimes h} \cong \bigoplus_{\substack{\nu \vdash h \\ \operatorname{len}(\nu) \le p}} S_\nu(\mathbb{C}^p) \otimes \mathbb{C}^{m_\nu},
\]
where $\nu \vdash h$ ranges over partitions of $h$ with length $\operatorname{len}(\nu) \le p$, $\mathbf{SU}(p)$ acts irreducibly on the Schur module $S_\nu(\mathbb{C}^p)$, and $m_\nu$ is the corresponding multiplicity.
Let $\rho_\nu$ denote the representation matrix on $S_\nu(\mathbb{C}^p)$, $\mathrm{dim}_\nu(p) = \dim S_\nu(\mathbb{C}^p)$, and $\chi_\nu = \Tr \rho_\nu$ its character.
We compute the kernel in two steps.
\begin{enumerate}[nosep]
    \item \emph{Schur orthogonality.} The entries of $\rho_\nu(U)$, over all $\nu$, span $\operatorname{Poly}_h(p)$, and by Schur orthogonality $\{\sqrt{\mathrm{dim}_\nu(p)}\, \rho_\nu(U)_{ab}\}_{\nu, a, b}$ is an orthonormal basis. Hence
    \[
    k_{h, p}(U, W) = \sum_{\nu} \mathrm{dim}_\nu(p) \sum_{a,b} \rho_\nu(U)_{ab} \overline{\rho_\nu(W)_{ab}} = \sum_{\substack{\nu \vdash h \\ \operatorname{len}(\nu) \le p}} \mathrm{dim}_\nu(p)\, \chi_\nu(U W^*).
    \]
    \item \emph{Cauchy's identity.} Since $\chi_\nu(A) = s_\nu(x_1, \dots, x_p)$ is the Schur polynomial in the eigenvalues $x_i$ of $A$, and $\mathrm{dim}_\nu(p) = s_\nu(1^p)$, Cauchy's identity for Schur polynomials~\cite{MacdonaldSymmetric} yields
    \[
    \sum_{\substack{\nu \vdash h \\ \operatorname{len}(\nu) \le p}} \mathrm{dim}_\nu(p)\, \chi_\nu(A) = [\lambda^h] \prod_{i=1}^p (1 - \lambda x_i)^{-p} = [\lambda^h] \det(I_p - \lambda A)^{-p}.
    \]
\end{enumerate}
Hence 
\begin{equation}\label{eq:reproducingkernelCauchy}
    k_{h, p}(U, W) = [\lambda^h] \det(I_p - \lambda U W^*)^{-p}.
\end{equation}

Now we can restrict $k_{h, N}$ to $U = I_{2^r} \otimes V$ and $W = I_{2^r} \otimes V'$:
\[
k_{h,N}\bigl(I_{2^r} \otimes V, I_{2^r} \otimes V'\bigr) 
= [\lambda^h] \det(I_D - \lambda V V'^*)^{-4^r D}. 
\]
Then, reversing the above calculation using Cauchy's identity and Schur's orthogonality again, we will find:
\[
\mathcal R\mathcal R^* = \sum_{\substack{\nu \vdash h \\ \operatorname{len}(\nu) \le D}} \frac{\mathrm{dim}_\nu(4^r D)}{\mathrm{dim}_\nu(D)}\, \Pi_\nu,
\]
where $\Pi_\nu$ is the orthogonal projection onto the span of the matrix elements of $\rho_\nu$ in $L^2(\mathbf{SU}(D))$. Therefore
\[
\norm{\mathcal R}^2 = \norm{\mathcal R\mathcal R^*}_\infty = \max_{\substack{\nu \vdash h \\ \operatorname{len}(\nu) \le D}} \frac{\mathrm{dim}_\nu(4^r D)}{\mathrm{dim}_\nu(D)}.
\]
(This equation is a special case of~\cite[theorem 2]{HayashiEtAlSubgroup}.)

To bound this dimension ratio, we use the hook-content formula\revision{~\cite{MacdonaldSymmetric}}:
\[
\mathrm{dim}_\nu(p) = \prod_{(i, l) \in \nu} \frac{p + l - i}{\mathrm{hook}(i, l)},
\]
where $\mathrm{hook}(i, l)$ is the number of cells directly to the right of or below $(i, l)$, including $(i, l)$ itself. The hook lengths do not depend on $p$, so they cancel in the ratio, leaving
\[
\frac{\mathrm{dim}_\nu(4^r D)}{\mathrm{dim}_\nu(D)} = \prod_{(i, l) \in \nu} \frac{4^r D + l - i}{D + l - i}.
\]
In column $l$ of height $\nu'_l \le D$, setting $x = D + l - 1 \ge \nu'_l$ gives $4^r D + l - i \le 4^r x$ for $1 \le i \le \nu'_l$, so the column product is at most $4^{r\nu'_l} x^{\nu'_l} / (x(x-1)\cdots(x-\nu'_l+1)) \le 4^{r\nu'_l} (\nu'_l)^{\nu'_l} / (\nu'_l)! \le (e 4^r)^{\nu'_l}$. Multiplying over all columns ($\sum_l \nu'_l = h$) yields $(e 4^r)^h$.
\end{proof}

Next, given a degree-$d$ polynomial, we will split it into a degree-$h$ part and degree-$(d-h)$ part, and then apply \cref{lem:restriction} to only the former. 

\begin{lemma}\label{lem:polarization}
Let $p \ge 1$ and $0 \le h \le d$ be integers, and let $q \in \operatorname{Poly}_d(p)$. Define a bivariate polynomial by
\begin{equation}\label{eq:polarization}
    q^{[h]}(X, Y) \coloneqq [\lambda^h] \, q(X + \lambda Y),
\end{equation}
where $[\lambda^h]$ extracts the coefficient of $\lambda^h$. For independent Haar unitaries $U, V \in \mathbf{SU}(p)$,
\begin{equation}\label{eq:polarization_bound}
\norm{q}_\eta^2 \le \E_{U, V \sim \mathbf{SU}(p)} \abs{q^{[h]}(U, V)}^2 \le \binom{d}{h}^2 \norm{q}_\eta^2.
\end{equation}
\end{lemma}
\begin{proof}
Let $\mathbb T=\{z\in\mathbb C: \abs{z}=1\}$ and $T_p = \{z \in \mathbb T^p : \prod_i z_i = 1\}$. Monomials of $z_1,\cdots, z_p$ with the same total degree are orthonormal on $T_p$.

To prove \cref{eq:polarization_bound}, we first reparametrize $U$ and $V$.
Let $A, B$ be independent Haar unitaries in $\mathbf{SU}(p)$, let $x \in T_p$ be a vector of eigenvalues (without sorting) of a Haar random unitary in $\mathbf{SU}(p)$, and let $z$ be a Haar random element in $T_p$. 
It is not hard to show that $U = A \diag(z) B^*$ and $V = A \diag(z)\diag(x) B^*$ are independent Haar unitaries in $\mathbf{SU}(p)$.

Given $q$, we define scalar valued coefficient functions $c_\alpha(A, B)$ by
\[
q\bigl(A \diag(w) B^*\bigr) = \sum_{\abs{\alpha}=d} c_\alpha(A, B)\, w^\alpha .
\]
Since $A \diag(z)B^*$ is Haar random, we can use it to compute the norm of $q$:
\[
\norm{q}_\eta^2 = \E_{A, B}\, \E_z \Bigl| \sum_{\alpha} c_\alpha(A, B)\, z^\alpha \Bigr|^2 = \E_{A, B} \sum_{\abs{\alpha}=d} \abs{c_\alpha(A, B)}^2 .
\]
For $q^{[h]}(U,V)$, note that $U + \lambda V = A \diag(z) \bigl(I_p + \lambda \diag(x)\bigr) B^*$, we have
\[
q^{[h]}(U, V) 
= \sum_{\alpha} c_\alpha(A, B)\, f_\alpha(x)\, z^\alpha, \qquad f_\alpha(x) \coloneqq [\lambda^h] \prod_{i=1}^p (1 + \lambda x_i)^{\alpha_i},
\]
and integrating over $A,B,x,z$ gives
\[
\E_{U, V} \abs{q^{[h]}(U, V)}^2 = \E_{A, B} \sum_{\abs{\alpha}=d} \abs{c_\alpha(A, B)}^2 \, \E_x \abs{f_\alpha(x)}^2 .
\]

Therefore, it suffices to show $1 \le \E_x \abs{f_\alpha(x)}^2 \le \binom{d}{h}^2$ for each $\alpha$. 
The upper bound is immediate: since  $f_\alpha$ has nonnegative coefficients summing to $[\lambda^h](1+\lambda)^{d} = \binom{d}{h}$, we have $\abs{f_\alpha(x)}\leq \binom{d}{h}$ pointwise.
In what follows, we prove the lower bound.

By the Weyl integration formula, the density of $x$ on $T_p$ is $\frac{1}{p!}\abs{\Delta(x)}^2$ with $\Delta(x) = \prod_{i < l}(x_i - x_l)$, hence
\[
\E_x \abs{f_\alpha(x)}^2 = \frac{1}{p!} \int_{T_p} \abs{\Delta f_\alpha}^2 \, dx \;\ge\; \frac{1}{p!}\,\#\{\text{monomials of } \Delta f_\alpha\},
\]
where the second step is because $\Delta f_\alpha$ is homogeneous with integer coefficients. It remains to exhibit $p!$ distinct monomials.

For a permutation $\sigma \in S_p$, define a total order $\prec_\sigma$ on exponent vectors $\beta \in \mathbb{Z}_{\ge 0}^p$ by comparing $\beta_{\sigma(1)}, \beta_{\sigma(2)}, \dots$ in the lexicographic order. 
Let $\rho_\sigma$, $a_\sigma$ be the largest exponents of $\Delta$ and $f_\alpha$ under $\prec_\sigma$. Then $\gamma_\sigma \coloneqq \rho_\sigma + a_\sigma$ is the leading exponent of $\Delta f_\alpha$, with nonzero coefficient. For $\tau \neq \sigma$, we must have $\rho_\tau \neq \rho_\sigma$, since the exponents of $\Delta$ are the $p!$ distinct rearrangements of $(p-1, p-2, \cdots,1, 0)$ (Vandermonde determinant).
It follows that $\rho_\tau \prec_\sigma \rho_\sigma$. Combined with $a_\tau \preceq_\sigma a_\sigma \quad$, we get
\[
\gamma_\tau  \neq \gamma_\sigma.
\]
Therefore, the above defined $\gamma_\sigma$ are mutually distinct for different $\sigma$, and we have $p!$ of them.
\end{proof}

Combining \cref{lem:restriction,lem:polarization} yields the degree-reduction inequality.

\begin{proposition}[Degree reduction]\label{prop:deletion}
Let $\mathcal P$, $\xi_{\mathcal P,\ell}$ be those defined above \cref{eq:moment_xi_partition}. Set $r=r(\mathcal P)$ unless $\mathcal P=\mathcal P_\varnothing$, in which case we set $r=n$.
For every $1 \le h \le d$,
\begin{equation}\label{eq:deletion}
K_{d}(\xi_{\mathcal P, \ell}) \le \binom{d}{h}^2 (e 4^r)^h K_{d-h}(\xi_{\mathcal P, \ell}).
\end{equation}
\end{proposition}

\begin{proof}
Write $\xi = \xi_{\mathcal{P}, \ell}$.
Choose a largest block $B \in \mathcal{P}$ and absorb the unitaries on all other blocks into $L$.\footnote{When $\mathcal{P} = \mathcal{P}_\varnothing$, set $B \coloneqq \varnothing$ instead ($D = 1$, $r = n$), so the middle factor $V_B$ is trivial.}
Thus $\xi$ is the distribution of $U = L (I_{2^r} \otimes V_B) R$, where $V_B$ is Haar on $\mathbf{SU}(D)$ ($D = 2^{|B|}$) and independent of the random matrices $L, R \in \mathbf{SU}(N)$ (after absorption, $L$ need no longer be a local circuit, which the argument below does not require).

Fix $q \in \operatorname{Poly}_d(N)$ with $\norm{q}_\eta = 1$. 
Conditional on $(L, R)$, the map $\tilde{q}_{L,R}: V \mapsto q(L(I_{2^r} \otimes V)R)$ belongs to $\operatorname{Poly}_d(D)$. 
Applying the lower bound of \cref{lem:polarization} with independent Haar unitaries $V_1, V_2\in\mathbf{SU}(D)$, we get:
\begin{equation*}
    \E_{V_B} \abs{\tilde{q}_{L,R}(V_B)}^2 
    \le
    \E_{V_1, V_2} \abs{\tilde q_{L,R}^{[h]}(V_1, V_2)}^2 .
\end{equation*} 
Define $X_i = L(I_{2^r} \otimes V_i)R$, we have $\tilde q_{L,R}^{[h]}(V_1, V_2)=q^{[h]}(X_1,X_2)$, where $q^{[h]}$ is defined from $q$ as in \cref{lem:polarization} (\cref{eq:polarization}). 
Averaging over $L$ and $R$, we get
\[
\E_{U \sim \xi} \abs{q(U)}^2 \le \E_{L, R, V_1, V_2} \abs{q^{[h]}(X_1, X_2)}^2.
\]

Next, conditional on $(L, R, V_1)$, the map $W \mapsto q^{[h]}(X_1, L W R)$ belongs to $\operatorname{Poly}_h(N)$. 
Using \cref{lem:restriction} to upgrade the $\mathbf{SU}(D)$ Haar average to  $\mathbf{SU}(N)$ Haar average, we get
\[
\E_{V_2} \abs{q^{[h]}\bigl(X_1, X_2 \bigr)}^2 \le (e 4^r)^h \, \E_{U_2 \sim \eta} \abs{q^{[h]}(X_1, U_2)}^2.
\]

Finally, for fixed $U_2$, the map $X_1 \mapsto q^{[h]}(X_1, U_2)$ has degree $d - h$ and $X_1 \sim \xi$. By definition of $K_{d-h}(\xi)$ and the upper bound of \cref{lem:polarization},
\begin{equation}\label{eq:polarization_finish}
\E_{X_1 \sim \xi, U_2 \sim \eta} \abs{q^{[h]}(X_1, U_2)}^2 \le K_{d-h}(\xi) \, \E_{U_1, U_2 \sim \eta} \abs{q^{[h]}(U_1, U_2)}^2 \le K_{d-h}(\xi) \binom{d}{h}^2.
\end{equation}
Combining the preceding three inequalities and taking the supremum over all $q \in \operatorname{Poly}_d(N)$ with $\norm{q}_\eta = 1$ proves \cref{eq:deletion}.
\end{proof}

\section{Upper Bounds}\label{sec:all-to-all-upper-bounds}

We now combine the single-step bounds (\cref{lem:partition_markov,prop:epoch}) and the degree-reduction bound (\cref{prop:deletion}) to upper bound $K_k(\mu_{2v})$ and hence prove the $k$-design property.

For each $d\leq k$, each $\ell\le v$, and each partition $\mathcal{P}$ of $[n]$, we examine the quantity $K_{d}(\xi_{\mathcal{P}, \ell})$. 
Our goal is to prove 
\begin{equation*}
    K_k(\xi_{\mathcal{P}_\varnothing, v})  \le 1+ \epsilon.
\end{equation*}

Under each step of the partition evolution, $K_d(\xi_{\mathcal{P}, \ell})$ only satisfies the non-increasing bound in \cref{lem:partition_markov}, whereas the decrease of (the exponential of) $Z(\mathcal{P})$ follows a more quantitative bound \cref{eq:epoch_contraction2}.
Therefore, we seek to bound the former by the latter.
In particular, we seek a two-parameter family of deterministic exponents $b_{d}(\ell) \ge 0$ ($0 \le d \le k,\ 0 \le \ell \le v$), where $\ell$ is the number of gates remaining on each side, such that
\[
K_d(\xi_{\mathcal{P}, \ell}) \le e^{b_d(\ell)} e^{\alpha Z(\mathcal{P})} \qquad \forall\text{partition } \mathcal{P}.
\]

In other words, we define
\begin{equation}\label{eq:def_bj}
b_{d}(\ell) \coloneqq \log \max\left\{ 1,\; \sup_{\mathcal{P} :\, r(\mathcal{P}) \ge 1} \frac{K_d(\xi_{\mathcal{P}, \ell})}{e^{\alpha Z(\mathcal{P})}} \right\} \ge 0,
\end{equation}
with $b_0(\ell) = 0$ for any $\ell$.
For $\mathcal{P}=\{[n]\}$, the bound holds because $K_d=1$ and $Z=0$.

For any partition $\mathcal{P}$ with $r(\mathcal{P}) \ge 1$, we have two ways to bound $K_d(\xi_{\mathcal{P}, \ell})$:
\begin{enumerate}[nosep]
    \item \emph{Running one step ($\ell \to \ell - 1$, $d$ fixed):} By \cref{lem:partition_markov,prop:epoch},
    \begin{equation}\label{eq:step_option}
    K_d(\xi_{\mathcal{P}, \ell})
    \le \E\bigl[ K_d(\xi_{\mathcal{P}', \ell-1}) \;\big|\; \mathcal{P} \bigr]
    \le e^{b_d(\ell-1)} \E\bigl[ e^{\alpha Z(\mathcal{P}')} \;\big|\; \mathcal{P} \bigr]
    \le e^{b_d(\ell-1) - c_1 Z(\mathcal{P}) / n} e^{\alpha Z(\mathcal{P})}.
    \end{equation}
    \item \emph{Reducing the degree ($d \to d - h$, $\ell$ fixed):} By \cref{prop:deletion} and $K_{d-h}(\xi_{\mathcal{P}, \ell}) \le e^{b_{d-h}(\ell)} e^{\alpha Z(\mathcal{P})}$, we get
    \begin{equation}\label{eq:del_option}
    K_d(\xi_{\mathcal{P}, \ell})
    \le \binom{d}{h}^2 (e 4^r)^h e^{b_{d-h}(\ell)} e^{\alpha Z(\mathcal{P})}.
    \end{equation}
    Here $r$ is as in \cref{prop:deletion}, so $r\le r(\mathcal P)+1$.
\end{enumerate}
We can choose between the two options by a free parameter $\tau \ge 1$ and the value of $Z(\mathcal{P})$:
\begin{itemize}[nosep]
    \item If $c_1 Z(\mathcal{P}) \ge \tau$, use \cref{eq:step_option}, then the ratio in \cref{eq:def_bj} is at most $e^{b_{d}(\ell-1) - \tau/n}$.
    \item If $c_1 Z(\mathcal{P}) < \tau$, then $r\le r(\mathcal{P})+1 = O(\tau)$ by \cref{eq:partition_deficit}. With $h = \min(d, \lceil k/\tau \rceil)$, we have $4^{r h} = e^{O(\tau h)}$ and $\binom{d}{h}^2 \le (e d/h)^{2h} = e^{O(\tau h)}$, so \cref{eq:del_option} shows that the ratio in \cref{eq:def_bj} is at most $e^{b_{d-h}(\ell) + C\tau h}$ for an absolute constant $C \ge 1$.
\end{itemize}
Taking the supremum over $\mathcal{P}$ in \cref{eq:def_bj}, we obtain an iteration relation:
\[
b_{d}(\ell) \le \max\Bigl\{ b_{d}(\ell-1) - \frac{\tau}{n},\; b_{d-h}(\ell) + C \tau h \Bigr\},\qquad \forall \tau \ge 1.
\]

The next lemma bounds $b_{d}(\ell)$ from the initial conditions using the above iteration relation.
\begin{lemma}\label{lem:scalar_recurrence}
Let $C \ge 1$ be an absolute constant, and let $b_{d}(\ell) \ge 0$ ($0 \le d \le k$, $\ell \ge 0$) satisfy $b_0 \equiv 0$ and $b_{d}(0) \le B_0$ for all $0 \le d \le k$, \revision{for some $B_0 \ge 0$.
There exists $T = O\bigl(n(k + \log(2 + B_0))\bigr)$ (depending only on $C, n, k, B_0$) such that if,} for every \revision{$1 \le d \le k$, $1 \le \ell \le T$}, and every $\tau \in \{1, 2, 4, \dots\}$,
\begin{equation}\label{eq:bj_recurrence}
b_{d}(\ell) \le \max\left\{ b_{d}(\ell-1) - \frac{\tau}{n},\; b_{d-h}(\ell) + C \tau h \right\},
\qquad h \coloneqq \min\bigl(d, \lceil k/\tau \rceil\bigr),
\end{equation}
\revision{then $b_k(T) \le C k$.}
\end{lemma}

\begin{proof}
We may assume $B_0 \ge C k$ without loss of generality (if not, replace $B_0$ by $Ck$).
We first record a uniform bound: 
\begin{equation*}
    b_{d}(\ell)\leq B_0 \qquad (d\leq k).
\end{equation*}
In fact, \cref{eq:bj_recurrence} with $\tau = 1$ gives $b_{d}(\ell) \le \max\{b_{d}(\ell-1),\, C d\}$; since $b_{d}(0) \le B_0$ and $C d \le Ck \le B_0$, induction on $\ell$ gives the result.

Set $L_0 \coloneqq \lceil 2 C n \rceil$, and $R \coloneqq 2^{\lceil \log_2 B_0 \rceil}$.
List the dyadic values $\tau = R, R/2, \dots, 2, 1$ in decreasing order, repeating each $\tau$ exactly $L_0 \lceil k/\tau \rceil$ times:
\begin{equation*}
    (\tau_1, \dots, \tau_L) = \bigl(\, \underbrace{R, \dots, R}_{L_0 \lceil k/R \rceil}, \;\dots,\; \underbrace{4, \dots\dots, 4}_{L_0 \lceil k/4 \rceil}, \; \underbrace{2, \dots\dots\dots, 2}_{L_0 \lceil k/2 \rceil}, \; \underbrace{1, \dots\dots\dots\dots, 1}_{L_0 k} \,\bigr).
\end{equation*}
Here the total length $L$ equals
\[
L = L_0 \sum_{\tau \in \{1, 2, 4, \dots, R\}} \left\lceil \frac{k}{\tau} \right\rceil = \revision{O\bigl( n (k + \log(2 + B_0)) \bigr)}.
\]
\revision{Set $T \coloneqq L_0 k + L = O\bigl(n(k + \log(2 + B_0))\bigr)$.}
For any $q\ge 0$, we define the normalized tail sum ($F(q) = 0$ if $q\ge L$):
\[
F(q) \coloneqq \frac{1}{n} \sum_{i = q+1}^L \tau_i.
\]
We prove by (double) induction that for any $d\leq k$ and \revision{$L_0 d \le \ell \le T$}, for $q \coloneqq \ell - L_0 d$,
\begin{equation}\label{eq:bj_ind}
b_{d}(\ell) \le C k + F(q).
\end{equation}

When $d = 0$, \cref{eq:bj_ind} holds since $b_0 \equiv 0$.
Now fix $d \ge 1$ and assume \cref{eq:bj_ind} holds for all degrees smaller than $d$. We prove \cref{eq:bj_ind} for $d$ by induction on $q = \ell - L_0 d \ge 0$.

\emph{Base case $q = 0$.} By definition of $F(q)$, $L_0$ and $R$, it is clear that $F(0) \ge \frac{L_0}{n} \left\lceil \frac{k}{R} \right\rceil R \geq B_0$. So the bound follows from $b_{d}(\ell) \le B_0$ proved above.

\emph{Induction step $q \ge 1$.} Assume \cref{eq:bj_ind} at $(d, \ell-1)$. We apply \cref{eq:bj_recurrence} with $\tau \coloneqq \tau_q$ if $q \le L$ and $\tau \coloneqq 1$ if $q > L$ and bound the two terms separately.
\begin{itemize}[nosep]
    \item \emph{First term.} By the hypothesis at $(d, \ell-1)$, we get
    \[
    b_{d}(\ell-1) - \frac{\tau}{n} \le C k + F(q-1) - \frac{\tau}{n} \le C k + F(q).
    \]
    The last step is due to  $F(q-1) - F(q) = \tau_q/n$ if $q \le L$, and $F(q-1) = F(q) = 0$ if $q > L$.
    \item \emph{Second term, $\tau = 1$ case.} Then $h = d$, so $b_{d-h}(\ell) + C\tau h = C d \le Ck$.
    \item \emph{Second term, $\tau \ge 2$ case.} Here we have $q \le L$.
    The entries $\tau_{q+1}, \dots, \tau_{q+L_0 h}$ must lie in the rest of the block of $\tau$'s or in the next block of $(\tau/2)$'s. Hence 
    \[
    F(q) - F(q + L_0 h) = \frac{1}{n} \sum_{i = q+1}^{q + L_0 h} \tau_i \ge \frac{L_0 \tau h}{2n} \ge C \tau h.
    \]
    Therefore, the hypothesis at degree $d - h < d$ gives
    \[
    b_{d-h}(\ell) + C\tau h \le C k + F(q + L_0 h) + C \tau h \le C k + F(q).
    \]
\end{itemize}
Combining three cases proves the bound at $(d, \ell)$.

Finally, \revision{evaluating \cref{eq:bj_ind} at $d = k$ and $\ell = T$ gives $F(T - L_0 k) = F(L) = 0$, hence $b_k(T) \le Ck$.}
\end{proof}

\begin{proposition}[Upper bound for unitary design]\label{prop:upper_assembly}
For every $\varepsilon \in (0, 1)$, the upper bound in \cref{thm:main} holds with $2v = O\bigl(n(\revision{4^n\log(1+k/4^n)} + \log n + \log \varepsilon^{-1})\bigr)$ circuit gates.
\end{proposition}
\begin{proof}
\revision{Write $k_* \coloneqq 4^n\log(1+k/4^n)$. First suppose $k\le 4^n$, so $k_*=\Theta(k)$.}
At $\ell = 0$, taking $h = d$ in \cref{eq:del_option} with $r \le n$ gives $b_{d}(0) \le B_0$ for all $d \le k$, with $B_0 = O(nk)$.
Together with the iteration relation established above, \cref{lem:scalar_recurrence} yields a $T = O\bigl(n(k + \log n)\bigr)$ such that $b_k(T) \le C k$, i.e.,
\begin{equation}\label{eq:T_bound}
K_k(\xi_{\mathcal{P}, T}) \le e^{\revision{C k_*}} e^{\alpha Z(\mathcal{P})} \qquad \text{for all } \mathcal{P}.
\end{equation}
\revision{
For $k>4^n=N^2$, take $T=0$. By Cauchy--Schwarz and the diagonal of the reproducing kernel in \cref{eq:reproducingkernelCauchy},
\[
K_k(\xi_{\mathcal P,0}) \le \binom{N^2+k-1}{k}
\le \bigl(e(1+k/N^2)\bigr)^{N^2} \le e^{C k_*},
\]
so \cref{eq:T_bound} holds in both cases with $T=O(n(k_*+\log n))$.
}
When $Z(\mathcal P)=0$ we have $K_k(\xi_{\mathcal P,T})=1$. Otherwise $Z(\mathcal P)\ge\delta$ by \cref{eq:partition_deficit}, and $e^{\alpha Z(\mathcal P)} \le (e^{\alpha Z(\mathcal P)}-1)/(1-e^{-\alpha\delta})$. Thus, with the absolute constant $c \coloneqq (1-e^{-\alpha\delta})^{-1}$,
\[
K_k(\xi_{\mathcal P,T})-1 \le c e^{\revision{C k_*}}\bigl(e^{\alpha Z(\mathcal P)}-1\bigr).
\]

Now we upper bound the r.h.s. for $\mathcal P_w$, the (random) partition resulting from $w \coloneqq \bigl\lceil \frac{n}{c_1}\bigl(\revision{C k_*} + \log\frac{2cn}{\varepsilon}\bigr) \bigr\rceil$ steps from the initial all-singleton partition $\mathcal{P}_0 = \mathcal{P}_\varnothing$.\footnote{Note that, while our ultimate goal is to bound $K_k(\xi_{\mathcal{P}_\varnothing, v}) - 1$, the $e^{\alpha Z(\mathcal P_{\varnothing})}-1$ itself is exponential large. }

Set $\theta \coloneqq 1 - \frac{c_1}{\alpha n}$. For any $0 < \beta \le \alpha$, Jensen's inequality for the concave map $x \mapsto x^{\beta/\alpha}$ and \cref{eq:epoch_contraction2} give
\[
\E\bigl[e^{\beta Z(\mathcal{P}')} \mid \mathcal{P}\bigr] \le \Bigl(\E\bigl[e^{\alpha Z(\mathcal{P}')} \mid \mathcal{P}\bigr]\Bigr)^{\beta/\alpha} \le e^{\beta\theta Z(\mathcal{P})}.
\]
Applying this iteratively and using $\theta^w \le e^{-c_1 w/(\alpha n)}$, gives
\[
\E\bigl[ e^{\alpha Z(\mathcal{P}_w)}-1 \bigr]
\le \exp\Bigl( \alpha Z(\mathcal{P}_0) e^{-c_1 w / (\alpha n)} \Bigr) - 1
\le \exp\Bigl( 2\alpha n \, e^{-c_1 w / n} \Bigr) - 1
\le c^{-1} e^{-\revision{C k_*}} \varepsilon.
\]

Finally, consider a circuit with total length $2v = 2(w + T)$.
Applying \cref{lem:partition_markov} across the first $w$ steps and then \cref{eq:T_bound} at $\mathcal{P}_w$ gives
\[
K_k(\mu_{2v}) - 1 \le \E\bigl[ K_k(\xi_{\mathcal{P}_w, T}) - 1 \bigr] \le c e^{\revision{C k_*}} \E\bigl[ e^{\alpha Z(\mathcal{P}_w)}-1 \bigr] \le \varepsilon,
\]
which completes the proof by \cref{prop:pos_reduction}.

\end{proof}

\section{1D Brickwall Circuits}\label{sec:brickwall}

For convenience, throughout the brickwall proofs we take $n=2n_0$ and suppress integer rounding.\footnote{For odd $n$, take the last cell to be a singleton and replace $O$ by $OP_{\{n\}}$, which leaves $OE$ and $EO$ unchanged.} For the upper bound we start with the odd matching $E_{\mathrm{odd}} = \{\{1,2\}, \{3,4\}, \dots\}$ and take depth $4v+1$. 
In the partition argument we also take $k=m^2$ sufficiently large.\footnote{For the upper bound, we may round $k$ up to the next square, since a $k'$-design is also a $k$-design for $k'\ge k$ and $\lceil\sqrt{k}\rceil^2=O(k)$. 
We may also adjust the depth by a constant number of layers, since appending independent gates preserves the design condition.}
We denote $s \coloneqq \lfloor k^{1/4} \rfloor$.
In this section, the symbols $\mathcal{P}$, $Q_{\mathcal{P}}$, and $Z(\mathcal{P})$ are redefined for 1D brickwall circuits.

\subsection{Partitions}
We use the basic cells $D_i=\{2i-1,2i\}$ for $1\le i\le n_0$.
Let 
\begin{equation*}
    O \coloneqq \prod_{i=1}^{n_0} P_{D_i},\qquad E \coloneqq \prod_{e \in E_{\mathrm{even}}} P_e.
\end{equation*} 
Define $\Mom=OE$, then we can write the moment operator of a brickwall circuit in the symmetric form
\begin{equation}\label{eq:bw-4h1}
\Mom_{\mu_{4v+1}^{\revision{\mathrm{bw}}}} = \Mom^v O (\Mom^*)^v.
\end{equation}

Just as the all-to-all proof places an operator $Q_{\mathcal{P}}$ between two symmetric circuit halves, here we will allow the middle operator $O$ to take values in a larger class.
We will consider general partition of $[n]$ into intervals that is compatible with the cells $D_i$ (i.e., the cuts of the partition must be placed to the right to even sites).
Each such partition is uniquely determined by its set of cuts $S \subseteq [n_0 - 1]$, where $i \in [n_0 - 1]$ marks the cut between $D_i$ and $D_{i+1}$, located to the right of site $2i$.

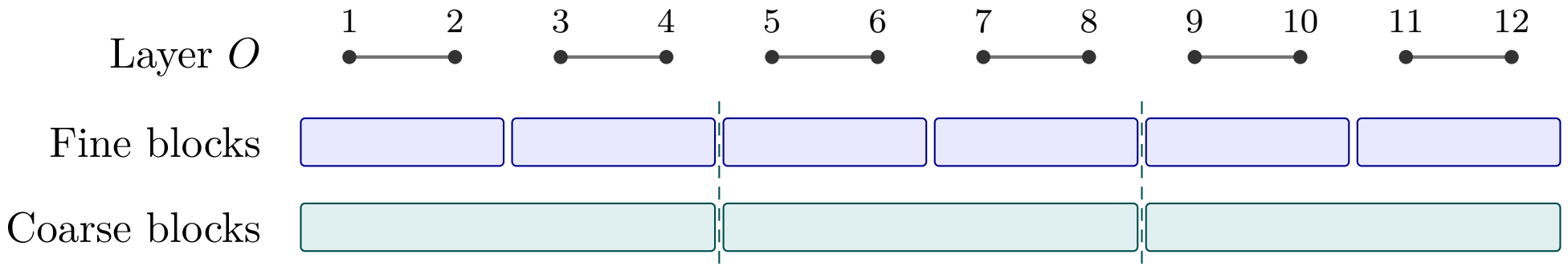
\begin{figure}[!htbp]
\centering
\begin{tikzpicture}[x=.87cm,y=.70cm,font=\small,
    fine/.style={draw=blue!55!black,fill=blue!9},
    coarse/.style={draw=teal!60!black,fill=teal!12}]
    \node[anchor=east] at (-.18,2.10) {Layer $O$};
    \node[anchor=east] at (-.18,1.10) {Fine blocks};
    \node[anchor=east] at (-.18,.10) {Coarse blocks};

    \foreach \l/\r in {0/2,2/4,4/6,6/8,8/10,10/12}
        \draw[fine,rounded corners=1pt] (\l+.04,.82) rectangle (\r-.04,1.38);
    \foreach \l/\r in {0/4,4/8,8/12}
        \draw[coarse,rounded corners=1pt] (\l+.04,-.18) rectangle (\r-.04,.38);
    \foreach \x in {4,8}
        \draw[teal!65!black,densely dashed] (\x,1.58) -- (\x,-.36);

    \foreach \x in {.5,2.5,4.5,6.5,8.5,10.5}
        \draw[black!55,thick] (\x,2.10) -- (\x+1,2.10);
    \foreach \i in {1,...,12} {
        \fill[black!80] (\i-.5,2.10) circle[radius=1.65pt];
        \node[above=2pt,font=\scriptsize] at (\i-.5,2.10) {$\i$};
    }
\end{tikzpicture}
\caption{A state $\mathcal{P} = (S_{\mathrm{c}}, S_{\mathrm{f}})$ on $n_0 = 6$ basic cells ($n = 12$) with $|S_{\mathrm{c}}| = 2$ coarse cuts and $|S_{\mathrm{f}}| = 5$ fine cuts.}
\label{fig:bw-partitions}
\end{figure}

\begin{definition}[middle operator]\label{def:aligned_partition}
A \emph{state} $\mathcal{P}$ is a pair of nested cut sets $\mathcal{P} = (S_{\mathrm{c}}, S_{\mathrm{f}})$ such that $S_{\mathrm{c}} \subseteq S_{\mathrm{f}} \subseteq [n_0 - 1]$.
For a state $\mathcal{P} = (S_{\mathrm{c}}, S_{\mathrm{f}})$, we define the middle operator by
\begin{equation}\label{eq:bw-moment_xi_partition}
Q_{\mathcal{P}} \coloneqq
\left(\prod_{I\text{ fine}} P_I\right)
\left(\prod_{I\text{ coarse}} P_{I,s}\right),
\end{equation}
where the fine and coarse blocks are induced by $S_{\mathrm{f}}$ and $S_{\mathrm{c}}$, respectively.
Here $P_I$ is the Haar projection on $I$, and $P_{I,s}$ is defined in \cref{def:PIs}.
\end{definition}
Conceptually, each state corresponds to a pair of partitions such that the one corresponding to $S_c$ is the coarse graining of a finer partition (corresponding of $S_f$).
See \cref{fig:bw-partitions} for an illustration.
We remark that the two products in \cref{eq:bw-moment_xi_partition} commute because every pair of intervals is either disjoint or nested.

As in the all-to-all case, we place $Q_{\mathcal P}$ between a circuit moment operator and its adjoint.
For $\ell \ge 0$, we define\footnote{Note that, different from the all-to-all case, here the auxiliary operator $\mathbf M_{\mathcal P,\ell}$ need not be the moment operator of any probability measure on unitaries. We therefore define $K_d(\mathcal P,\ell)$ directly using positive test matrices.}
\begin{equation*}
\begin{aligned}
\Mom_{\mathcal{P}, \ell} &\coloneqq \Mom^\ell Q_{\mathcal{P}} (\Mom^*)^\ell, \\
K_d(\mathcal{P}, \ell) &\coloneqq
\sup_{\substack{X \in \mathcal{A}_d,\, X \succeq 0 \\ \norm{q_X}_\eta = 1}}
\Tr\bigl((X \otimes \bar{X}) \Mom_{\mathcal{P}, \ell}\bigr),
\qquad
K_0(\mathcal{P}, \ell) \coloneqq 1.\label{eq:KdPl}
\end{aligned}
\end{equation*}
The special case $\mathcal{P}_{\mathrm{in}} \coloneqq ([n_0 - 1], [n_0 - 1])$ corresponds to two identical, finest partition.
Hence, we have $Q_{\mathcal{P}_{\mathrm{in}}} = O$, so $\Mom_{\mathcal{P}_{\mathrm{in}}, v} = \Mom_{\mu_{4v+1}^{\revision{\mathrm{bw}}}}$ by \cref{eq:bw-4h1}.
On the other hand, for the coarsest partition $\mathcal P=(\varnothing,\varnothing)$, we get $P_{[n]}$, the moments operator for Haar random distribution.

\subsection{Irrep-Dependent Spectral Gap}\label{app:bw-gap}

For any contiguous union of basic cells $I = D_a \cup \cdots \cup D_b$, let 
\begin{equation}\label{eq:OIEIdef}
    O_I \coloneqq \prod_{i=a}^b P_{D_i},\quad E_I \coloneqq \prod_{e \in E_{\mathrm{even}},\, e \subseteq I} P_e
\end{equation}
be the moment operators of the odd and even matching layers restricted to $I$, and set 
\begin{equation*}
    T_I \coloneqq O_I E_I O_I.
\end{equation*}
The uniform gap bound of~\cite{BaerHaah} holds with $\gamma=16/25$ by~\cite{DongFan}, since $T_I=(E_I O_I)^*(E_I O_I)$. Thus, uniformly in the interval length $|I|$,
\begin{equation}\label{eq:bw-baer-haah}
T_I \preceq P_I + \gamma (O_I - P_I).
\end{equation}
This uniform gap controls the failure probability of merging a fine-grained interval into a single Haar block $P_I$.

This bound is uniform in all irreps.
Unfortunately, this estimate is not sufficient for our purpose. 
Our argument will require an irrep-dependent strengthening of the spectral gap.
Its proof is deferred to \cref{app:spectral-gap}.

\begin{definition}\label{def:PIs}
For any integer $k\ge 0$ and any interval $I$ of dimension $D=2^{|I|}$, the \emph{mixed tensor representation of bidegree $(k,k)$} is $U\mapsto U^{\otimes k}\otimes\overline{U}^{\otimes k}$ for $U\in\mathbf{SU}(D)$, acting trivially outside $I$. 
Since global phases cancel in balanced mixed tensor representations, we use $\mathbf{SU}(D)$ and $\mathbf{U}(D)$ interchangeably in this setting.
For an irrep that can occur in some mixed tensor representation, its \emph{least balanced degree} is the smallest $d\ge 0$ for which it occurs in bidegree $(d,d)$ (zero for the trivial irrep). 

In bidegree $(k,k)$, let $P_{I,s}^{(k)}$ be the orthogonal projection onto the sum of the irreducible subspaces of least balanced degree at most $s$.
Then
\[
P_{I,0}^{(k)} = P_I^{(k)},\qquad P_{I,s}^{(k)} = I \quad (s\ge k),
\]
where $P_I^{(k)}$ is the Haar projection on $I$ in bidegree $(k,k)$.
We omit the superscript $(k)$ when $k$ is clear from context.
\end{definition}

\begin{theorem}[Irrep-dependent brickwall spectral gap]\label{thm:bw-degree-gap}
For every basic-cell interval $I$ and every integer $s \ge 0$,
\begin{equation}\label{eq:bw-degree-gap}
T_I \preceq O_I P_{I, s} + q_s (O_I - O_I P_{I, s}),
\qquad
q_s \le \frac{C}{(1 + s)^{c}},
\end{equation}
where $C, c > 0$ are absolute constants. 
Equivalently, on every irreducible subspace of $\mathbf{U}(2^{|I|})$ of least balanced degree $d \ge 1$, the operator $T_I$ has norm at most $C(1 + d)^{-c}$, uniformly in $|I|$.
\end{theorem}
For fixed system size, qualitative decay as $d\to\infty$ already follows from a general result on compact Lie groups~\cite{Yuncken} and was also proved directly for brickwall circuits in~\cite{DongFan}. Our bound is polynomial in $d$ and uniform in the system size.
This theorem allows us to merge coarse intervals into low-degree blocks $P_{I, s}$ with a failure probability that decays polynomially in the degree cutoff $s$.

\subsection{Markov Chain of Partitions}

Similar to the all-to-all proof, we introduce a markov chain of partitions that captures and controls the evolution of the moment operators.

We motivate the evolution by the following observations (for motivation only). 
\begin{enumerate}
    \item When $\Mom = OE$ acts on (the $Q$ operator for) a partition with a cut between $D_i$ and $D_{i+1}$, the two-qubit projection $P_e$ in $E$ on the edge $e = \{2i, 2i+1\}$ crosses that cut, and applying $O$ restores the projections $P_{D_i}$ and $P_{D_{i+1}}$. 
    Hence a cut at $i$ may evolve into 3 cuts: $i-1,i,i+1$.
    In general, for a cut set $S \subseteq [n_0 - 1]$, we should consider its $1$-neighborhood,
\[
N(S) \coloneqq \bigl\{i \in [n_0 - 1] : \operatorname{dist}(i, S) \le 1\bigr\}.
\]
    \item We would like the partition dynamics to converge to the coarsest partition, and hence should prevent $N(S)$ to be too large compared to $S$.
    To do so, we may consider $S$ that is \emph{$\Delta$-thick}: 
as a subset of $[n_0 - 1]$, a set $S$ is called $\Delta$-thick if every maximal contiguous subset of $S$ contains at least $\Delta$ elements.
(Here $\Delta$ is an absolute constant chosen later.)
Every $\Delta$-thick cut set $S$ satisfies
\begin{equation}\label{eq:bw-C2-size}
|N(S)| \le \left(1 + \frac{2}{\Delta}\right)|S|.
\end{equation}
    \item In the actual circuit, random gates are independent across non-overlapping spatial regions.
    Accordingly, the cut dynamics should preserve this spatial independence, at least at large scale.
    However, maintaining $\Delta$-thickness precludes the simplest choice, i.e., allowing each cut to evolve independently.
    Instead, we group the cuts into intervals of size $\sim \Delta$ and allow each group to be retained or deleted as a whole.
\end{enumerate}

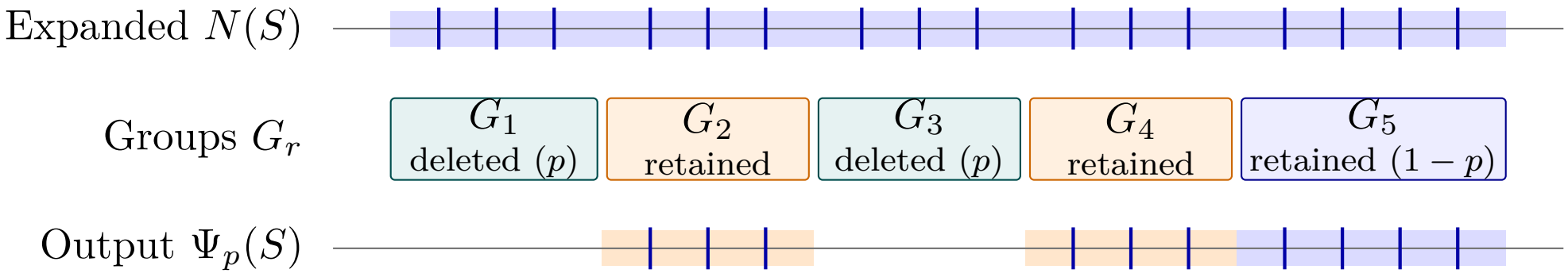
\begin{figure}[!htbp]
\centering
\begin{tikzpicture}[x=.80cm,y=.92cm,font=\small]
    \node[anchor=east] at (-.14,2.45) {Expanded $N(S)$};
    \node[anchor=east] at (-.14,1.45) {Groups $G_r$};
    \node[anchor=east] at (-.14,.46) {Output $\Psi_p(S)$};

    \fill[blue!14] (.60,2.29) rectangle (12.20,2.61);
    \draw[black!55] (0,2.45) -- (12.80,2.45);
    \foreach \x in {1.10,1.70,2.30, 3.30,3.90,4.50, 5.50,6.10,6.70, 7.70,8.30,8.90, 9.90,10.50,11.10,11.70}
        \draw[blue!65!black,thick] (\x,2.26) -- (\x,2.64);

    \draw[teal!60!black,fill=teal!10,rounded corners=1pt] (.60,1.08) rectangle (2.75,1.82);
    \draw[orange!80!black,fill=orange!12,rounded corners=1pt] (2.85,1.08) rectangle (4.95,1.82);
    \draw[teal!60!black,fill=teal!10,rounded corners=1pt] (5.05,1.08) rectangle (7.15,1.82);
    \draw[orange!80!black,fill=orange!12,rounded corners=1pt] (7.25,1.08) rectangle (9.35,1.82);
    \draw[blue!55!black,fill=blue!7,rounded corners=1pt] (9.45,1.08) rectangle (12.20,1.82);

    \node[align=center] at (1.68,1.45) {$G_1$\\[-2pt]\scriptsize deleted ($p$)};
    \node[align=center] at (3.90,1.45) {$G_2$\\[-2pt]\scriptsize retained};
    \node[align=center] at (6.10,1.45) {$G_3$\\[-2pt]\scriptsize deleted ($p$)};
    \node[align=center] at (8.30,1.45) {$G_4$\\[-2pt]\scriptsize retained};
    \node[align=center] at (10.82,1.45) {$G_5$\\[-2pt]\scriptsize retained ($1-p$)};

    \fill[orange!20] (2.80,.30) rectangle (5.00,.62);
    \fill[orange!20] (7.20,.30) rectangle (9.40,.62);
    \fill[blue!14] (9.40,.30) rectangle (12.20,.62);
    \draw[black!55] (0,.46) -- (12.80,.46);
    \foreach \x in {3.30,3.90,4.50, 7.70,8.30,8.90, 9.90,10.50,11.10,11.70}
        \draw[blue!65!black,thick] (\x,.27) -- (\x,.65);
\end{tikzpicture}
\caption{Each contiguous interval of $N(S)$ is partitioned into groups $G_r$ of $\Delta$ to $2\Delta-1$ cuts. 
Each odd-indexed group is independently deleted with probability $p$. (Here, $G_1$ and $G_3$ are deleted, while $G_5$ is retained.) The even-indexed groups ($G_2$ and $G_4$, in orange) are always retained to separate the odd-indexed groups.}
\label{fig:bw-fine-update}
\end{figure}

Now we formally define a Markov chain over $\Delta$-thick states $\mathcal P=(S_c,S_f)$.
Let $q_0 \coloneqq \gamma < 1$ and $q_{s} \le C(1+s)^{-c}$ be the spectral parameters from \cref{eq:bw-baer-haah} and \cref{thm:bw-degree-gap}, and set 
\begin{equation*}
    p_0 \coloneqq 1 - \sqrt{q_0} > 0,\quad p_{s} \coloneqq 1 - \sqrt{q_{s}}.
\end{equation*}
\begin{definition}[partition evolution, brickwall]\label{def:bw-evolution}
For any $\Delta$-thick cut set $S \subseteq [n_0 - 1]$ and any merge probability $p \in [0, 1]$, define a random $\Delta$-thick cut set $\Psi_p(S) \subseteq N(S)$ (with $\Psi_p(\varnothing) \coloneqq \varnothing$) by the following steps:
\begin{enumerate}[nosep]
    \item \emph{Regrouping:} Partition each maximal contiguous interval of $N(S)$ from left to right into contiguous groups of $\Delta$ cuts each.
    (Any remainder of fewer than $\Delta$ cuts at the right end are included into the preceding group, so the last group can have size up to $2\Delta - 1$). 
    Number all resulting groups from left to right across the chain as $G_1, \dots, G_{n_{\mathrm{grp}}}$.
    \item \emph{Alternating sampling:} 
    For each odd number $r\leq n_{\mathrm{grp}}$, independently, we delete the entire group $G_r$ with probability $p$ or retain it with probability $1 - p$ (see \cref{fig:bw-fine-update}).
    For each even number $r\leq n_{\mathrm{grp}}$, we retain $G_r$.
\end{enumerate}
For any $\Delta$-thick state $\mathcal{P} = (S_{\mathrm{c}}, S_{\mathrm{f}})$, define the random next state $\mathcal{P}' = (S_{\mathrm{c}}', S_{\mathrm{f}}')$ by applying $\Psi$ independently for $S_{\mathrm{c}}$ and $S_{\mathrm{f}}$ with parameters $p_s$ and $p_0$:
\begin{equation}\label{eq:bw-joint-Phi}
S_{\mathrm{c}}' \coloneqq \Psi_{p_{s}}(S_{\mathrm{c}}),
\qquad
S_{\mathrm{f}}' \coloneqq \Psi_{p_0}(S_{\mathrm{f}}) \cup N(S_{\mathrm{c}}).
\end{equation}
\end{definition}
It follows by definition that $\mathcal P'$ is also a $\Delta$-thick state and that $S_{\mathrm{f}}' \subseteq N(S_{\mathrm{f}})$ (so every cut lies within distance $1$ of $S_{\mathrm{f}}$).

As in the all-to-all proof, the core property of this Markov evolution is twofold (\cref{prop:bw-step}): 1) conjugating the middle operator $Q_{\mathcal P}$ by one brickwall period is dominated in positive semidefinite order by the middle operator $Q_{\mathcal{P}'}$ of the next state on average, $\Mom Q_{\mathcal{P}} \Mom^* \preceq \E[Q_{\mathcal{P}'} \mid \mathcal{P}]$; 
2) there exists a potential function $Z$ that contracts in exponential moment.

Define $Z$ as a function of the cut counts $|S_{\mathrm{c}}|$ and $|S_{\mathrm{f}}|$:
\begin{equation}\label{eq:bw-Z-def}
Z(\mathcal{P}) \coloneqq u \log(1+s)\, |S_{\mathrm{c}}| + v_0 |S_{\mathrm{f}}|,
\end{equation}
where $u, v_0 > 0$ are absolute constants chosen below and $s = \lfloor k^{1/4} \rfloor$ as earlier. 

\begin{proposition}[One step of partition evolution]\label{prop:bw-step}
For any $\Delta$-thick state $\mathcal{P} = (S_{\mathrm{c}}, S_{\mathrm{f}})$ and $\Mom = OE$, the random $\Delta$-thick state $\mathcal{P}' = (S_{\mathrm{c}}', S_{\mathrm{f}}')$ from \cref{def:bw-evolution} satisfies
\begin{equation}\label{eq:bw-one_step_QP}
\begin{aligned}
\Mom Q_{\mathcal{P}} \Mom^* &\preceq \E\bigl[Q_{\mathcal{P}'} \;\big|\; \mathcal{P}\bigr],\\
\E\bigl[e^{2 Z(\mathcal{P}')} \;\big|\; \mathcal{P}\bigr] &\le e^{2 \theta Z(\mathcal{P})},
\end{aligned}
\end{equation}
where $\Delta \ge 2$ is a sufficiently large absolute integer, and $u, v_0 > 0$ and $\theta \in (0, 1)$ are absolute constants.
\end{proposition}
The proof of \cref{prop:bw-step} is given in \cref{app:markov-step}.

\begin{corollary}\label{lem:bw-markov}
 For every $\Delta$-thick state $\mathcal{P}$, every degree $d \ge 1$, and every $\ell \ge 1$, the random state $\mathcal{P}'$ from \cref{def:bw-evolution} satisfies
\begin{equation}\label{eq:bw-markov}
K_d(\mathcal{P}, \ell) \le \E\bigl[K_d(\mathcal{P}', \ell - 1) \;\big|\; \mathcal{P}\bigr].
\end{equation}
\end{corollary}
\begin{proof}
Since $\Mom^\ell = \Mom^{\ell-1} \Mom$, conjugating the first inequality in \cref{eq:bw-one_step_QP} by $\Mom^{\ell-1}$ gives $\Mom_{\mathcal{P}, \ell} \preceq \E[\Mom_{\mathcal{P}', \ell-1} \mid \mathcal{P}]$. Testing against $X\otimes\bar X\succeq 0$ and taking the supremum over admissible $X$ gives \cref{eq:bw-markov}.
\end{proof}

\subsection{Degree Reduction}\label{subsec:bw-degree-reduction}

As in the all-to-all proof, we need a degree-reduction inequality that bounds $K_d(\mathcal{P}, \ell)$ in terms of a smaller $d$ and the same $\ell$.

\begin{proposition}[Degree reduction, brickwall]\label{prop:bw-deletion}
 For every state $\mathcal{P} = (S_{\mathrm{c}}, S_{\mathrm{f}})$ with $a \coloneqq |S_{\mathrm{c}}|$ and $f \coloneqq |S_{\mathrm{f}}|$, every $1 \le h \le d \le k$, and every $\ell \ge 0$,
\begin{equation}\label{eq:deletion-cuts}
K_d(\mathcal{P}, \ell)
\le \exp\!\Bigl(C \log(ed) \bigl[s(f - a) + h a\bigr]\Bigr)\, K_{d-h}(\mathcal{P}, \ell),
\end{equation}
where $C > 0$ is an absolute constant.
\end{proposition}

Compared with the degree-reduction inequality in the all-to-all proof, the proposition above introduces two refinements.
First, the number of qubits outside the largest block, $r$, is replaced by the coarse cut count $a$ (with a multiplicative $\log(ed)$ factor).
This is essential in 1D, where even a single cut can leave $\Omega(n)$ qubits outside the largest block.
Second, because each coarse interval carries the low-degree projection $P_{I,s}$, upgrading every coarse block to an exact Haar block incurs a one-time cost $O(s(f-a)\log(ed))$ independent of $h$ (rather than, naively, $O(hf\log(ed))$); the proof in \cref{app:degree-reduction} passes through this exact-Haar state and then returns to $\mathcal{P}$ by operator monotonicity.

\subsection{Upper Bound}\label{subsec:bw-upper-bound}
We now combine \cref{prop:bw-step,lem:bw-markov,prop:bw-deletion} to prove the depth upper bound $O\bigl(k + \log(n/\varepsilon)\bigr)$.
Following the all-to-all argument in \cref{sec:all-to-all-upper-bounds}, we first show that there exists $T = O(k)$ such that every $\Delta$-thick state $\mathcal{P}_0$ satisfies
\begin{equation}\label{eq:bw-T_bound}
K_k(\mathcal{P}_0, T) \le e^{2 Z(\mathcal{P}_0)}.
\end{equation}

If $Z(\mathcal{P}_0) = 0$, then $Q_{\mathcal{P}_0} = P_{[n]}$ and $K_k(\mathcal{P}_0, T) = 1$, so \cref{eq:bw-T_bound} holds trivially.
Assume therefore that $Z_0 \coloneqq Z(\mathcal{P}_0) > 0$.
Recall $k = m^2$, $s = \lfloor k^{1/4} \rfloor$, and set $c_* \coloneqq 1 - \theta > 0$, where $\theta \in (0, 1)$ is the contraction rate in \cref{prop:bw-step}.
Fix an integer $T \le k^2$ to be chosen below, and for each $0 \le \ell \le T$, let $\mathcal{S}_\ell$ be the set of $\Delta$-thick states reachable from $\mathcal{P}_0$ in $T - \ell$ steps of \cref{def:bw-evolution}.
We track degrees in multiples of $m$ and define, in analogy with \cref{eq:def_bj},
\[
\widetilde{b}_i(\ell) \coloneqq
\frac{k}{Z_0} \log \max\left\{ 1,\; \sup_{\mathcal{P} \in \mathcal{S}_\ell}
\frac{K_{im}(\mathcal{P}, \ell)}{e^{Z(\mathcal{P})}} \right\},
\qquad 0 \le i \le m,
\]
with $\widetilde{b}_0(\ell) = 0$.

For each $\mathcal{P} = (S_{\mathrm{c}}, S_{\mathrm{f}}) \in \mathcal{S}_\ell$, $1 \le i \le m$, and $1 \le h \le i$, we compare the brickwall counterparts of \cref{eq:step_option,eq:del_option}:
\begin{enumerate}[nosep]
    \item \emph{Running one step ($\ell \to \ell - 1$):} By \cref{lem:bw-markov}, \cref{prop:bw-step}, and Jensen's inequality ($\E[e^{Z(\mathcal{P}')} \mid \mathcal{P}] \le \E[e^{2Z(\mathcal{P}')} \mid \mathcal{P}]^{1/2} \le e^{\theta Z(\mathcal{P})}$),
    \[
    K_{im}(\mathcal{P}, \ell)
    \le \E\bigl[K_{im}(\mathcal{P}', \ell - 1) \;\big|\; \mathcal{P}\bigr]
    \le e^{\frac{Z_0}{k}\widetilde{b}_i(\ell - 1) - c_* Z(\mathcal{P})}\, e^{Z(\mathcal{P})}.
    \]
    \item \emph{Reducing the degree ($im \to (i - h)m$):} Apply \cref{eq:deletion-cuts} to delete $hm$ copies, with $a = |S_{\mathrm{c}}|$ and $f = |S_{\mathrm{f}}|$.
    Since $s\log(ek) = O(m)$, $\log(ek) = O(\log(1+s))$, and $Z(\mathcal{P}) = u\log(1+s)\,a + v_0 f$, both terms in \cref{eq:deletion-cuts} are at most $A h m Z(\mathcal{P})$ for an absolute constant $A \ge 1$, giving
    \[
    K_{im}(\mathcal{P}, \ell) \le e^{\frac{Z_0}{k}\widetilde{b}_{i-h}(\ell) + 2 A h m Z(\mathcal{P})}\, e^{Z(\mathcal{P})}.
    \]
\end{enumerate}

For any $\tau \in \{1, 2, 4, \dots\}$ and $h \coloneqq \min(i, \lceil m/\tau \rceil)$, apply the first bound if $c_* \frac{k}{Z_0} Z(\mathcal{P}) \ge \frac{\tau}{m}$ and the second otherwise.
Taking the supremum over $\mathcal{P} \in \mathcal{S}_\ell$ gives
\[
\widetilde{b}_i(\ell) \le
\max\left\{
\widetilde{b}_i(\ell - 1) - \frac{\tau}{m},\;
\widetilde{b}_{i-h}(\ell) + \frac{2A}{c_*} \tau h
\right\}.
\]

To bound $\widetilde{b}_i(0)$, note that each step enlarges $S_{\mathrm{f}}$ by distance at most $1$, so every $\mathcal{P} \in \mathcal{S}_0$ satisfies $|S_{\mathrm{f}}| \le (2T + 1)|S_{\mathrm{f}, 0}| = O\bigl((T + 1) Z_0\bigr)$ and hence $Z(\mathcal{P}) = O\bigl((T + 1)\log(ek)\, Z_0\bigr)$ by \cref{eq:bw-Z-def}.
Applying the degree-reduction bound at $\ell = 0$ with $h = i \le m$ and $T \le k^2$ gives $\widetilde{b}_i(0) \le B_0$ for some $B_0 = O\bigl(k^4 \log(ek)\bigr)$ independent of $n$ and $T$.
Applying \cref{lem:scalar_recurrence} with both $n$ and $k$ replaced by $m$, and with initial bound $B_0$, we obtain a $T = O\bigl(m(m + \log(2 + B_0))\bigr) = O(k)$ (which satisfies $T \le k^2$ for large $k$) such that $\widetilde{b}_m(T) \le C m$.
Hence $\frac{Z_0}{k}\widetilde{b}_m(T) = O(Z_0/m) \le Z_0$, which yields \cref{eq:bw-T_bound}.

Finally, start from $\mathcal{P}_{\mathrm{in}} = ([n_0 - 1], [n_0 - 1])$, where $Z(\mathcal{P}_{\mathrm{in}}) = O(n \log(ek))$, and let $\mathcal{P}_0$ be the random state after $w$ steps of \cref{prop:bw-step}.
As in \cref{prop:upper_assembly}, here for $w = O\bigl(\log(n \log(ek)/\varepsilon)\bigr)$,
\[
\E\bigl[e^{2 Z(\mathcal{P}_0)} - 1\bigr] \le \exp\bigl(2 \theta^w Z(\mathcal{P}_{\mathrm{in}})\bigr) - 1 \le \varepsilon.
\]
Setting $t \coloneqq 4(w + T) + 1 = O\bigl(k + \log(n/\varepsilon)\bigr)$ and combining \cref{lem:bw-markov} over the first $w$ steps with \cref{eq:bw-T_bound} yields
\[
K_k(\mu_t^{\mathrm{bw}}) - 1
= K_k(\mathcal{P}_{\mathrm{in}}, w + T) - 1
\le \E\bigl[K_k(\mathcal{P}_0, T) - 1\bigr]
\le \E\bigl[e^{2 Z(\mathcal{P}_0)} - 1\bigr] \le \varepsilon.
\]
By \cref{prop:pos_reduction}, the circuit forms a relative $\varepsilon$-approximate $k$-design in $t$ layers.

\paragraph{Large degrees.}
For $k\le 2^n$, the bound above suffices for \cref{thm:main-bw} since $2^{nk}\le D_k(2^n)\le 2^{2nk}$.
For $k\ge 2^n$, we can apply the irrep-dependent spectral gap \cref{thm:bw-degree-gap} directly to the full chain.

Let $\Pi_d=P_{[n],d}^{(k)}-P_{[n],d-1}^{(k)}$ on $k$ copies. Combining \cref{eq:bw-baer-haah,eq:bw-degree-gap} gives, for $r\ge 1$,
\[
\Mom_{\mu_{2r+1}^{\mathrm{bw}}}-P_{[n]}
=T_{[n]}^r-P_{[n]}\preceq\sum_{d=1}^k (1+d)^{-cr}\Pi_d
\]
(here, we have decreased $c>0$ to demand $C\leq 1$ in \cref{eq:bw-degree-gap}).
For any normalized positive test $X$ in \cref{eq:def_Kj2}, Schur orthogonality gives
\[
\Tr((X\otimes\bar X)\Pi_d)
=\int |q_X(U)|^2 \sum_{\pi} d_\pi\overline{\chi_\pi(U)}\,d\eta(U)
\le \sum_\pi d_\pi^2 \le D_d(N)^2 .
\]
The sum runs over inequivalent irreps $\pi$ of least balanced degree $d$, with $d_\pi=\dim\pi$. Their matrix coefficients are linearly independent and lie in the span of products $f\bar g$ with $f,g\in\operatorname{Poly}_d(N)$.

The ratio $A_d=\log_{1+d}D_d(N)$ is nondecreasing in $d$. Indeed, $D_d(N)=\prod_{i=1}^{N^2-1}(1+d/i)$. Each function $f_i(x)=\log(1+(e^x-1)/i)$ is convex with $f_i(0)=0$, so $f_i(x)/x$ is nondecreasing for $x>0$. Take $x=\log(1+d)$ and sum over $i$. Thus
\[
K_k(\mu_{2r+1}^{\mathrm{bw}})-1
\le \sum_{d=1}^k (1+d)^{2A_k-cr}\le\varepsilon
\quad\text{if}\quad cr\ge 2A_k+2+\log_2(1/\varepsilon).
\]
Since $N^2+k\le (1+k)^2$ for $k\ge N$, we have $A_k\le 2\log_{N^2+k}D_k(N)$. This proves the upper bound by \cref{prop:pos_reduction}.

\section{Lower Bounds}\label{sec:lower-bounds}

We now establish the matching lower bounds (as a function of $k$, $n$, and $\epsilon$) for both circuit models.

Several components of these lower bounds have appeared in earlier work, often in more general settings.
For the dependence on the degree $k$, a general circuit-size lower bound of $\Omega(nk/\log(nk))$ for $k\le 2^{n/2}$ was established in~\cite{BrandaoHarrowHorodecki}.
This bound has been widely used in subsequent work, e.g.,~\cite{ChenDocterXuBoulandHayden,CuiSchusterBrandaoHuang}. With $O(n)$ qubits, it implies a depth lower bound of $\Omega(k/\log(nk))$.
In \cref{prop:lower_bounds}, we prove \revision{matching lower bounds for both models, without the logarithmic loss; namely, we prove $\Omega(nk)$ gates in the all-to-all model and $\Omega(k)$ layers in 1D.}

For the dependence on the system size $n$, the anti-concentration bounds \revision{in~\cite{DalzellHunterJonesBrandao}} already imply $\Omega(n\log n)$ gates and $\Omega(\log n)$ depth for relative approximate designs of degree $k\ge 2$.
\revision{The} $\Omega(\log n)$ depth lower bound for general 1D circuits, even with arbitrary ancillas\revision{, was also established in~\cite{SchusterHaferkampHuang}}.
For the dependence on $\epsilon$, \revision{an} $\Omega(\log(1/\varepsilon))$ depth lower bound for approximate $2$-designs on fixed architectures with independent Haar-random gates \revision{was derived in~\cite{FeffermanGhoshZhan}}.
In \cref{sec:nepsilon}, wee give a unified proof for the two circuit models considered here for self-containedness.

\begin{theorem}[lower bounds]\label{prop:lower_bounds}
\revision{For all sufficiently large $n$ and every $\varepsilon \in (0, 1)$, the following bounds hold.}
\begin{enumerate}[nosep]
    \item For all-to-all random circuits and every $\revision{k\ge 1}$,
    \[
    t_k^\rel(n, \varepsilon) = \Omega\!\left( n\bigl(\revision{4^n\log(1+k/4^n)} + \log(n/\varepsilon)\bigr) \right).
    \]
    \item For 1D brickwall random circuits and every $\revision{k\ge 2}$,
    \[
\revision{d_k^\rel(n, \varepsilon) = \Omega\!\left( \log_{N^2+k}D_k(N) + \log(n/\varepsilon) \right).}
    \]
\end{enumerate}
\end{theorem}

The high-level idea of the proof is simple.
In the all-to-all circuits, we show that if $t$ is too small, then there is a not-too-small probability for a given qubit to be untouched, and such event can be detected by a degree-$k$ polynomial; or there is a not-too-small probability for some qubit to be untouched (coupon collector), which can be detected by even a degree-$1$ polynomial.
In the 1D brickwall circuits, if $t$ is too small, then partitioning the chain into short blocks leaves too few gates crossing the boundaries to match the dimension of global degree-$k$ polynomials; or local domain walls across the chain do not have enough layers to decay, which can already be detected by a degree-$2$ polynomial.

\subsection{Degree Dependence.}

We use the criteria \cref{lem:choi_poly} and \cref{eq:def_Kj} for a relative $\varepsilon$-approximate unitary $k$-design with distribution $\mu$, restated below:
\begin{equation}\label{eq:lb_Kd}
K_k(\mu) \le 1 + \varepsilon.
\end{equation}

We first lower-bound $K_k(\xi)$ for any measure $\xi$ supported on a block-product subgroup.
For $p \ge 1$, set $D_k(p) \coloneqq \dim \operatorname{Poly}_k(p)$.
By \cref{eq:reproducingkernelCauchy} in the proof of \cref{lem:restriction}, the diagonal of the reproducing kernel is constant:
\[
k_{k,p}(U, U) = [\lambda^k](1 - \lambda)^{-p^2} = \binom{p^2 + k - 1}{k} = D_k(p), \qquad \forall U \in \mathbf{SU}(p).
\]

Let $\xi$ be any probability measure supported on a subgroup $G \subseteq \mathbf{SU}(N)$, and consider the restriction operator $\mathcal{R} \colon \operatorname{Poly}_k(N) \to L^2(G, \xi)$, $\mathcal{R} g \coloneqq g|_G$.
Since $\norm{\mathcal{R} g}_{L^2(G,\xi)}^2 = \E_\xi \abs{g}^2$, we have 
\begin{equation*}
    K_k(\xi) = \norm{\mathcal{R}}^2 = \norm{\mathcal{R}^*\mathcal{R}}_\infty
\end{equation*}
 (where $\operatorname{Poly}_k(N)$ carries the Haar norm $\norm{\cdot}_\eta$).
Taking any orthonormal basis $\{e_a\}$ of $\operatorname{Poly}_k(N)$, we compute
\[
\Tr(\mathcal{R}^*\mathcal{R})
= \sum_a \int_G \abs{e_a(U)}^2 \, d\xi(U)
= \int_G k_{k,N}(U, U) \, d\xi(U)
= D_k(N),
\]
so $K_k(\xi) \ge D_k(N) / \operatorname{rank}(\mathcal{R})$. (For exact designs, the analogous rank argument bounds the size of the support~\cite{RoyScott}.)

In particular, if $G$ consists of independent unitaries on disjoint blocks of dimensions $p_1, \dots, p_{n_{\mathrm{blk}}}$ (acting trivially on any remaining qubits), then restricting $\operatorname{Poly}_k(N)$ to $G$ lands in $\bigotimes_{a=1}^{n_{\mathrm{blk}}} \operatorname{Poly}_k(p_a)$, so $\operatorname{rank}(\mathcal{R}) \le \prod_{a=1}^{n_{\mathrm{blk}}} D_k(p_a)$ and hence
\begin{equation}\label{eq:lb_subgroup}
K_k(\xi) \ge \frac{D_k(N)}{\prod_{a=1}^{n_{\mathrm{blk}}} D_k(p_a)}.
\end{equation}

\textbf{All-to-all circuits.}
Let $q \coloneqq 1 - 2/n$.
With probability $q^t$, all $t$ gates avoid qubit $1$; conditioned on this event, the circuit distribution $\xi$ is supported on $G = I_2 \otimes \mathbf{SU}(N/2)$ where $N=2^n$.
Using \cref{eq:lb_Kd,eq:lb_subgroup}, we obtain
\[
1 + \varepsilon
\ge K_k(\mu_t)
\ge q^t K_k(\xi)
\ge q^t \frac{D_k(N)}{D_k(N/2)}
= q^t \prod_{j=0}^{k-1} \frac{N^2 + j}{N^2/4 + j}.
\]
Taking logarithms and using $\log x \ge 1 - 1/x$ for $x \ge 1$, we get
\begin{align*}
-t\log q
&\ge \sum_{j=0}^{k-1} \log\frac{N^2+j}{N^2/4+j} - \log 2 \ge \frac{3N^2}{4}\sum_{j=0}^{k-1}\frac{1}{N^2+j} - \log 2 \\
&\ge \frac{3N^2}{4}\log(1+k/N^2) - \log 2.
\end{align*}
Using $-\log q = \Theta(1/n)$ and $3/4 > \log 2$, this yields
\[
t = \Omega\bigl(nN^2\log (1+k/N^2) \bigr),
\]
for all sufficiently large $n$ and every $k \ge 1$.

\textbf{1D brickwall circuits.}
Assume first that $k$ is sufficiently large (small $k$ is covered by the $\Omega(\log(n/\varepsilon))$ bound below).
\revision{
Set $k_0=\min\{k,N\}$ and partition the chain into consecutive blocks $B_1,\dots,B_{n_{\mathrm{blk}}}$ of length $L=\lfloor\tfrac14\log_2 k_0\rfloor$ (the last may be shorter). Then $p_i=2^{|B_i|}$ satisfies $p_i^2\le\sqrt{k_0}$. The number $n_{\mathrm{cr}}$ of gates crossing block boundaries satisfies $n_{\mathrm{cr}}\le(n_{\mathrm{blk}}-1)t$. Since $n_{\mathrm{blk}}=\lceil n/L\rceil=O(n/\log k_0)$, we have $n_{\mathrm{blk}}\log(1+k)=O(\log(N^2+k))$.
}

To apply \cref{eq:lb_subgroup}, let $\xi$ be the distribution obtained by replacing all $n_{\mathrm{cr}}$ crossing gates with $I_4$ (i.e., deleting the gates), so that $\xi$ is supported on the product of the block unitary groups.
We relate $\E_\xi \abs{g}^2$ to $\E_{\mu_t^{\mathrm{bw}}} \abs{g}^2$ one crossing gate at a time: for any $f \in \operatorname{Poly}_k(4)$, Cauchy--Schwarz on $f(I_4) = \int_{\mathbf{SU}(4)} k_{k,4}(I_4, W)\, f(W)\, dW$ gives
\[
\abs{f(I_4)}^2 \le k_{k,4}(I_4, I_4)\, \norm{f}_\eta^2 = D_k(4)\, \E_{V \sim \eta_{\mathbf{SU}(4)}} \abs{f(V)}^2.
\]
For any $g \in \operatorname{Poly}_k(N)$, fixing all gates except one crossing gate $V \in \mathbf{SU}(4)$ yields a polynomial in $\operatorname{Poly}_k(4)$; applying the inequality above successively to the $n_{\mathrm{cr}}$ crossing gates gives $\E_\xi \abs{g}^2 \le D_k(4)^{n_{\mathrm{cr}}} \E_{\mu_t^{\mathrm{bw}}} \abs{g}^2$.
Combining this with \cref{eq:lb_Kd,eq:lb_subgroup} yields
\[
1 + \varepsilon
\ge K_k(\mu_t^{\mathrm{bw}})
\ge D_k(4)^{-n_{\mathrm{cr}}} K_k(\xi)
\ge \frac{D_k(N)}{D_k(4)^{n_{\mathrm{cr}}} \prod_{a=1}^{n_{\mathrm{blk}}} D_k(p_a)}.
\]
\revision{
Since $D_k(p)=\prod_{i=1}^{p^2-1}(1+k/i)\le (1+k)^{p^2-1}$, taking logarithms gives
\[
\log D_k(N)\le \log 2+O\bigl((t+\sqrt{k_0})\log(N^2+k)\bigr).
\]
We have $\log_{N^2+k}D_k(N)=\Omega(k_0)$. For $k\le N$ this follows from $D_k(N)\ge N^k$, and for $k\ge N$ it follows from $A_k\ge A_N=\Omega(N)$ and $N^2+k\le(1+k)^2$.
Thus the $\sqrt{k_0}$ term can be absorbed for sufficiently large $k_0$, giving $t=\Omega(\log_{N^2+k}D_k(N))$.
}

\subsection{System-Size and Precision Dependence.}\label{sec:nepsilon}

A relative $\varepsilon$-approximate unitary $k$-design with distribution $\mu$ is automatically a relative $\varepsilon$-approximate $d$-design for each $1 \le d \le k$.
In particular, we only use $d \in \{1, 2\}$ in this subsection. 
Testing the $d$-design condition with the polynomial $U \mapsto (\Tr U)^d$ (which has $\E_\eta \abs{\Tr U}^{2d} = d!$ for $N \ge d$) gives
\begin{equation}\label{eq:lb_trace}
\Tr \Mom_{\mu, d} = \E_{U \sim \mu} \abs{\Tr U}^{2d} \le (1 + \varepsilon) d!.
\end{equation}

\textbf{All-to-all circuits ($d = 1$).}
At $d = 1$, $\Mom_{\mu_t, 1} = \E_{e_1, \dots, e_t}[P_{e_t} \cdots P_{e_1}]$ acts on operators on $\mathcal{H}$ via the single-gate twirl $P_e(\cdot) = \E_{U_e}[U_e (\cdot) U_e^*]$.
On an $n$-qubit Pauli string $Q = Q_e \otimes Q_{\bar e}$, we have $P_e(Q) = Q$ if $Q_e = I_e$ and $P_e(Q) = 0$ otherwise.
Thus, conditioned on the gate pairs $e_1, \dots, e_t$, a Pauli string survives $P_{e_t} \cdots P_{e_1}$ if and only if it equals $I$ on every touched qubit, as in the coupon collector argument of~\cite{HarrowLow}.
If $R_t$ qubits are untouched after $t$ gates, then $4^{R_t}$ Pauli strings survive, so \cref{eq:lb_trace} gives
\[
1 + \varepsilon
\ge \Tr \Mom_{\mu_t, 1}
= \E[4^{R_t}]
\ge 1 + 3\E[R_t]
= 1 + 3n(1 - 2/n)^t,
\]
and hence $t \ge \frac{\log(3n/\varepsilon)}{-\log(1 - 2/n)} = \Omega\bigl(n\log(n/\varepsilon)\bigr)$.

\textbf{1D brickwall circuits ($d = 2$).}
Let $I$ and $F$ denote the identity and swap operators on two copies of a single qubit.
The two-qubit Haar twirl at degree $2$ satisfies
\[
P_e(II) = II, \qquad P_e(FF) = FF, \qquad P_e(IF) = P_e(FI) = \frac{2}{5}(II + FF).
\]
After the first two layers, every site has been covered by a gate, so the image of $\Mom_{\mu_t^{\mathrm{bw}}, 2}$ lies in $\mathcal{V} \coloneqq \operatorname{span}\{I, F\}^{\otimes n}$; hence $\Tr \Mom_{\mu_t^{\mathrm{bw}}, 2}$ equals the trace of its restriction to $\mathcal{V}$, whose matrix entries in the product basis $\{I, F\}^{\otimes n}$ are all nonnegative.

Consider the single-domain-wall basis elements $W_j \coloneqq F^{\otimes j} \otimes I^{\otimes(n-j)}$ ($0 \le j \le n$).
Both $W_0$ and $W_n$ are fixed by every layer, while any layer containing the edge $\{j, j+1\}$ ($1 \le j < n$) maps $W_j \mapsto \frac{2}{5}(W_{j-1} + W_{j+1})$.
We retain only alternating return paths in the single-domain-wall expansion~\cite{HunterJonesStatMech}.
For each $1 \le j \le n - 2$ whose edge $\{j, j+1\}$ lies in the first layer ($\Omega(n)$ choices), the alternating path $W_j \to W_{j+1} \to W_j \to \cdots \to W_j$ contributes $(2/5)^t$ to the diagonal entry at $W_j$.\footnote{This assume even depth. For odd depth, consider path $W_j \to W_j \to W_{j+1} \to W_j \to \cdots \to W_j$ instead.}
Since all other diagonal contributions are nonnegative, \cref{eq:lb_trace} yields, for an absolute constant $c > 0$,
\[
2(1 + \varepsilon) \ge \Tr \Mom_{\mu_t^{\mathrm{bw}}, 2} \ge 2 + c n \left(\frac{2}{5}\right)^t,
\]
so $t \ge \frac{\log(cn/(2\varepsilon))}{\log(5/2)} = \Omega\bigl(\log(n/\varepsilon)\bigr)$.

\subsection{Gate Counts for 1D Structured Circuits}\label{sec:1d-gate-counts}
Here we provide a general lower bound on the gate counts of 1D circuits forming unitary designs, allowing e.g. correlations between gates, ancillas, non-Haar local gates, etc. 

\begin{proposition}\label{prop:general-gate-counts}
For $k\ge 2$ and $0<\varepsilon<1$, any 1D nearest-neighbor circuit ensemble implementing a relative $\varepsilon$-approximate unitary $k$-design on $n$ qubits using 1-qubit gates and $G$ 2-qubits gates requires $G=\Omega(n\log n)$.
\end{proposition}

\begin{proof}
We consider measurements in a random product basis~\cite{SchusterHaferkampHuang}.
Let $\rho=U\ket{0^n}\bra{0^n}U^\dagger$ and let $x$ be a product of independent Haar-random single-qubit states. Expanding $\rho$ in Pauli strings $P\in\{I,X,Y,Z\}^{\otimes n}$ gives
\[
\sum_P 3^{-\mathrm{wt}(P)}\bigl(\Tr(P\rho)\bigr)^2
= N^2\E_x\bigl[(\bra{x}\rho\ket{x})^2\bigr],
\]
since the three Pauli expectations of each factor of $x$ have mean zero and covariance $I_3/3$. By the relative $2$-design condition, averaging the right-hand side over $U$ gives at most $(1+\varepsilon)2N/(N+1)<4$.
Subtracting the $P=I$ term from the bound above gives 
\begin{equation*}
    \E_U\sum_{P\ne I}3^{-\mathrm{wt}(P)}(\Tr(P\rho))^2 < 3.
\end{equation*}

Define $L=\lfloor\tfrac12\log_2 n\rfloor$. Choose a random interval of length $L$ (there are $n-L+1$ of them), denoted as $B$. 
Every Pauli operator $P\ne I$ supported in an length-$L$ interval has $\mathrm{wt}(P)\le L$ and lies in at most $L$ such intervals, so we have
\begin{equation}\label{eq:purity1}
    \begin{aligned}
        2^L\E_{U,B}\Tr(\rho_B^2)-1
= \E_{U,B}\sum_{\substack{P\ne I\\ \operatorname{supp}(P)\subseteq B}} \bigl(\Tr(P\rho)\bigr)^2
&\le \frac{L\,3^L}{n-L+1}\,\E_U\sum_{P\ne I} 3^{-\mathrm{wt}(P)}\bigl(\Tr(P\rho)\bigr)^2\\
&< \frac{3L\,3^L}{n-L+1} = o(1),
    \end{aligned}
\end{equation}
so $\E_{U,B}\Tr(\rho_B^2)=(1+o(1))2^{-L}$.
Namely, $\rho_B$ is almost maximally mixed on average, measured in purity.

On the other hand, $\rho_B$ is forced to be not very mixed if the gate count $G$ is small.
To see that, denote we extended the left and right boundaries of $B$ in the time direction, and denote $g_B$ as the total number of two-qubit gates crossing the two cuts.
Recall that $B$ is random.
Each gate crosses at most one cut and each cut appears as the boundary of at most two intervals, so
\[
\sum_B g_B \le 2G \implies \E_{U,B}[g_B] \le \frac{2G}{n-L+1}.
\]
Each crossing gate multiplies the Schmidt rank by at most $4$, and clean ancillas return to $\ket{0}$, so $\operatorname{rank}(\rho_B)\le 4^{g_B}$. By Cauchy--Schwarz and Jensen's inequality (for $x\mapsto 4^{-x}$),
\begin{equation}\label{eq:purity2}
    4^{-\frac{2G}{n-L+1}}
    \le 4^{-\E_{U,B}[g_B]}
    \le \E_{U,B}[4^{-g_B}]
    \le \E_{U,B}\Bigl[\frac{1}{\operatorname{rank}(\rho_B)}\Bigr]
    \le \E_{U,B}\Tr(\rho_B^2).
\end{equation}

Compare \cref{eq:purity1,eq:purity2}, we find $G \ge \tfrac14(n-L+1)(L-o(1)) = \Omega(n\log n)$.
\end{proof}

Fix $\alpha>0$ and suppose $\varepsilon\ge n^{-\alpha}$. 
For $2\le k=O(\log n)$, 1D brickwall circuits only need depth $O(\log n)$ and hence $O(n\log n)$ two-qubit gates due to \cref{thm:main-bw}. 
These match the 1D depth lower bound of~\cite{SchusterHaferkampHuang} and the gate count lower bound of \cref{prop:general-gate-counts}, respectively, even with arbitrarily many clean ancillas.
Therefore, 1D brickwall circuits are optimal even compared with general 1D circuits with ancilla.

\appendix
\addtocontents{toc}{\protect\appendixtocformat}
\makeatletter
\let\appendix@seccntformat\@seccntformat
\renewcommand{\@seccntformat}[1]{\ifstrequal{#1}{section}{\appendixname~}{}\appendix@seccntformat{#1}}
\makeatother
\section{Brickwall: Irrep-Dependent Spectral Gap}\label{app:spectral-gap}

 On an open chain of $\revision{n\ge 2}$ qubits, fix a degree $d \ge 1$ and consider the $(d,d)$-mixed tensor representation of $\mathbf{U}(2^n)$ on $(\mathbb{C}^{2^n})^{\otimes d} \otimes \overline{(\mathbb{C}^{2^n})^{\otimes d}}$.
Let $O$ and $E$ be the \revision{moment operator for the odd and even matching layers acting on this space}, and set $T \coloneqq OEO$.

To estimate the decay in $d$, we isolate the irreducible representations of $\mathbf{U}(2^n)$ whose least balanced degree is $d$.
For each $1 \le r, s \le d$, let $\ket{\Omega_{r, s}} \coloneqq 2^{-n/2} \sum_{x=1}^{2^n} \ket{x}_r \otimes \ket{x}_s$ be the maximally entangled state on the $r$-th component of $(\mathbb{C}^{2^n})^{\otimes d}$ and the $s$-th component of $\overline{(\mathbb{C}^{2^n})^{\otimes d}}$, and let $\Omega_{r, s} \coloneqq \ket{\Omega_{r, s}}\bra{\Omega_{r, s}} \otimes I$ (acting as the identity on the remaining $2d - 2$ components).
We define the subspace $\mathcal{H}_d^\circ$ and its orthogonal projection $P_d^\circ$ by
\[
\begin{aligned}
    \mathcal{H}_d^\circ &\coloneqq \bigcap_{r, s = 1}^d \ker(\Omega_{r, s}) \subseteq (\mathbb{C}^{2^n})^{\otimes d} \otimes \overline{(\mathbb{C}^{2^n})^{\otimes d}}, \\
    P_d^\circ &\coloneqq \text{orthogonal projection onto } \mathcal{H}_d^\circ.
\end{aligned}
\]
Equivalently, $\mathcal{H}_d^\circ$ is the traceless subspace of $(\mathbb{C}^{2^n})^{\otimes d} \otimes \overline{(\mathbb{C}^{2^n})^{\otimes d}}$, consisting of tensors whose contractions between any pair of ket and bra vanish.
For related decompositions, see~\cite{AllenBelkinClarkGap,SchusterMaLombardiBrandaoHuang}.

Write $V \coloneqq \mathbb{C}^{2^n}$.
By Schur--Weyl duality, any $\mathbf{U}(2^n)$-equivariant map $V^{\otimes (d-1)} \otimes \bar{V}^{\otimes (d-1)} \to V^{\otimes d} \otimes \bar{V}^{\otimes d}$ corresponds to a $\mathbf{U}(2^n)$-invariant tensor in $
\bigl(V^{\otimes d} \otimes \bar{V}^{\otimes d}\bigr)
\otimes
\bigl(\bar{V}^{\otimes (d-1)} \otimes V^{\otimes (d-1)}\bigr),
$
and is therefore a linear combination of complete pairings between the $2d - 1$ copies of $V$ and the $2d - 1$ copies of $\bar{V}$.
Since the output has $d$ copies of $V$ while the input dual has only $d - 1$ copies of $\bar{V}$, every pairing matches at least one output copy $r$ of $V$ with an output copy $s$ of $\bar{V}$, so its image lies in $\operatorname{ran}(\Omega_{r, s})$.
Conversely, each insertion map $x \mapsto x \otimes \ket{\Omega_{r, s}}$ (inserting $\ket{\Omega_{r, s}}$ into pair $(r, s)$) is $\mathbf{U}(2^n)$-equivariant with image $\operatorname{ran}(\Omega_{r, s})$.
Hence $(\mathcal{H}_d^\circ)^\perp = \sum_{r, s = 1}^d \operatorname{ran}(\Omega_{r, s})$ is precisely the sum of all irreducible components that already appear in bidegree $(d - 1, d - 1)$, and 
\begin{equation*}
    \mathcal{H}_d^\circ =\bigoplus \text{irreducible subspaces of $\mathbf{U}(2^n)$ of least balanced degree $d$}.
\end{equation*}

For $U \in \mathbf{U}(2^n)$, we have
\[
(U_r \otimes \overline{U}_s)\ket{\Omega_{r, s}} = \ket{\Omega_{r, s}}.
\]
Thus $U^{\otimes d} \otimes \overline{U}^{\otimes d}$ commutes with $\Omega_{r, s}$, which acts as the identity on the other slots.
Averaging over local gates shows that $O$ and $E$ commute with every $\Omega_{r, s}$ and therefore preserve $\mathcal{H}_d^\circ$.
Writing $X \coloneqq EO|_{\mathcal{H}_d^\circ}$, we have $X^* X = OEO|_{\mathcal{H}_d^\circ}$ and $X X^* = EOE|_{\mathcal{H}_d^\circ}$.
Both have the same operator norm on $\mathcal{H}_d^\circ$.
Setting
\[
f(n, d) \coloneqq \norm{T P_d^\circ} = \norm{OEO|_{\mathcal{H}_d^\circ}}
\]
(with $f(n, d) = 0$ when $\mathcal{H}_d^\circ = \{0\}$), proving \cref{thm:bw-degree-gap} reduces to showing
\[
\sup_{n \ge 2} f(n, d) \le C(1 + d)^{-c}, \qquad d \ge 1.
\]

We prove this bound in two stages:
\begin{enumerate}[nosep]
    \item \emph{Short chains ($n \lesssim \log_2 d$):} We bound how local two-qubit gates mix the Casimir operators along the chain (\cref{sec:bw-sub-casimir}), then multiply these local bounds across $O$ and $E$ to obtain a length-dependent norm bound yielding polynomial decay in $d$ up to a critical length (\cref{prop:bw-critical-width,cor:bw-critical-width} in \cref{sec:bw-sub-narrow}).
    \item \emph{Long chains ($n \gtrsim \log_2 d$):} We partition the chain into blocks whose adjacent pairs have length $\approx \log_2 d$, and reduce the global norm $f(n, d)$ directly to the local spectral gaps on these pairs (\cref{prop:bw-all-widths} in \cref{sec:bw-sub-finite}).
\end{enumerate}

\subsection{A Local Bound for Nested Casimirs}\label{sec:bw-sub-casimir}

Fix a degree $d \ge 1$ and set $N_l \coloneqq 2^l$ for $0 \le l \le n$.
We have a nested chain of subgroups $\mathbf{U}(N_0) \subset \mathbf{U}(N_1) \subset \cdots \subset \mathbf{U}(N_n)$, where $\mathbf{U}(N_l)$ acts on the first $l$ qubits $[l] = \{1, \dots, l\}$.
Let
\[
\rho \colon \mathbf{U}(N_n) \longrightarrow \mathbf{U}\bigl((\mathbb{C}^{N_n})^{\otimes d} \otimes \overline{(\mathbb{C}^{N_n})^{\otimes d}}\bigr)
\]
be the $(d, d)$-representation of $\mathbf{U}(N_n)$. We identify $\mathfrak{su}(N_n)$ with traceless Hermitian matrices via $H\mapsto\mathrm{i}H$ and write $\rho(H)\coloneqq -\mathrm{i}\left.\frac{d}{dt}\rho(e^{\mathrm{i}tH})\right|_{t=0}$.
Restricting $\rho$ to $\mathbf{U}(N_l)$ gives the $(d, d)$-representation of $\mathbf{U}(N_l)$ on the first $l$ qubits.
Let $C_l$ be its traceless quadratic Casimir with respect to the Hilbert--Schmidt metric $\langle A, B \rangle = \Tr(AB)$ on $\mathfrak{su}(N_l)$, and let $V_l$ be the normalized one for convenience; namely
\[
C_l \coloneqq \sum_{a=1}^{N_l^2 - 1} \rho(X_a)^2,\qquad V_l \coloneqq \frac{C_l}{N_l},
\]
where $\{X_a\}_{a=1}^{N_l^2 - 1}$ is any orthonormal basis of the space of traceless Hermitian matrices in $M_{N_l}(\mathbb{C})$.
($V_0 = 0$.)
Because the subgroups are nested, all $V_l$ commute.

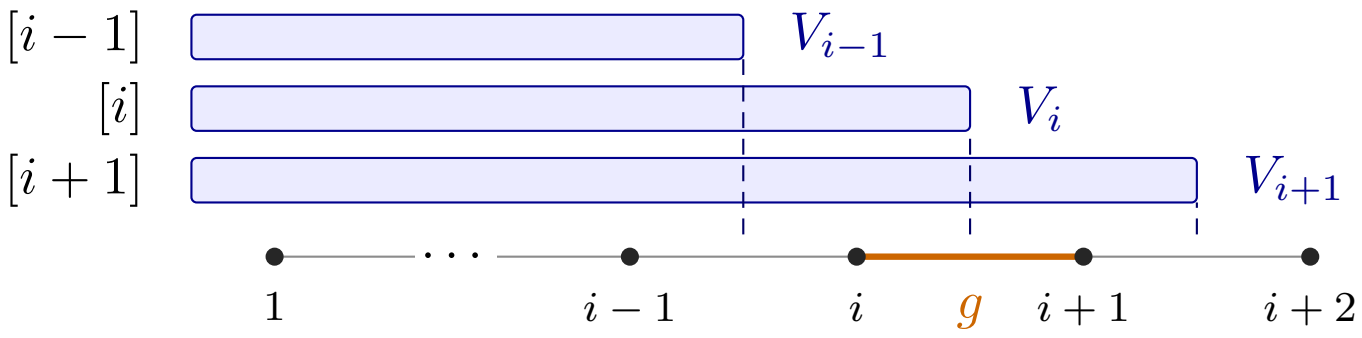
\begin{figure}[!htbp]
\centering
\begin{tikzpicture}[x=1cm,y=.64cm,font=\small,
    bw prefix/.style={draw=blue!55!black,fill=blue!8,rounded corners=1pt}]
    \foreach \x/\y/\name in {3.65/2.27/{[i-1]},5.15/1.53/{[i]},6.65/.79/{[i+1]}} {
        \draw[bw prefix] (0,\y-.23) rectangle (\x,\y+.23);
        \node[anchor=east] at (-.18,\y) {$\name$};
    }
    \foreach \x/\top in {3.65/2.04,5.15/1.30,6.65/.56}
        \draw[blue!40!black,densely dashed] (\x,.23) -- (\x,\top);
    \draw[black!45] (.55,0) -- (7.4,0);
    \draw[orange!80!black,very thick] (4.4,0) -- node[below=3pt] {$g$} (5.9,0);
    \foreach \x/\name in {.55/1,2.9/{i-1},4.4/i,5.9/{i+1},7.4/{i+2}} {
        \fill[black!85] (\x,0) circle[radius=1.7pt];
        \node[below=3pt,font=\scriptsize] at (\x,0) {$\name$};
    }
    \node[fill=white,inner sep=1pt] at (1.75,0) {$\cdots$};
    \node[anchor=west,text=blue!55!black] at (3.82,2.27) {$V_{i-1}$};
    \node[anchor=west,text=blue!55!black] at (5.32,1.53) {$V_i$};
    \node[anchor=west,text=blue!55!black] at (6.82,.79) {$V_{i+1}$};
\end{tikzpicture}
\caption{The gate on $i,i+1$ is disjoint from $[i-1]$ and lies inside $[i+1]$.
It therefore preserves both Casimirs.
It crosses the boundary of $[i]$ and therefore mixes the middle Casimir $V_i$.}
\label{fig:bw-casimir-prefixes}
\end{figure}

For $1 \le i \le n - 1$, let $g \in \mathbf{SU}(4)$ be a Haar-random two-qubit gate acting on sites $\{i, i+1\}$.
It is evident that $\rho(g)$ commutes with $V_{i-1}$ and $V_{i+1}$ while crossing the boundary of $[i]$ (\cref{fig:bw-casimir-prefixes}).

Fix the exponents
\[
p \coloneqq \frac{1}{9}, \qquad q \coloneqq \frac{8}{9}, \qquad \beta \coloneqq q - p = \frac{7}{9}.
\]
The core result of this subsection controls a negative power of $L + V_i$ after conjugating by $g$.
In what follows, we denote the expectation over $g$ by $\E_g$.

\begin{lemma}\label{lem:bw-local-casimir}
 There exist absolute constants $\kappa \in (2^{-\beta}, 1)$, $t \in (0, 1/64)$, and $L \ge 1$ such that
\begin{equation}\label{eq:bw-local-casimir}
\E_g\, \rho(g) (L + V_i)^{-t} \rho(g)^*
\preceq \kappa^{-t} (L + V_{i-1})^{-pt} (L + V_{i+1})^{-qt}.
\end{equation}
\end{lemma}

The proof of \cref{lem:bw-local-casimir} proceeds in three steps: we compute $\rho(g) V_i \rho(g)^*$ directly on each joint eigenspace of $(V_{i-1}, V_{i+1})$ and represent it via a three-dimensional projection induced by $g$ (\cref{lem:bw-casimir-decomp}), bound the negative moments of the corresponding scalar quantity over Haar-random $g$ (\cref{lem:bw-three-plane}), and transfer the scalar bound back to operators via a commutator estimate (\cref{lem:bw-commutator}).

Fix a joint eigenspace of $(V_{i-1}, V_{i+1})$ with eigenvalues $(v_{i-1}, v_{i+1})$.
If $v_{i+1} = 0$, then $V_{i-1} = V_i = V_{i+1} = 0$ and \cref{eq:bw-local-casimir} holds trivially, so assume $v_{i+1} > 0$.
Let $\{T_u\}$ be an orthonormal Hermitian basis of $M_{N_{i-1}}(\mathbb{C})$ containing $I/\sqrt{N_{i-1}}$, and let $\{H_\alpha\}_{\alpha=1}^{15}$ be an orthonormal basis of the space of traceless Hermitian matrices in $M_4(\mathbb{C})$.
Define the $15 \times 15$ array of operators
\[
Q_{\alpha\delta} \coloneqq \frac{1}{2 N_{i+1} v_{i+1}} \sum_u \bigl\{\rho(T_u \otimes H_\alpha),\, \rho(T_u \otimes H_\delta)\bigr\}.
\]
By unitary invariance of the sum over $u$, each $Q_{\alpha\delta}$ commutes with $V_{i-1}$ and $V_{i+1}$.
Moreover, for any real vector $h \in \mathbb{R}^{15}$,
\[
\sum_{\alpha,\delta=1}^{15} h_\alpha h_\delta Q_{\alpha\delta}
= \frac{1}{N_{i+1} v_{i+1}} \sum_u \rho\!\left(T_u \otimes \sum_{\alpha=1}^{15} h_\alpha H_\alpha\right)^2
\succeq 0.
\]

Inside the $15$-dimensional real space $\operatorname{span}_{\mathbb{R}}\{H_\alpha\}_{\alpha=1}^{15}$ on $\{i, i+1\}$, the three matrices $e_a \coloneqq (\sigma_a \otimes I_2)/2$ ($a \in \{x, y, z\}$) form an orthonormal basis of the subspace supported on site $i$.
Conjugating by $g \in \mathbf{SU}(4)$ rotates this three-dimensional subspace to $\operatorname{span}_{\mathbb{R}}\{g e_a g^*\}$.
Let $P(g)$ denote the $15 \times 15$ orthogonal projection matrix onto this rotated subspace in the basis $\{H_\alpha\}$, and set
\[
Q(g) \coloneqq \sum_{\alpha,\delta=1}^{15} P(g)_{\alpha\delta} Q_{\alpha\delta}.
\]

\begin{lemma}\label{lem:bw-casimir-decomp}
On each joint eigenspace $(v_{i-1}, v_{i+1})$ with $v_{i+1} > 0$, set $s_0 \coloneqq 1 - \frac{v_{i-1}}{16 v_{i+1}}$.
Then $s_0 \in [0, 1]$,
\[
\sum_{\alpha=1}^{15} Q_{\alpha\alpha} = s_0 I,
\qquad
0 \preceq Q(g) \preceq s_0 I \preceq I,
\qquad
\rho(g) V_i \rho(g)^* = \frac{v_{i-1}}{4} I + 4 v_{i+1} Q(g) \preceq 4 v_{i+1} I.
\]
\end{lemma}
\begin{proof}
An orthonormal traceless Hermitian basis of $\mathfrak{su}(N_{i+1})$ splits into $\{T_u \otimes I_4 / 2\}$ ($T_u \neq I/\sqrt{N_{i-1}}$) and $\{T_u \otimes H_\alpha\}$ ($u$ arbitrary, $1 \le \alpha \le 15$).
Summing the squares of their images under $\rho$ gives
\[
C_{i+1}
= \frac{1}{4} C_{i-1} + \sum_{\alpha=1}^{15} \sum_u \rho(T_u \otimes H_\alpha)^2
= \frac{1}{4} C_{i-1} + N_{i+1} v_{i+1} \sum_{\alpha=1}^{15} Q_{\alpha\alpha}.
\]
Since $C_{i+1} = N_{i+1} v_{i+1}$ and $C_{i-1} = N_{i-1} v_{i-1} = \frac{1}{4} N_{i+1} v_{i-1}$ on this eigenspace, dividing by $N_{i+1} v_{i+1}$ yields $\sum_{\alpha=1}^{15} Q_{\alpha\alpha} = s_0 I$.

Similarly, an orthonormal traceless Hermitian basis of $\mathfrak{su}(N_i)$ splits into $\{T_u \otimes I_2/\sqrt{2}\}$ ($T_u \neq I/\sqrt{N_{i-1}}$) and $\{T_u \otimes \sigma_a/\sqrt{2}\}$ ($a \in \{x,y,z\}$).
Embedded into $M_{N_{i+1}}(\mathbb{C})$, the second family is $\{T_u \otimes \sqrt{2}\, e_a\}$.
Conjugating $C_i$ by $\rho(g)$ and expanding $g e_a g^*$ in $\{H_\alpha\}$ (so that $\sum_a (g e_a g^*)_\alpha (g e_a g^*)_\delta = P(g)_{\alpha\delta}$) gives
\[
\begin{aligned}
\rho(g) C_i \rho(g)^*
&= \frac{1}{2} C_{i-1} + 2 \sum_{u, a} \rho(T_u \otimes g e_a g^*)^2 \\
&= \frac{1}{2} C_{i-1} + 2 N_{i+1} v_{i+1} \sum_{\alpha,\delta=1}^{15} P(g)_{\alpha\delta} Q_{\alpha\delta}
= \frac{1}{2} C_{i-1} + 2 N_{i+1} v_{i+1} Q(g).
\end{aligned}
\]
Dividing by $N_i$ gives $\rho(g) V_i \rho(g)^* = v_{i-1} I/4 + 4 v_{i+1} Q(g)$.

Finally, since $P(g)$ and $I_{15} - P(g)$ are real positive semidefinite matrices, both $Q(g)$ and $s_0 I - Q(g) = \sum_{\alpha,\delta} (I_{15} - P(g))_{\alpha\delta} Q_{\alpha\delta}$ are sums of positive operators $\sum_{\alpha,\delta} h_\alpha h_\delta Q_{\alpha\delta} \succeq 0$.
Hence $0 \preceq Q(g) \preceq s_0 I \preceq I$, which implies $s_0 \ge 0$ and $\rho(g) V_i \rho(g)^* \preceq (\frac{v_{i-1}}{4} + 4 v_{i+1} s_0) I = 4 v_{i+1} I$.
\end{proof}

Next, we bound the negative moments of the scalar $\Tr(P(g)\Sigma)$ for any deterministic $15 \times 15$ real density matrix $\Sigma$.

\begin{lemma}\label{lem:bw-three-plane}
 Let $\Sigma$ be any real positive semidefinite $15 \times 15$ matrix with $\Tr(\Sigma) = 1$.
Then
\begin{equation}\label{eq:bw-plane-moment}
\E_g \bigl(\Tr(P(g)\Sigma)\bigr)^{-t} \le \frac{6}{(1-t)(2-t)(3-2t)} \qquad (0 < t < 1/2).
\end{equation}
Consequently, fixing $\lambda \in (0, e^{-13/6}) \subset (0, 1/5)$, we have
\[
\E_g \bigl(a + b\,\Tr(P(g)\Sigma)\bigr)^{-t} \le (a + b\lambda)^{-t},
\]
for all $a > 0$, $b \ge 0$, and sufficiently small $t > 0$.
\end{lemma}
\begin{proof}
Set $\xi \coloneqq \Tr(P(g)\Sigma)$.
By spectral decomposition of $\Sigma$ and convexity of $\xi \mapsto \xi^{-t}$, it suffices to consider a rank-one matrix $\Sigma$.

Consider the five anticommuting Hermitian Pauli matrices
\[
\gamma_1 = \sigma_x \otimes I_2, \quad
\gamma_2 = \sigma_y \otimes I_2, \quad
\gamma_3 = \sigma_z \otimes \sigma_x, \quad
\gamma_4 = \sigma_z \otimes \sigma_y, \quad
\gamma_5 = \sigma_z \otimes \sigma_z,
\]
and set
\[
L_{ab} \coloneqq \frac{1}{2\mathrm{i}}\gamma_a\gamma_b \quad (1 \le a < b \le 5),
\qquad
L_{a6} \coloneqq \frac{1}{2}\gamma_a \quad (1 \le a \le 5),
\qquad
L_{kj} \coloneqq -L_{jk}.
\]
These $15$ matrices form an orthonormal basis of $\operatorname{span}_{\mathbb{R}}\{H_\alpha\}$ with $[\mathrm{i}L_{jk}, \mathrm{i}L_{kl}] = \mathrm{i}L_{jl}$ for distinct $j, k, l$.

Thus $L_{jk} \mapsto f_j \wedge f_k$ (for the standard basis $f_1, \dots, f_6$ of $\mathbb{R}^6$) identifies $\operatorname{span}_{\mathbb{R}}\{H_\alpha\}$ isometrically with $\Lambda^2 \mathbb{R}^6 \cong \mathfrak{so}(6)$, and conjugation by Haar $g \in \mathbf{SU}(4)$ induces a Haar-random rotation in $\mathrm{SO}(6)$\revision{~\cite{BrickHavelDoran}}.
Since $\{e_x, e_y, e_z\} = \{L_{16}, L_{26}, L_{12}\}$, the subspace $\operatorname{span}_{\mathbb{R}}\{e_a\}$ maps to $\Lambda^2 E_0$ for $E_0 \coloneqq \operatorname{span}\{f_1, f_2, f_6\} \subset \mathbb{R}^6$.
Hence $g$ rotates $E_0$ to a uniformly random three-plane $E \subset \mathbb{R}^6$, so for rank-one $\Sigma$ we have $\xi = \norm{\operatorname{proj}_{\Lambda^2 E} \omega}^2$ for a fixed unit two-form $\omega \in \Lambda^2 \mathbb{R}^6$.

Conditional on $E$, sample a uniform orthonormal pair $(u, v)$ in $E$ and set $X \coloneqq \omega(u, v) = \langle A_\omega u, v \rangle$, where $A_\omega$ is skew-symmetric.
Since $u \wedge v$ is uniform on the unit sphere of $\Lambda^2 E \cong \mathbb{R}^3$, while unconditionally $u \in S^5$ and $v \in S^4 \subset u^\perp$ are uniform,
\[
\E|X|^{-2t} = \mu_3(t)\, \E \xi^{-t} = \mu_5(t)\, \E\norm{A_\omega u}^{-2t},
\]
where $\mu_m(t)$ is the $(-2t)$-moment of the first coordinate of a uniform unit vector in $\mathbb{R}^m$.
In an orthonormal eigenbasis of $A_\omega^* A_\omega$, we have $\norm{A_\omega u}^2 = \sum_{k=1}^3 \alpha_k (u_{2k-1}^2 + u_{2k}^2)$ with $\alpha_k \ge 0$ and $\sum_{k=1}^3 \alpha_k = 1$.
Since $u_1^2 + u_2^2 \sim \operatorname{Beta}(1, 2)$, convexity and sphere-coordinate moments give
\[
\E\norm{A_\omega u}^{-2t} \le \E(u_1^2 + u_2^2)^{-t} = \frac{2}{(1-t)(2-t)},
\qquad
\mu_3(t) = \frac{1}{1-2t},
\qquad
\mu_5(t) = \frac{3}{(1-2t)(3-2t)},
\]
which yields \cref{eq:bw-plane-moment}.

For the second claim, we first compute the logarithmic derivative at $t = 0$ of the right-hand side of \cref{eq:bw-plane-moment}, which is $1 + \frac{1}{2} + \frac{2}{3} = \frac{13}{6}$.
Since $\lambda < e^{-13/6}$, we have $\E_g \xi^{-t} \le \lambda^{-t}$ for all sufficiently small $t > 0$.
Because $y \mapsto (a + b y^{-1/t})^{-t}$ is increasing and concave, Jensen's inequality at $y = \xi^{-t}$ gives $\E_g (a + b\xi)^{-t} \le (a + b \lambda)^{-t}$.
\end{proof}

\Cref{lem:bw-three-plane} bounds negative moments of a scalar $\Tr(P(g)\Sigma)$, whereas $Q(g) = \sum_{\alpha,\delta} P(g)_{\alpha\delta} Q_{\alpha\delta}$ has noncommuting operator coefficients.
We now show that when $v_{i+1}$ is large, the operators $Q_{\alpha\delta}$ almost commute, so that $Q(g)$ can be replaced by a random scalar $s_0\Tr(P(g)\Sigma)$ up to a small error.

\begin{lemma}\label{lem:bw-commutator}
On each joint eigenspace $(v_{i-1}, v_{i+1})$ with $v_{i+1} \ge 1$, the operators $Q_{\alpha\delta}$ and $Q(g)$ have operator norms at most $1$ and their pairwise commutators have opeators norm at most $C_1 v_{i+1}^{-1/2}$.
Consequently, for any unit vector $\psi$ in this eigenspace, there is a random $15 \times 15$ real positive semidefinite matrix $\Sigma$ of trace $1$ (independent of $g$) such that for every $f_r(u) \coloneqq (a + b u + h)^{-r}$ with $a, b \ge 0$, $h > 0$, and $0 < r \le 1$,
\begin{equation}\label{eq:bw-q2c}
\abs{\langle \psi, f_r(Q(g))\psi \rangle - \E_\Sigma f_r\bigl(s_0 \Tr(P(g)\Sigma)\bigr)}
\le C r b h^{-1-r} v_{i+1}^{-1/6}.
\end{equation}
\end{lemma}

\begin{proof}
By \cref{lem:bw-casimir-decomp}, we have $0 \preceq Q(g) \preceq I$ and $0 \preceq \sum_{\alpha,\delta} h_\alpha h_\delta Q_{\alpha\delta} \preceq I$ for every unit vector $h \in \mathbb{R}^{15}$.
Taking $h = e_\alpha$ and $h = (e_\alpha \pm e_\delta)/\sqrt{2}$ gives $\norm{Q_{\alpha\alpha}} \le 1$ and $\norm{Q_{\alpha\delta}} \le 1/2$.

To bound the commutators, we temporarily work on the larger eigenspace $\ker(C_{i+1} - c I)$ (without fixing $V_{i-1}$), where $c \coloneqq N_{i+1} v_{i+1}$.
This space is invariant under every $\rho(X)$ for $X \in \mathfrak{su}(N_{i+1})$.
Choose an orthonormal traceless Hermitian basis $\{X_r\}$ of $\mathfrak{su}(N_{i+1})$ containing $\{T_u \otimes H_\alpha\}$, with real structure constants $[\rho(X_s), \rho(X_u)] = \mathrm{i}\sum_w f_{suw} \rho(X_w)$.

Consider quadratic forms $A(B) \coloneqq c^{-1} \sum_{r,s} B_{rs} \rho(X_r) \rho(X_s)$ with $\norm{B} \le 1$; in the above basis, $Q(g)$ and every $Q_{\alpha\delta}$ are of this form.
For any two such operators $A(B)$ and $A(B')$, expanding $[A(B), A(B')]$ yields four cubic sums of the form
\[
\mathrm{i} c^{-2} \sum_{r,s,u,v,w} B_{rs} B'_{uv} f_{suw}\, \rho(X_r) \rho(X_w) \rho(X_v)
= \mathrm{i} c^{-2}\, R\,(\widetilde{F} \otimes I)\,K,
\]
where $R \coloneqq (\rho(X_r))_r$ is a block row, $K \coloneqq (\rho(X_w)\rho(X_v))_{(w,v)}$ is a block column, and $\widetilde{F}_{r,\,(w,v)} \coloneqq \sum_{s,u} B_{rs} f_{suw} B'_{uv}$.
Since $\sum_r \rho(X_r)^2 = c I$, we have $R R^* = c I$ and $K^* K = c^2 I$, so $\norm{R} = \sqrt{c}$ and $\norm{K} = c$.
Writing $F_{s,\,(w,u)} \coloneqq f_{suw}$, the Killing identity $\sum_{u,w} f_{suw} f_{s'uw} = 2 N_{i+1} \delta_{ss'}$ gives $\norm{F} = \sqrt{2 N_{i+1}}$, so $\widetilde{F} = B F (I \otimes B')$ and $\norm{\widetilde{F}} = \norm{B F (I \otimes B')} \le \sqrt{2 N_{i+1}}$.
Hence
\[
\norm{[A(B), A(B')]} \le 4 c^{-2} \cdot \sqrt{c} \cdot \sqrt{2 N_{i+1}} \cdot c = 4\sqrt{2}\, v_{i+1}^{-1/2}.
\]

Next, we prove \cref{eq:bw-q2c} by sequentially measuring all $Q_{\alpha\delta}$ to produce a random state $\tau$ that barely changes the expectation of $f_r(Q(g))$, yet leaves $Q(g)$ with small variance so it concentrates around the scalar mean $\Tr(\tau Q(g))$.
For convenience, enumerate the $120$ distinct entries $\{Q_{\alpha\delta} : 1 \le \alpha \le \delta \le 15\}$ as $Y_1, \dots, Y_{120}$.
Starting from $\tau_0 \coloneqq \ketbra{\psi}{\psi}$, we measure $Y_1, \dots, Y_{120}$ sequentially with Gaussian Kraus operators $\{K_m(y) \coloneqq (2\pi \sigma^2)^{-1/4} \exp(-(Y_m - y)^2 / (4\sigma^2)),y\in\mathbb R\}$ of width $\sigma \coloneqq v_{i+1}^{-1/6}$.
Let $\tau_m$ be the normalized state after the first $m$ measurements, and set $\tau \coloneqq \tau_{120}$.
By the identity
\[
\int K_m(y) X K_m(y)\, dy = \E_{\theta \sim \mathcal{N}(0, (2\sigma)^{-2})}\!\bigl[e^{\mathrm{i} \theta Y_m} X e^{-\mathrm{i} \theta Y_m}\bigr],
\]
together with $\norm{e^{\mathrm{i}\theta Y_m} X e^{-\mathrm{i}\theta Y_m} - X} \le |\theta|\,\norm{[Y_m, X]}$ and $\E|\theta| = (\sqrt{2\pi}\,\sigma)^{-1} \le (2\sigma)^{-1}$, we obtain for every operator $X$
\begin{equation}\label{eq:bw-kraus-step}
\abs{\E[\Tr(\tau_m X)] - \E[\Tr(\tau_{m-1} X)]}
\le \frac{1}{2\sigma} \norm{[Y_m, X]}.
\end{equation}
Immediately after measuring $Y_m$ with outcome $y_m$, we have $\E[\Tr(\tau_m (Y_m - y_m)^2)] = \sigma^2$ and $\E|y_m| \le 2$.
Since $\norm{[Y_{m'}, (Y_m - y_m)^2]} \le 2\norm{Y_m - y_m} \norm{[Y_{m'}, Y_m]} \le C(1 + |y_m|) v_{i+1}^{-1/2}$, applying \cref{eq:bw-kraus-step} across the remaining $120 - m$ measurements yields
\[
\E\operatorname{Var}_\tau(Y_m)
\le \E\bigl[\Tr(\tau (Y_m - y_m)^2)\bigr]
\le \sigma^2 + \frac{120 C v_{i+1}^{-1/2}}{2\sigma}
\le C' v_{i+1}^{-1/3},
\]
and hence $\E\operatorname{Var}_\tau(Q(g)) \le C'' v_{i+1}^{-1/3}$ uniformly in $g$.

Finally, if $s_0 = 0$ then $Q(g) = 0$ and \cref{eq:bw-q2c} is trivial; otherwise set $\Sigma_{\alpha\delta} \coloneqq s_0^{-1} \Tr(\tau Q_{\alpha\delta})$.
By \cref{lem:bw-casimir-decomp}, $\Sigma$ is a random $15 \times 15$ real positive semidefinite matrix of trace $1$ satisfying $\Tr(\tau Q(g)) = s_0 \Tr(P(g)\Sigma)$.
For $f_r(u) = (a + b u + h)^{-r}$, we have $\operatorname{Lip}(f_r) \le r b h^{-1-r}$, and the Laplace representation
\[
f_r(Q(g)) = \frac{1}{\Gamma(r)} \int_0^\infty y^{r-1} e^{-y(a+h)} e^{-y b Q(g)}\, dy
\]
together with Duhamel's formula gives $\norm{[Y_m, f_r(Q(g))]} \le r b h^{-1-r} \norm{[Y_m, Q(g)]}$.
Combining \cref{eq:bw-kraus-step} with the variance bound (and $v_{i+1}^{-1/3} \le v_{i+1}^{-1/6}$) yields
\[
\begin{aligned}
\abs{\langle \psi, f_r(Q(g))\psi \rangle - \E[\Tr(\tau f_r(Q(g)))]}
&\le \frac{120}{2\sigma} \max_m \norm{[Y_m, f_r(Q(g))]} \le C r b h^{-1-r} v_{i+1}^{-1/3}, \\
\abs{\E[\Tr(\tau f_r(Q(g)))] - \E[f_r(\Tr(\tau Q(g)))]}
&\le \operatorname{Lip}(f_r) \bigl(\E\operatorname{Var}_\tau(Q(g))\bigr)^{1/2} \le C r b h^{-1-r} v_{i+1}^{-1/6},
\end{aligned}
\]
which proves \cref{eq:bw-q2c}.
\end{proof}

\begin{proof}[Proof of \cref{lem:bw-local-casimir}]
Fix $\lambda \in (1/9, e^{-13/6}) \subset (1/9, 1/5)$ and $t \in (0, 1/64)$ small enough that \cref{lem:bw-three-plane} holds.
On each joint eigenspace $(v_{i-1}, v_{i+1})$ with $v_{i+1} > 0$, \cref{lem:bw-casimir-decomp} gives
\[
L + \rho(g) V_i \rho(g)^* = \left(L + \frac{v_{i-1}}{4}\right) I + 4 v_{i+1} Q(g).
\]
Replacing $Q(g)$ by its scalar proxy $s_0 \Tr(P(g)\Sigma)$ (recall $4 v_{i+1} s_0 = 4 v_{i+1} - v_{i-1}/4$) and applying \cref{lem:bw-three-plane} effectively replaces $\Tr(P(g)\Sigma)$ by $\lambda$, producing the scale
\[
\mathcal{N} \coloneqq \left(L + \frac{v_{i-1}}{4}\right) + \lambda\left(4 v_{i+1} - \frac{v_{i-1}}{4}\right)
= L + \frac{1-\lambda}{4} v_{i-1} + 4\lambda v_{i+1}.
\]
Normalizing by $\mathcal{N}$, set $X_g \coloneqq (L + \rho(g) V_i \rho(g)^*)/\mathcal{N} = a I + b Q(g)$, where $a \coloneqq (L + v_{i-1}/4)/\mathcal{N}$ and $b \coloneqq 4 v_{i+1}/\mathcal{N}$.
Then 
\begin{equation*}
    \rho(g)(L + V_i)^{-t}\rho(g)^* = \mathcal{N}^{-t} X_g^{-t},
\end{equation*} so we first show $\E_g X_g^{-t} \preceq (1 + C'' L^{-1/64}) I$ and then bound $\mathcal{N}$ from below.

By definition of $\mathcal{N}$ and $v_{i-1} \le 16 v_{i+1}$, we have $a + \lambda b s_0 = 1$ and $a + b s_0 = (L + 4 v_{i+1})/\mathcal{N} \ge 1$.
For any real density matrix $\Sigma$, the scalar proxy $Y_g \coloneqq a + b s_0 \Tr(P(g)\Sigma)$ therefore satisfies $Y_g \ge \Tr(P(g)\Sigma)$, so \cref{lem:bw-three-plane} gives
\[
\E_g Y_g^{-t} \le (a + \lambda b s_0)^{-t} = 1,
\qquad
\E_g Y_g^{-1/4} \le \E_g \bigl(\Tr(P(g)\Sigma)\bigr)^{-1/4} \le C_0.
\]

To pass from $Y_g$ to $X_g$, regularize by $h \coloneqq \mathcal{N}^{-1/16}$ and consider $f_r(u) = (a + b u + h)^{-r}$ on $[0, 1]$ for $r \in \{t, 1/4\}$.
Since $b = 4 v_{i+1}/\mathcal{N}$, $v_{i+1} \le (4\lambda)^{-1} \mathcal{N}$, and $(1 + r)/16 \le 5/64$:
\begin{itemize}[nosep]
    \item If $v_{i+1} \ge 1$, then $b v_{i+1}^{-1/6} \le C \mathcal{N}^{-1/6}$, so \cref{lem:bw-commutator} gives 
    \begin{equation*}
        \abs{\langle \psi, (X_g + h I)^{-r}\psi \rangle - \E_\Sigma (Y_g + h)^{-r}} \le C r b h^{-1-r} v_{i+1}^{-1/6} \le C \mathcal{N}^{-1/16}.
    \end{equation*}
    \item If $v_{i+1} < 1$, then $b \le 4/\mathcal{N}$, so $\sup_{u, u' \in [0, 1]} |f_r(u) - f_r(u')| \le r b h^{-1-r} \le C \mathcal{N}^{-1 + (1+r)/16} \le C \mathcal{N}^{-1/16}$ gives the same bound directly.
\end{itemize}
Taking expectations over $g$ and using $(Y_g + h)^{-r} \le Y_g^{-r}$ yields
\begin{equation}\label{eq:bw-reg-Xg}
\E_g (X_g + h I)^{-t} \preceq \bigl(1 + C \mathcal{N}^{-1/16}\bigr) I,
\qquad
\E_g (X_g + h I)^{-1/4} \preceq C' I.
\end{equation}

To remove $h$, note that for any scalar $x \ge L/\mathcal{N}$ and $t \in (0, 1/64)$,
\[
x^{-t} - (x+h)^{-t}
= x^{-t} \left(1 - \Bigl(\frac{x}{x+h}\Bigr)^t\right)
\le x^{-t} \frac{h}{x+h}
\le \left(\frac{\mathcal{N}}{L}\right)^t h^{1/4} (x + h)^{-1/4}.
\]
Since $X_g \succeq (L/\mathcal{N}) I$ and $(\mathcal{N}/L)^t h^{1/4} = L^{-t} \mathcal{N}^{t - 1/64} \le L^{-1/64}$ (as $\mathcal{N} \ge L$), applying this to $X_g$ and taking expectations via \cref{eq:bw-reg-Xg} gives $\E_g X_g^{-t} \preceq (1 + C'' L^{-1/64}) I$, and hence
\[
\E_g\,\rho(g)(L + V_i)^{-t}\rho(g)^*
= \mathcal{N}^{-t}\,\E_g X_g^{-t}
\preceq \bigl(1 + C'' L^{-1/64}\bigr) \mathcal{N}^{-t} I.
\]

Finally, since $\frac{1-\lambda}{4} + 4\lambda < 1$, we have $\mathcal{N} \ge \frac{1-\lambda}{4}(L + v_{i-1}) + 4\lambda(L + v_{i+1})$.
Young's inequality then gives
\[
\mathcal{N} \ge \left(\frac{1-\lambda}{4p}(L + v_{i-1})\right)^p \left(\frac{4\lambda}{q}(L + v_{i+1})\right)^q
= K_\lambda (L + v_{i-1})^p (L + v_{i+1})^q,
\]
where
\[
K_\lambda \coloneqq \left(\frac{1-\lambda}{4p}\right)^p \left(\frac{4\lambda}{q}\right)^q.
\]
At $\lambda = 1/9$ we have $K_{1/9} = 2^{p-q} = 2^{-\beta}$, and $\frac{d}{d\lambda}\log K_\lambda = \frac{q}{\lambda} - \frac{p}{1-\lambda} > 0$ on $(1/9, 1/5)$, so $K_\lambda > 2^{-\beta}$.
Fixing $\kappa \in (2^{-\beta}, K_\lambda)$ and choosing $L \ge 1$ large enough that $(1 + C'' L^{-1/64}) K_\lambda^{-t} \le \kappa^{-t}$ yields \cref{eq:bw-local-casimir}.
\end{proof}

\subsection{Spectral Gap for Short Chains}\label{sec:bw-sub-narrow}

We now apply \cref{lem:bw-local-casimir} across all edges to bound $f(n, d)$ in terms of the chain length $n$ and degree $d$, which in particular yields polynomial decay in $d$ up to the critical length $n \le (1 + \delta)\log_2 d$ for an absolute constant $\delta > 0$.

\begin{proposition}[Length-dependent norm bound]\label{prop:bw-critical-width}
 Let $\kappa \in (2^{-\beta}, 1)$ and $t \in (0, 1/64)$ be the constants from \cref{lem:bw-local-casimir}, and set
\[
a \coloneqq \frac{t}{2}\log_2(1/\kappa),
\qquad
b \coloneqq \frac{\beta t}{2}.
\]
Then $0 < a < b < 1$, and there is an absolute constant $C < \infty$ such that for \revision{all }$n \ge 2$ and all $d \ge 1$,
\begin{equation}\label{eq:bw-width-bound}
f(n, d) \le C\, 2^{a n} (1 + d)^{-b}.
\end{equation}
\end{proposition}
\begin{proof}
For $n = 2$, we have $T = O = P_{[2]}$, which vanishes on $\mathcal{H}_d^\circ$.
\revision{Assume $n\ge 3$}, and restrict to a single irreducible representation of $\mathbf{U}(2^n)$ in $\mathcal{H}_d^\circ$.\footnote{For odd $n$, including $i=n-1$ in $W_E$ yields the same bound on $\kappa_O\kappa_E$ after collecting the boundary terms.}
Let
\[
\mathcal{H}_* \coloneqq \bigcap_{i=1}^n \operatorname{ran}(P_{\{i\}})
\]
be the intersection of all single-site $\mathbf{SU}(2)$-invariant subspaces.
Each $P_{\{i\}}$ commutes with $O$ and $E$ and satisfies $O P_{\{i\}} = O$, so $T = OEO$ is supported on $\mathcal{H}_*$.

Fix the absolute constants $\kappa, t, L$ from \cref{lem:bw-local-casimir}, and use the left-to-right prefixes $[l] = \{1, \dots, l\}$ from \cref{sec:bw-sub-casimir}.
On $\mathcal{H}_*$, we have $V_0 = V_1 = 0$ (since $\mathcal{H}_* \subseteq \operatorname{ran}(P_{\{1\}})$), while $V_n$ is a scalar on our global irreducible representation.
Set
\[
W_O \coloneqq \prod_{\substack{1 \le i \le n-1 \\ i \text{ odd}}} (L + V_i)^{-t},
\qquad
W_E \coloneqq \prod_{\substack{2 \le i \le \revision{n-2} \\ i \text{ even}}} (L + V_i)^{-t}.
\]
Because $O = \E_{\{g_i\}_{i \text{ odd}}} \rho\bigl(\prod_{i \text{ odd}} g_i\bigr)$ is a product of independent Haar averages on the disjoint edges $\{i, i+1\}$ ($i = 1, 3, \dots, n-1$), Haar invariance gives $O = O \rho(g_i) = \rho(g_i)^* O$ for every odd $i$.
Each $g_i$ commutes with $V_l$ for all $l \neq i$, so
\[
\begin{aligned}
O W_O O
&= O \left( \E_{\{g_i\}_{i \text{ odd}}} \prod_{i \text{ odd}} \rho(g_i) (L + V_i)^{-t} \rho(g_i)^* \right) O \\
&= O \left( \prod_{i \text{ odd}} \E_{g_i}\bigl[\rho(g_i) (L + V_i)^{-t} \rho(g_i)^*\bigr] \right) O.
\end{aligned}
\]
Every factor $\E_{g_i}[\rho(g_i)(L + V_i)^{-t}\rho(g_i)^*]$ commutes with all other factors and with all $V_l$ ($l \neq i$).
Applying \cref{lem:bw-local-casimir} to each odd $i$ and multiplying the bounds (they are commuting) gives
\[
O W_O O \preceq \kappa^{-t n/2}\, O \left(\prod_{i \text{ odd}} (L + V_{i-1})^{-pt} (L + V_{i+1})^{-qt}\right) O.
\]
The same calculation on the $n/2 - 1$ even edges $\{i, i+1\}$ ($i = 2, 4, \dots, n-2$) gives
\[
E W_E E \preceq \kappa^{-t(n/2 - 1)}\, E \left(\prod_{i \text{ even}} (L + V_{i-1})^{-pt} (L + V_{i+1})^{-qt}\right) E.
\]
Combining exponents via $p + q = 1$, using $V_0 = V_1 = 0$ on $\mathcal{H}_*$, and applying $L + V_{n-1} \preceq 4(L + V_n)$ from \cref{lem:bw-casimir-decomp}, we obtain
\[
\begin{aligned}
\prod_{i \text{ odd}} (L + V_{i-1})^{-pt} (L + V_{i+1})^{-qt} &= L^{-pt} (L + V_n)^{-qt} W_E, \\
\prod_{i \text{ even}} (L + V_{i-1})^{-pt} (L + V_{i+1})^{-qt} &= L^{qt} (L + V_{n-1})^{pt} W_O \preceq 4^{pt} L^{qt} (L + V_n)^{pt} W_O.
\end{aligned}
\]
Therefore $O W_O O \preceq \kappa_O\, O W_E O$ and $E W_E E \preceq \kappa_E\, E W_O E$, where
\[
\kappa_O \coloneqq \kappa^{-t n/2} L^{-pt} (L + V_n)^{-qt},
\qquad
\kappa_E \coloneqq 4^{pt} \kappa^{-t(n/2 - 1)} L^{qt} (L + V_n)^{pt}.
\]

Since $O$ and $E$ are orthogonal projections ($O, E \preceq I$) commuting with $W_E$ and $W_O$, respectively, we have $O W_E O = W_E^{1/2} O W_E^{1/2} \preceq W_E$ and $E W_O E \preceq W_O$.
Writing $\norm{x}_W^2 \coloneqq \langle x, W x \rangle$ for $x \in \mathcal{H}_*$, it follows that
\[
\norm{EO x}_{W_E}^2
= \langle O x, E W_E E O x \rangle
\le \kappa_E \langle O x, W_O O x \rangle
= \kappa_E \langle x, O W_O O x \rangle
\le \kappa_O \kappa_E \norm{x}_{W_E}^2.
\]
Thus the operator norm of $EO$ with respect to $\norm{\cdot}_{W_E}$ is at most $\sqrt{\kappa_O \kappa_E}$.
For an operator $A$ with spectrum $\sigma(A)$, write $r_{\mathrm{spec}}(A) \coloneqq \max_{\lambda \in \sigma(A)} \lvert\lambda\rvert$ for its spectral radius.
Since the spectral radius is bounded by any induced norm and $(OEO)^m = O(EO)^m$ implies $r_{\mathrm{spec}}(OEO) = r_{\mathrm{spec}}(EO)$, we obtain
\[
\norm{T} = r_{\mathrm{spec}}(OEO) = r_{\mathrm{spec}}(EO) \le \sqrt{\kappa_O \kappa_E} = 4^{pt/2} \kappa^{-t(n-1)/2} \left(1 + \frac{V_n}{L}\right)^{-\beta t / 2}.
\]

It remains to lower-bound $V_n$ in terms of $d$.
Let $\lambda = (\lambda_1, \dots, \lambda_{N_n}) \in \mathbb{Z}^{N_n}$ ($\lambda_1 \ge \dots \ge \lambda_{N_n}$) be the highest weight of our irreducible representation in $\mathcal{H}_d^\circ$.
Since its least balanced degree is $d$, its positive entries sum to $d$ and its negative entries sum to $-d$.
Let $r_0 \coloneqq \max\{r : \lambda_r \ge 0\}$. Then $\sum_{r=1}^{r_0} \lambda_r = d$ and $\sum_{s=r_0+1}^{N_n} (-\lambda_s) = d$.
By Freudenthal's formula for the quadratic Casimir of $\mathbf{U}(N_n)$,
\begin{align*}
C_n
&= \sum_{r=1}^{N_n} \lambda_r(\lambda_r + N_n + 1 - 2r) \\
&\ge \sum_{r=1}^{N_n} (N_n + 1 - 2r)\lambda_r && \text{(since $\lambda_r^2 \ge 0$)} \\
&= \sum_{1 \le r < s \le N_n} (\lambda_r - \lambda_s) && \text{(counting)} \\
&\ge \sum_{r=1}^{r_0} \sum_{s=r_0+1}^{N_n} (\lambda_r - \lambda_s) &&  \\
&= (N_n - r_0) d + r_0 d = N_n d,
\end{align*}
so $V_n = C_n / N_n \ge d$.

Substituting $V_n \ge d$ and $1 + d/L \ge (1 + d)/L$ into the norm bound gives \cref{eq:bw-width-bound} with $C \coloneqq 4^{pt/2} \kappa^{t/2} L^{\beta t/2}$, and $\kappa \in (2^{-\beta}, 1)$, $t \in (0, 1/64)$ imply $0 < a < b < 1$.
\end{proof}

\begin{corollary}[Short chain spectral bound]\label{cor:bw-critical-width}
There exist absolute constants $\delta > 0$, $b_0 > 0$, and $C < \infty$ such that for \revision{all }$n \ge 2$ and all $d \ge 1$ satisfying $n \le (1 + \delta)\log_2 d$,
\[
f(n, d) \le C(1 + d)^{-b_0}.
\]
\end{corollary}
\begin{proof}
Since $a < b$, choose $\delta > 0$ so that $b_0 \coloneqq b - a(1 + \delta) > 0$.
For $n \le (1 + \delta)\log_2 d$, we have $2^{a n} \le d^{a(1+\delta)} \le (1 + d)^{a(1+\delta)}$, and \cref{prop:bw-critical-width} yields $f(n, d) \le C(1 + d)^{-b_0}$.
\end{proof}

\subsection{From Short Chains to Arbitrary Chains}\label{sec:bw-sub-bell}\label{sec:bw-sub-finite}

 We now pass from \cref{prop:bw-critical-width} to \revision{arbitrary lengths} $n > (1 + \delta)\log_2 d$.

Extending our notation from the beginning of the appendix to any interval $I \subseteq [n]$ of dimension $N_I = 2^{|I|}$, let $\ket{\Omega_{I, r, s}} \coloneqq N_I^{-1/2} \sum_{x=1}^{N_I} \ket{x}_r \otimes \ket{x}_s$ on $I$ ($1 \le r, s \le d$), and define
\[
\Omega_{I, r, s} \coloneqq \ket{\Omega_{I, r, s}}\bra{\Omega_{I, r, s}} \otimes I_{\mathrm{rest}},
\qquad
L_{I, r} \coloneqq \bigvee_{s=1}^d \Omega_{I, r, s},
\]
where $L_{I, r}$ is the orthogonal projection onto $\operatorname{span}_{1 \le s \le d} \operatorname{ran}(\Omega_{I, r, s})$.
Let $\deg_I$ be the operator on $I$ whose eigenvalue on each irreducible subspace of $\mathbf{U}(N_I)$ equals its least balanced degree.

The first lemma shows that local Bell-pairing projections on overlapping intervals compose almost as the projection on their union.

\begin{lemma}\label{lem:bw-three-block}
Fix $r \in \{1, \dots, d\}$.
Let $A, B, C \subseteq [n]$ be three consecutive disjoint intervals with dimensions $N_A, N_B, N_C$ satisfying $N_A N_B \ge K d$, $N_B N_C \ge K d$, and $N_B \ge K$.
Then
\begin{equation}\label{eq:bw-three-block}
\norm{L_{AB, r} L_{BC, r} - L_{ABC, r}} \le \delta_1 < \frac{1}{4},
\end{equation}
where $K \ge 1$ is a sufficiently large absolute constant and $\delta_1 \to 0$ as $K \to \infty$.
\end{lemma}
\begin{proof}
For any interval $X \subseteq [n]$, direct contraction gives $\norm{\Omega_{X, r, s} \Omega_{X, r, t}} = 1/N_X$ for all $s \neq t$.
Hence the Gram matrix of the $d$ subspaces $\operatorname{ran}(\Omega_{X, r, s})$ has $1$ on the diagonal and off-diagonal entries of norm at most $1/N_X$, so $\widetilde{L}_X \coloneqq \sum_{s=1}^d \Omega_{X, r, s}$ satisfies
\begin{equation}\label{eq:bw-synthesis-approx}
\norm{\widetilde{L}_X - L_{X, r}} \le \frac{d - 1}{N_X},
\qquad
\widetilde{L}_X \preceq \left(1 + \frac{d - 1}{N_X}\right) L_{X, r}.
\end{equation}
In particular, $\norm{\widetilde{L}_{AB} - L_{AB, r}}$, $\norm{\widetilde{L}_{BC} - L_{BC, r}}$, and $\norm{\widetilde{L}_{ABC} - L_{ABC, r}}$ are all at most $1/K$.

Abbreviate $A_s \coloneqq \Omega_{A, r, s}$, $B_s \coloneqq \Omega_{B, r, s}$, and $C_s \coloneqq \Omega_{C, r, s}$.
Since $\Omega_{XY, r, s} = \Omega_{X, r, s} \Omega_{Y, r, s}$ for disjoint $X, Y$, the diagonal terms ($s = t$) in $\widetilde{L}_{AB} \widetilde{L}_{BC}$ sum to $\widetilde{L}_{ABC}$, leaving
\[
\widetilde{L}_{AB} \widetilde{L}_{BC} - \widetilde{L}_{ABC}
= \sum_{s \neq t} A_s B_s B_t C_t
= \sum_{s \neq t} (A_s B_s C_t)(B_s B_t)(A_s B_t C_t).
\]
Since $A_s B_s C_t$ and $A_s B_t C_t$ are orthogonal projections and $\norm{B_s B_t} = 1/N_B$ for $s \neq t$, Cauchy--Schwarz gives, for any unit vectors $u, v$,
\[
\begin{aligned}
\abs{\langle u, (\widetilde{L}_{AB} \widetilde{L}_{BC} - \widetilde{L}_{ABC}) v \rangle}
&\le \frac{1}{N_B} \sum_{s \neq t} \norm{A_s B_s C_t u}\,\norm{A_s B_t C_t v} \\
&\le \frac{1}{N_B} \left(\sum_{s, t = 1}^d \langle u, A_s B_s C_t u \rangle\right)^{1/2} \left(\sum_{s, t = 1}^d \langle v, A_s B_t C_t v \rangle\right)^{1/2} \\
&= \frac{1}{N_B} \sqrt{\langle u, \widetilde{L}_{AB} \widetilde{L}_C u \rangle\, \langle v, \widetilde{L}_A \widetilde{L}_{BC} v \rangle} \\
&\le \frac{1}{N_B} \sqrt{\norm{\widetilde{L}_{AB}}\,\norm{\widetilde{L}_C}\,\norm{\widetilde{L}_A}\,\norm{\widetilde{L}_{BC}}}.
\end{aligned}
\]
Using \cref{eq:bw-synthesis-approx} together with $N_A N_B \ge K d$, $N_B N_C \ge K d$, and $N_B \ge K$, we obtain
\[
\begin{aligned}
\norm{\widetilde{L}_{AB} \widetilde{L}_{BC} - \widetilde{L}_{ABC}}
&\le \frac{1}{N_B} \sqrt{\left(1 + \frac{d-1}{N_A}\right)\left(1 + \frac{d-1}{N_C}\right)\left(1 + \frac{d-1}{N_A N_B}\right)\left(1 + \frac{d-1}{N_B N_C}\right)} \\
&\le \frac{2}{K}\left(1 + \frac{1}{K}\right).
\end{aligned}
\]
Combining this with \cref{eq:bw-synthesis-approx} for $AB$, $BC$, and $ABC$ yields \cref{eq:bw-three-block} for large $K$.
\end{proof}

Next, we relate the Bell projections $\Omega_{I,r,s}$ on an interval $I$ to the least balanced degrees.
We claim that $\sum_{r, s = 1}^d \Omega_{I, r, s}$ is an approximation of $d - \deg_I$.

\begin{lemma}\label{lem:bw-bell-sum}
For any interval $I$ of dimension $N_I \ge 2d$, on every irreducible subspace of $\mathbf{U}(N_I)$ in $(\mathbb{C}^{N_I})^{\otimes d} \otimes \overline{(\mathbb{C}^{N_I})^{\otimes d}}$ of least balanced degree $\ell \ge 0$,
\begin{equation}\label{eq:bw-bell-sum}
\norm{\sum_{r, s = 1}^d \Omega_{I, r, s} - (d - \ell) I} \le C \frac{d^2}{N_I},
\end{equation}
where $C > 0$ is an absolute constant.
\end{lemma}
\begin{proof}
Set $V \coloneqq \mathbb{C}^{N_I}$ and restrict to an irreducible subspace where $V^{\otimes d}$, $\bar{V}^{\otimes d}$, and $V^{\otimes d} \otimes \bar{V}^{\otimes d}$ transform under $\mathbf{U}(N_I)$ with highest weights $\lambda$, $\mu$, and $\nu$ (where $\nu$ has least balanced degree $\ell \ge 0$).
Let $\{H_a\}$ be an orthonormal Hermitian basis of $M_{N_I}(\mathbb{C})$, and write the $\mathbf{U}(N_I)$ Lie algebra generators on $V^{\otimes d} \otimes \bar{V}^{\otimes d}$ as $G_a^{\mathrm{tot}} = G_a^+ + G_a^-$.
Since $\sum_a H_a \otimes (-H_a^T) = -N_I \ket{\Omega}\bra{\Omega}$, we have $\sum_a G_a^+ G_a^- = -N_I \sum_{r, s = 1}^d \Omega_{I, r, s}$, so the $\mathbf{U}(N_I)$ quadratic Casimir eigenvalues satisfy
\begin{equation}\label{eq:bw-casimir-bell-sum}
2 N_I \sum_{r, s = 1}^d \Omega_{I, r, s} = C_\lambda + C_\mu - C_\nu.
\end{equation}

For $\lambda \vdash d$ ($\lambda_r \ge 0$, $\sum_r \lambda_r = d$), the formula $C_\lambda = \sum_{r=1}^{N_I} \lambda_r(\lambda_r + N_I + 1 - 2r)$ together with $\sum_r \lambda_r^2 \le d^2$ gives
\[
C_\lambda = N_I d + O(d^2),
\qquad
C_\mu = N_I d + O(d^2),
\qquad
C_\nu = 2 N_I \ell + O(d^2),
\]
where the last estimate uses that the positive and negative entries of $\nu$ have sums $\ell$ and $-\ell$ and lengths at most $d$.
Dividing \cref{eq:bw-casimir-bell-sum} by $2 N_I$ yields \cref{eq:bw-bell-sum}.
\end{proof}

\begin{corollary}\label{cor:bw-unmatched-slots}
For any interval $I$ of dimension $N_I \ge 2d$,
\begin{equation}\label{eq:bw-unmatched-slots}
\sum_{r=1}^d (I - L_{I, r}) \preceq \left(\deg_I + C_1 \frac{d^2}{N_I}\right) \mathbf{1}_{\{\deg_I \ge 1\}},
\end{equation}
where $C_1 > 0$ is an absolute constant.
\end{corollary}
\begin{proof}
By Schur--Weyl duality, the $\mathbf{U}(N_I)$-invariant subspace $\{\deg_I = 0\}$ is spanned by the complete Bell-pairing states $\bigotimes_{r=1}^d \ket{\Omega_{I, r, \sigma(r)}}$ ($\sigma \in S_d$); each such state lies in $\operatorname{ran}(\Omega_{I, r, \sigma(r)}) \subseteq \operatorname{ran}(L_{I, r})$, so every $I - L_{I, r}$ vanishes on $\{\deg_I = 0\}$.
By \cref{eq:bw-synthesis-approx}, each $r \in [d]$ satisfies $\sum_{s=1}^d \Omega_{I, r, s} \preceq \bigl(1 + \frac{d-1}{N_I}\bigr) L_{I, r} \preceq L_{I, r} + \frac{d-1}{N_I} I$.
Summing over $r = 1, \dots, d$ and applying \cref{lem:bw-bell-sum} on each irreducible subspace with $\ell \ge 1$ gives
\[
\sum_{r=1}^d (I - L_{I, r})
\preceq d I - \sum_{r, s = 1}^d \Omega_{I, r, s} + \frac{d(d - 1)}{N_I} I
\preceq \left(\ell + C_1 \frac{d^2}{N_I}\right) I,
\]
which proves \cref{eq:bw-unmatched-slots}.
\end{proof}

Finally, we reduce arbitrary lengths to the short-chain regime.
We cover the chain by overlapping short intervals (pairs of adjacent blocks).
We show that a vector of global degree $d$ cannot ``hide its degree between these intervals'': \cref{lem:bw-three-block} and \cref{cor:bw-unmatched-slots} force its local degrees across the intervals to sum to at least a constant fraction of $d$.
On either disjoint family, the global operator $T = OEO$ is upper-bounded by a tensor product of independent short-chain operators, which contracts polynomially in $d$ whether that total local degree is spread across many nontrivial intervals (via \cref{eq:bw-baer-haah}) or concentrated on one interval (via \cref{prop:bw-critical-width}).
\begin{proposition}\label{prop:bw-all-widths}
    Let $\delta$ be defined as in \cref{cor:bw-critical-width}.
For all $d \ge 1$ and \revision{all }$n > (1 + \delta)\log_2 d$,
\begin{equation}\label{eq:bw-all-widths}
f(n, d) \le C' (1 + d)^{-c'},
\end{equation}
where $\delta > 0$ is the constant from \cref{cor:bw-critical-width} and $C', c' > 0$ are absolute constants.
\end{proposition}

\begin{figure}[!htbp]
\centering
\begin{tikzpicture}[x=1cm,y=1cm,font=\small,
    block/.style={draw=black!65,fill=black!4,rounded corners=1pt},
    oddpair/.style={draw=blue!55!black,fill=blue!8,rounded corners=1.5pt},
    evenpair/.style={draw=orange!75!black,fill=orange!10,rounded corners=1.5pt},
    endpoint/.style={draw=black!35,densely dashed,fill=black!2,rounded corners=1.5pt,text=black!55},
    dim/.style={{Stealth[length=3.5pt]}-{Stealth[length=3.5pt]},black!70}]

    \foreach \x in {1.9,3.8,5.7,7.6}
        \draw[black!18,densely dotted] (\x,-0.52) -- (\x,1.32);

    \draw[dim] (0.04,2.22) -- node[above=2pt,font=\scriptsize] {$|X_1| = L_*/2$} (1.86,2.22);
    \draw[dim] (3.84,2.22) -- node[above=2pt,font=\scriptsize] {$|I_3| = L_* = (1+\delta)\log_2 d$} (7.56,2.22);

    \node[anchor=east,text=black!75] at (-0.25,1.60) {blocks};
    \foreach \k in {1,...,5} {
        \pgfmathsetmacro{\xL}{(\k-1)*1.9}
        \pgfmathsetmacro{\xR}{\k*1.9}
        \pgfmathsetmacro{\xM}{(\xL+\xR)/2}
        \draw[block] (\xL,1.32) rectangle (\xR,1.88);
        \node at (\xM,1.60) {$X_{\k}$};
    }

    \node[anchor=east,text=blue!55!black] at (-0.25,0.72) {$\sigma = \mathrm{odd}$};
    \draw[oddpair] (0.03,0.46) rectangle (3.77,0.98) node[midway] {$I_1 = X_1 X_2$};
    \draw[oddpair] (3.83,0.46) rectangle (7.57,0.98) node[midway] {$I_3 = X_3 X_4$};
    \draw[endpoint] (7.63,0.46) rectangle (9.47,0.98) node[midway,font=\scriptsize] {$O$ on $X_5$};

    \node[anchor=east,text=orange!75!black] at (-0.25,-0.16) {$\sigma = \mathrm{even}$};
    \draw[endpoint] (0.03,-0.42) rectangle (1.87,0.10) node[midway,font=\scriptsize] {$O$ on $X_1$};
    \draw[evenpair] (1.93,-0.42) rectangle (5.67,0.10) node[midway] {$I_2 = X_2 X_3$};
    \draw[evenpair] (5.73,-0.42) rectangle (9.47,0.10) node[midway] {$I_4 = X_4 X_5$};
\end{tikzpicture}
\caption{
Partition of the chain into blocks $X_1,\dots,X_{n_{\mathrm{blk}}}$
(shown for $n_{\mathrm{blk}}=5$).
The overlapping pairs $I_i=X_iX_{i+1}$ form two families of
disjoint intervals according to the parity of $i$.
Only the odd layer $O$ is retained on uncovered endpoint blocks.}
\label{fig:bw-block-pairs}
\end{figure}
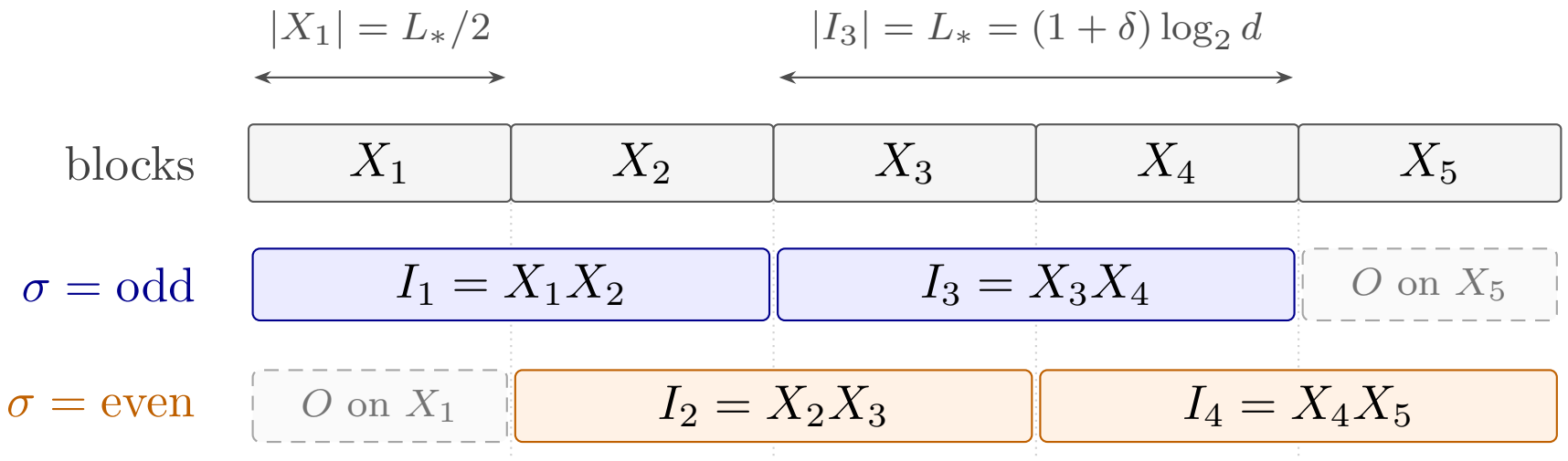

\begin{proof}
Let $a, b, C$ be the constants from \cref{prop:bw-critical-width}, and fix a sufficiently large absolute integer $K$ so that \cref{lem:bw-three-block} holds with $\delta_1 < 1/4$.
We may assume $d$ is sufficiently large (we can always absorb smaller $d$ into $C'$ via $f(n, d) \le \gamma < 1$), and set $L_* \coloneqq (1 + \delta)\log_2 d$.

\revision{
Partition $[n]$ into consecutive blocks $X_1,\dots,X_{n_{\mathrm{blk}}}$ of length $L_*/2$, and set $I_i=X_iX_{i+1}$ for $1\le i<n_{\mathrm{blk}}$.\footnote{For simplicity, we assume that $L_*/2$ is an even integer dividing $n$. In general, we can always partition $[n]$ into consecutive blocks so that each $X_i$ starts at an odd-numbered site and satisfies $N_{X_i}\ge K$, and every adjacent pair satisfies $L_*-C_0\le |X_i|+|X_{i+1}|\le L_*+C_0$ for an absolute constant $C_0$. The proof below then goes through with different absolute constants.}
Then $N_{X_i}\ge K$, and each $I_i$ starts with an $O$-edge and satisfies $N_{I_i}=d^{1+\delta}$.
}

Fix $r \in \{1, \dots, d\}$.
For each $2 \le i \le n_{\mathrm{blk}} - 1$, applying \cref{lem:bw-three-block} to $(X_1\cdots X_{i-1}, X_i, X_{i+1})$ gives
\[
\norm{L_{X_1\cdots X_i, r} L_{X_iX_{i+1},r} - L_{X_1\cdots X_{i+1}, r}} \le \delta_1 < \frac{1}{4}.
\]
Whenever two projections $P, Q$ and $R \preceq P, Q$ satisfy $\norm{P Q - R} < 1$, we have $\operatorname{ran}(P) \cap \operatorname{ran}(Q) = \operatorname{ran}(R)$ (indeed, any $x \in \operatorname{ran}(P) \cap \operatorname{ran}(Q)$ with $R x = 0$ obeys $x = (PQ - R)x$ and hence $x = 0$).
By induction, $\bigcap_{i=1}^{n_{\mathrm{blk}}-1} \operatorname{ran}(L_i) = \operatorname{ran}(L_{[n], r})$.
Define $L_i \coloneqq L_{X_iX_{i+1},r}$ ($1 \le i \le n_{\mathrm{blk}} - 1$), $h_i \coloneqq I - L_i$ and $\mathbf{H}_r \coloneqq \sum_{i=1}^{n_{\mathrm{blk}}-1} h_i$.
The above equation implies 
\begin{equation*}
    \ker(\mathbf{H}_r) = \bigcap_{i=1}^{n_{\mathrm{blk}}-1} \operatorname{ran}(L_i) = \operatorname{ran}(L_{[n], r}).
\end{equation*}

We estimate the spectral gap of $\mathbf{H}_r$ using a Knabe-type argument~\cite{Knabe,HaferkampHunterJones}.
Non-neighboring projections $h_i, h_{i'}$ ($|i - i'| \ge 2$) act on disjoint pairs and commute.
For neighboring terms, $\norm{L_i L_{i+1} - L_{X_i X_{i+1} X_{i+2}, r}} \le \delta_1$ from \cref{lem:bw-three-block} implies $h_i h_{i+1} + h_{i+1} h_i \succeq -\delta_1(h_i + h_{i+1})$ on the whole space.
Hence on $\ker L_{[n], r}$,
\[
\mathbf{H}_r^2 = \sum_{i=1}^{n_{\mathrm{blk}}-1} h_i + \sum_{|i - i'| \ge 2} h_i h_{i'} + \sum_{i=1}^{n_{\mathrm{blk}}-2} (h_i h_{i+1} + h_{i+1} h_i)
\succeq (1 - 2\delta_1) \mathbf{H}_r.
\]
This yields $\mathbf{H}_r \succeq g_* I$ on $\ker L_{[n], r}$, where $g_* \coloneqq 1 - 2\delta_1 > 1/2$.

For each parity $\sigma \in \{\mathrm{odd}, \mathrm{even}\}$ (writing $i \in \sigma$ for odd or even $i \in \{1, \dots, n_{\mathrm{blk}}-1\}$), define
\[
D_\sigma \coloneqq \sum_{i \in \sigma} \bigl(\deg_{I_i} + C_1 d^{1-\delta}\bigr) \mathbf{1}_{\{\deg_{I_i} \ge 1\}}.
\]
Since $\mathcal{H}_d^\circ \subseteq \ker L_{[n], r}$ for every $r$ and \revision{$d^2 / N_{I_i} = d^{1-\delta}$}, summing $\mathbf{H}_r \succeq g_* I$ over $r = 1, \dots, d$ and applying \cref{cor:bw-unmatched-slots} on each $I_i$ gives
\begin{equation}\label{eq:bw-D-lb}
P_d^\circ (D_{\mathrm{odd}} + D_{\mathrm{even}}) P_d^\circ
\succeq P_d^\circ \left(\sum_{r=1}^d \mathbf{H}_r\right) P_d^\circ
\succeq g_* d P_d^\circ.
\end{equation}

For any $x \in \mathcal{H}_d^\circ$, since $T$ preserves $\mathcal{H}_d^\circ$, applying \cref{eq:bw-D-lb} to $T^{1/2} x \in \mathcal{H}_d^\circ$ gives
\begin{equation*}
    \begin{aligned}
    g_* d \langle x, T x \rangle
    = g_* d \norm{T^{1/2} x}^2
    &\le \langle T^{1/2} x,\, (D_{\mathrm{odd}} + D_{\mathrm{even}}) T^{1/2} x \rangle\\
    &\le \bigl(\norm{T^{1/2} D_{\mathrm{odd}} T^{1/2}} + \norm{T^{1/2} D_{\mathrm{even}} T^{1/2}}\bigr)\norm{x}^2.
    \end{aligned}
\end{equation*}
For each parity $\sigma \in \{\mathrm{odd}, \mathrm{even}\}$, the pairs $\{I_i : i \in \sigma\}$ are mutually disjoint.
Dropping from $E$ in $T = OEO$ the gates crossing their boundaries increases $T$ in positive semidefinite order to $R_\sigma \coloneqq \bigotimes_{i \in \sigma} T_{I_i}$ (tensored with $O$ on any uncovered endpoint block).
Since each $T_{I_i}$ commutes with $\deg_{I_i}$, the operator $R_\sigma$ commutes with $D_\sigma$.
Using $0 \preceq T \preceq R_\sigma$, we obtain
\[
\norm{T^{1/2} D_\sigma T^{1/2}}
= \norm{D_\sigma^{1/2} T D_\sigma^{1/2}}
\le \norm{D_\sigma^{1/2} R_\sigma D_\sigma^{1/2}}
= \norm{D_\sigma R_\sigma},
\]
and therefore
\begin{equation}\label{eq:bw-f-DR}
f(n, d) \le \frac{\norm{D_{\mathrm{odd}} R_{\mathrm{odd}}} + \norm{D_{\mathrm{even}} R_{\mathrm{even}}}}{g_* d}.
\end{equation}

It remains to bound $\norm{D_\sigma R_\sigma}$ for a fixed $\sigma \in \{\mathrm{odd}, \mathrm{even}\}$.
Since both $D_\sigma$ and $R_\sigma$ preserve every joint eigenspace of $(\deg_{I_i})_{i \in \sigma}$, fix one such eigenspace with $m$ nontrivial pairs ($\deg_{I_i} \ge 1$).
If $m = 0$, then $D_\sigma = 0$ on this eigenspace.
Now assume $m \ge 1$ and let $w \coloneqq \max_{i \in \sigma} \deg_{I_i} \le d$ be the maximum local degree.
Since $D_\sigma$ has $m$ nonzero summands, each at most $w + C_1 d^{1-\delta}$, we have
\[
\norm{D_\sigma} \le m\bigl(w + C_1 d^{1-\delta}\bigr).
\]
For $R_\sigma$, its norm is the product of the norms of its tensor factors.
Every trivial factor ($\deg_{I_i} = 0$ or $O$) has norm at most $1$, and every nontrivial pair satisfies $\norm{T_{I_i}} \le \gamma$ by \cref{eq:bw-baer-haah}.
On a pair $I_{i^*}$ achieving $\deg_{I_{i^*}} = w$, \cref{prop:bw-critical-width} \revision{gives} $\norm{T_{I_{i^*}}} \le f(|I_{i^*}|, w) \le C\, d^{a(1+\delta)}(1 + w)^{-b}$.
Multiplying over all factors yields
\[
\norm{R_\sigma} \le \gamma^{m-1} \min\bigl\{\gamma,\; C\, d^{a(1+\delta)}(1 + w)^{-b}\bigr\}.
\]
Multiplying the bounds on $\norm{D_\sigma}$ and $\norm{R_\sigma}$ (using the second term in the minimum for $w$ and the first for $C_1 d^{1-\delta}$), and noting that $m\gamma^{m-1}$ is uniformly bounded and $w(1 + w)^{-b} \le d^{1-b}$ (since $b < 1$ and $w \le d$), we obtain
\[
\norm{D_\sigma R_\sigma}
\le m\gamma^{m-1}\Bigl(C\, d^{a(1+\delta)} w(1 + w)^{-b} + C_1 \gamma d^{1-\delta}\Bigr)
\le C_2\bigl(d^{1 + a(1+\delta) - b} + d^{1-\delta}\bigr).
\]
As this bound is uniform over all joint eigenspaces, substituting it into \cref{eq:bw-f-DR} gives
\[
f(n, d) \le \frac{2 C_2}{g_*}\bigl(d^{-b_0} + d^{-\delta}\bigr),
\]
proving \cref{eq:bw-all-widths} with $c' \coloneqq \min\{b_0,\delta\} > 0$, where $b_0=b-a(1+\delta)$ as in \cref{cor:bw-critical-width}.
Combining \cref{cor:bw-critical-width,prop:bw-all-widths} completes the proof of \cref{thm:bw-degree-gap}.

\end{proof}

\section{Brickwall: Partition Evolution}\label{app:markov-step}

In this appendix, we prove \cref{prop:bw-step} for the Markov evolution $\mathcal{P} \to \mathcal{P}'$ defined in \cref{def:bw-evolution}.
The proof splits into a single-partition branching inequality (\cref{app:markov-branching}) and an exponential-moment estimate (\cref{app:markov-mgf}), which we combine to conclude \cref{prop:bw-step}.

Throughout, for a $\Delta$-thick cut set $S \subseteq [n_0 - 1]$ with groups $G_1, \dots, G_{n_{\mathrm{grp}}}$ as in \cref{def:bw-evolution}, write $\mathcal{T} \coloneqq \{1, 3, \dots\} \cap [n_{\mathrm{grp}}]$ for the odd-indexed groups and $K_{\mathrm{ret}} \coloneqq \bigcup_{r \notin \mathcal{T}} G_r$ for the retained even-indexed groups.
Two combinatorial properties follow directly from \cref{def:bw-evolution}:
\begin{itemize}[nosep]
    \item Pairing each even-indexed group $G_{2l}$ with the preceding odd-indexed group $G_{2l-1}$ and using $|G_{2l}| < 2\Delta \le 2|G_{2l-1}|$ gives
    \begin{equation}\label{eq:bw-trial-half}
    \sum_{r \in \mathcal{T}} |G_r| \ge \frac{1}{3} |N(S)|.
    \end{equation}
\item Cutting $[n]$ at $K_{\mathrm{ret}}$ places the odd-indexed groups $\{G_r\}_{r \in \mathcal{T}}$ into pairwise distinct intervals, since any $r < r'$ in $\mathcal{T}$ are separated by $G_{r+1} \subseteq K_{\mathrm{ret}}$; denote the interval containing $G_r$ by $I_r$.
\end{itemize}

\subsection{Single-Partition Branching Inequality}\label{app:markov-branching}

For any contiguous union of basic cells $I = D_a \cup \cdots \cup D_b$ and any internal cut set $K \subseteq \{a, \dots, b - 1\}$, let $\mathcal{I}(I, K)$ be the partition of $I$ induced by $K$, and define the local product projection on $I$ by
\[
Q_{I,s'}(K) \coloneqq O_I \prod_{I' \in \mathcal{I}(I, K)} P_{I',s'},
\qquad s'\in\{0,s\},
\]
where $O_I= \prod_{i=a}^b P_{D_i}$ as defined in \cref{eq:OIEIdef}.
We abbreviate $Q_{[n],s'}(K)$ as $Q_{s'}(K)$ and $Q_{I,s'}(\varnothing)$ as $Q_{I,s'}$.
Since every block in $\mathcal{I}(I, K)$ is a union of basic cells, $Q_{I,0}(K)=\prod_{I' \in \mathcal{I}(I, K)} P_{I'}$ and $O_I Q_{I,s'}(K) = Q_{I,s'}(K) O_I = Q_{I,s'}(K)$.

\begin{lemma}[Branching]\label{lem:bw-branching}
For any $\Delta$-thick cut set $S \subseteq [n_0 - 1]$, $s'\in\{0,s\}$, and $\Mom = OE$,
\begin{equation}\label{eq:bw-psd-rule}
\Mom Q_{s'}(S) \Mom^* \preceq \E\bigl[Q_{s'}(\Psi_{1-q_{s'}}(S))\bigr].
\end{equation}
\end{lemma}
\begin{proof}
Fix $s'\in\{0,s\}$ and write $q=q_{s'}$ (the spectral parameters from \cref{eq:bw-baer-haah} and \cref{thm:bw-degree-gap}).
For $S=\varnothing$, the claim follows from $\Psi_{1-q}(\varnothing)=\varnothing$ and 
\[
\Mom Q_{[n],s'}\Mom^*
= (OEO)^2 P_{[n],s'}
\preceq O P_{[n],s'}
= Q_{[n],s'},
\]
since $P_{[n],s'}$ commutes with both $O$ and $E$.

Assume $S \neq \varnothing$.
We first show that $Q_{s'}(N(S)) \Mom Q_{s'}(S) = \Mom Q_{s'}(S)$, for which it suffices to check $Q_{I',s'} \Mom Q_{s'}(S) = \Mom Q_{s'}(S)$ for every interval $I' = D_a \cup \cdots \cup D_b \in \mathcal{I}([n], N(S))$:
\begin{itemize}[nosep]
    \item \emph{Case $a = b$.}
    Here $Q_{I',s'} = P_{D_a}$, so $Q_{I',s'} \Mom = P_{D_a} O E = \Mom$.
    \item \emph{Case $b > a$.}
    Here $\{a, \dots, b-1\} \cap N(S) = \varnothing$, so $a - 1, a, \dots, b \notin S$, and $I'$ lies inside a block $J \in \mathcal{I}([n], S)$ separated from $\partial J$ by at least one basic cell on each side.
    The factors of $E$ inside $J$ preserve $\operatorname{ran} P_{J,s'} \subseteq \operatorname{ran} P_{I',s'}$ (by restricting the mixed tensor representation to $I'$), while all other factors of $E$ act outside $I'$ and hence also preserve $\operatorname{ran} P_{I',s'}$.
    Since $O$ commutes with $P_{I',s'}$ and satisfies $O_{I'} O = O$, the range of $\Mom Q_{s'}(S)$ lies in $\operatorname{ran} O_{I'} \cap \operatorname{ran} P_{I',s'} = \operatorname{ran} Q_{I',s'}$, giving $Q_{I',s'} \Mom Q_{s'}(S) = \Mom Q_{s'}(S)$.
\end{itemize}
Therefore $Q_{s'}(N(S)) \Mom Q_{s'}(S) = \Mom Q_{s'}(S)$, and hence
\begin{equation}\label{eq:bw-QS-absorb}
\Mom Q_{s'}(S) \Mom^* = Q_{s'}(N(S)) \bigl(\Mom Q_{s'}(S) \Mom^*\bigr) Q_{s'}(N(S)).
\end{equation}

Next, we upper-bound $\Mom Q_{s'}(S) \Mom^*$ by a product of block operators $T_I$ on the partition $\mathcal{I}([n], K_{\mathrm{ret}})$.
Let $\widehat{E}$ be obtained from $E = \prod_{e \in E_{\mathrm{even}}} P_e$ by omitting the projections $P_e$ on edges $e$ that cross any cut in $K_{\mathrm{ret}}$.
Since $Q_{s'}(S) \preceq I$ and $E \preceq \widehat{E}$, it follows that
\[
\Mom Q_{s'}(S) \Mom^* = O E Q_{s'}(S) E O \preceq O E O \preceq O \widehat{E} O = \prod_{I \in \mathcal{I}([n], K_{\mathrm{ret}})} T_I.
\]
On each trial interval $I_r$ ($r \in \mathcal{T}$), the uniform gap \cref{eq:bw-baer-haah} (for $s'=0$) and \cref{thm:bw-degree-gap} (for $s'=s$) give
\[
T_{I_r} \preceq Q_{I_r,s'} + q(O_{I_r} - Q_{I_r,s'}) = (1 - q) Q_{I_r,s'} + q O_{I_r}.
\]
Meanwhile, $Q_{s'}(N(S))$ factors across $I \in \mathcal{I}([n], K_{\mathrm{ret}})$ as
\[
Q_{s'}(N(S)) = \Biggl(\prod_{I \in \mathcal{I}([n], K_{\mathrm{ret}}) \setminus \{I_r\}_{r \in \mathcal{T}}} Q_{I,s'}\Biggr) \prod_{r \in \mathcal{T}} Q_{I_r,s'}(G_r).
\]
On each trial interval, $Q_{I_r,s'} \preceq Q_{I_r,s'}(G_r) \preceq O_{I_r}$, since the mixed tensor representation of bidegree $(s',s')$ restricts to a direct sum of copies of the same representation on each subinterval.
Compressing the bound on $T_{I_r}$ by $Q_{I_r,s'}(G_r)$ gives
\[
Q_{I_r,s'}(G_r) T_{I_r} Q_{I_r,s'}(G_r) \preceq (1-q)Q_{I_r,s'} + q Q_{I_r,s'}(G_r).
\]
On every other interval, $Q_{I,s'} T_I Q_{I,s'} \preceq Q_{I,s'}$.
Substituting these bounds into \cref{eq:bw-QS-absorb} gives
\begin{equation}\label{eq:bw-branch-prod}
\Mom Q_{s'}(S) \Mom^*
\preceq
\Biggl(\prod_{I \in \mathcal{I}([n], K_{\mathrm{ret}}) \setminus \{I_r\}_{r \in \mathcal{T}}} Q_{I,s'}\Biggr)
\prod_{r \in \mathcal{T}} \Bigl( (1 - q) Q_{I_r,s'} + q Q_{I_r,s'}(G_r) \Bigr)
= \E\bigl[Q_{s'}(\Psi_{1-q}(S))\bigr],
\end{equation}
which proves \cref{eq:bw-psd-rule}.
\end{proof}

\subsection{Exponential-Moment Contraction and Proof of Proposition~\ref{prop:bw-step}}\label{app:markov-mgf}

\begin{lemma}\label{lem:bw-phi-mgf}
For any $\Delta$-thick cut set $S \subseteq [n_0 - 1]$, any $p \in [0, 1]$, and any $t \ge 0$ satisfying $(1-p)e^{2 \Delta t} \le 1$, the random cut set $\Psi_p(S)$ satisfies
\begin{equation}\label{eq:bw-phi-mgf}
\log \E\bigl[e^{t |\Psi_p(S)|}\bigr] \le t \left(1 + \frac{2}{\Delta}\right) \frac{2 + (1-p)e^{2 \Delta t}}{3}\, |S|.
\end{equation}
\end{lemma}
\begin{proof}
For $S = \varnothing$, both sides vanish.
Assume $S \neq \varnothing$.
Let $w_r \coloneqq |G_r| \le 2\Delta - 1$ for $1 \le r \le n_{\mathrm{grp}}$, so that $\sum_{r=1}^{n_{\mathrm{grp}}} w_r = |N(S)|$ and $|\Psi_p(S)| = \sum_{r \notin \mathcal{T}} w_r + \sum_{r \in \mathcal{T}} Y_r w_r$, where $Y_r \in \{0, 1\}$ are independent with $\E[Y_r] = 1-p$.
Using $\log(p + (1-p)e^{t w_r}) \le (1-p)(e^{t w_r} - 1) \le (1-p)t w_r e^{2 \Delta t}$ for each $r \in \mathcal{T}$, we obtain
\[
\log \E\bigl[e^{t |\Psi_p(S)|}\bigr]
\le t \Biggl( \sum_{r \notin \mathcal{T}} w_r + (1-p)e^{2 \Delta t} \sum_{r \in \mathcal{T}} w_r \Biggr)
= t \Biggl( |N(S)| - \bigl(1 - (1-p)e^{2 \Delta t}\bigr) \sum_{r \in \mathcal{T}} w_r \Biggr).
\]
Since $1 - (1-p)e^{2 \Delta t} \ge 0$, substituting \cref{eq:bw-trial-half} and \cref{eq:bw-C2-size} gives \cref{eq:bw-phi-mgf}.
\end{proof}

\begin{proof}[Proof of \cref{prop:bw-step}]
Write $X \coloneqq \Mom Q_{\mathcal{P}} \Mom^*$.
Since $Q_{\mathcal{P}} = Q_0(S_{\mathrm{f}}) Q_s(S_{\mathrm{c}})$, we have $Q_{\mathcal{P}} \preceq Q_s(S_{\mathrm{c}})$ and $Q_{\mathcal{P}} \preceq Q_0(S_{\mathrm{f}})$.
Applying \cref{lem:bw-branching} separately to $S_{\mathrm{c}}$ and to $S_{\mathrm{f}}$ gives
\[
\begin{aligned}
0 \preceq X &\preceq U \coloneqq \E\bigl[Q_s(\Psi_{1-q_{s}}(S_{\mathrm{c}}))\bigr], \\
0 \preceq X &\preceq \E\bigl[Q_0(\Psi_{1-q_0}(S_{\mathrm{f}}))\bigr] \preceq V \coloneqq \E\bigl[Q_0\bigl(\Psi_{1-q_0}(S_{\mathrm{f}}) \cup N(S_{\mathrm{c}})\bigr)\bigr],
\end{aligned}
\]
since adjoining $N(S_{\mathrm{c}})$ refines the partition and increases $Q_0(\cdot)$.
Because every realization $\Psi_{1-q_0}(S_{\mathrm{f}}) \cup N(S_{\mathrm{c}})$ in $V$ contains $N(S_{\mathrm{c}})$ while every realization $\Psi_{1-q_{s}}(S_{\mathrm{c}})$ in $U$ is contained in $N(S_{\mathrm{c}})$, every fine projection in $V$ commutes with every coarse projection in $U$; hence $U V = V U$.

Since $U$ and $V$ are commuting positive semidefinite operators with $0 \preceq X \preceq U$ and $0 \preceq X \preceq V$, we have $X \preceq U^{1/2} V^{1/2}$.
Indeed, for any $\delta > 0$,
\[
(X + \delta I)^{-1}
\succeq \frac{1}{2}\bigl((U + \delta I)^{-1} + (V + \delta I)^{-1}\bigr)
\succeq (U + \delta I)^{-1/2}(V + \delta I)^{-1/2}.
\]
Taking inverses and letting $\delta \downarrow 0$ yields $X \preceq U^{1/2} V^{1/2}$.
Just as in \cref{eq:bw-branch-prod}, both $U$ and $V$ factor as tensor products over disjoint intervals.
On each trial interval $I_r$, let $P_-$ and $P_+$ be the orthogonal projections obtained by deleting and retaining the cuts in $G_r$, respectively (for $V$, cuts in $N(S_{\mathrm{c}})$ are always retained).
Since $P_- \preceq P_+$ are orthogonal projections,
\[
\bigl((1 - q) P_- + q P_+\bigr)^{1/2} = P_- + \sqrt{q}\,(P_+ - P_-) = (1 - \sqrt{q}) P_- + \sqrt{q}\, P_+.
\]
Thus taking the square root of each factor in $U$ and $V$ changes each merge probability from $1 - q$ to $p = 1 - \sqrt{q}$, so $U^{1/2} V^{1/2} = \E[Q_{\mathcal{P}'} \mid \mathcal{P}]$ under the independent joint rule \cref{eq:bw-joint-Phi}.
This proves the first inequality in \cref{eq:bw-one_step_QP}.

For the exponential moment bound, since $p_0 > 0$, we may fix an absolute integer $\Delta \ge 2$ large enough that $\theta_0 \coloneqq (1 + 2/\Delta)(1 - p_0/3) < 1$, and set $\theta_1 \coloneqq (1 + \theta_0)/2 < 1$ and $\theta \coloneqq (1 + \theta_1)/2 < 1$.
Set $L_s \coloneqq \log(1+s) \ge 1$.
Because $1-p_{s} \le C^{1/2}(1+s)^{-c/2}$, we may choose absolute constants $u, v_0 > 0$ (with $2 v_0 \le (\theta - \theta_1) u$) such that
\[
\begin{aligned}
\left(1 + \frac{2}{\Delta}\right) \frac{2 + (1-p_0)e^{4 \Delta v_0}}{3} &\le \theta_1,
\qquad
\left(1 + \frac{2}{\Delta}\right) \frac{2 + (1-p_{s})e^{4 \Delta u L_s}}{3} \le \theta_1, \\
\max\bigl((1-p_0)e^{4 \Delta v_0},\; (1-p_{s})e^{4 \Delta u L_s}\bigr) &\le 1.
\end{aligned}
\]
By \cref{eq:bw-C2-size} (as $\Delta \ge 2$), $|S_{\mathrm{f}}'| \le |\Psi_{p_0}(S_{\mathrm{f}})| + |N(S_{\mathrm{c}})| \le |\Psi_{p_0}(S_{\mathrm{f}})| + 2|S_{\mathrm{c}}|$.
By independence of the two $\Psi$ draws and \cref{lem:bw-phi-mgf} (applied with parameters $2 v_0$ and $2 u L_s$),
\[
\log \E\bigl[e^{2 Z(\mathcal{P}')} \;\big|\; \mathcal{P}\bigr]
\le 2 \theta_1 u L_s |S_{\mathrm{c}}| + 2 \theta_1 v_0 |S_{\mathrm{f}}| + 4 v_0 |S_{\mathrm{c}}|
\le 2 \theta Z(\mathcal{P}),
\]
which completes the proof of \cref{prop:bw-step}.
\end{proof}

\section{Brickwall: Degree Reduction}\label{app:degree-reduction}

In this appendix, we prove \cref{prop:bw-deletion}. 
For convenience, we restate \cref{eq:deletion-cuts}:
\[
K_d(\mathcal{P}, \ell)
\le \exp\!\Bigl(C \log(ed) \bigl[s(f - a) + h a\bigr]\Bigr)\, K_{d-h}(\mathcal{P}, \ell),
\]
where $a = |S_{\mathrm{c}}|$ and $f = |S_{\mathrm{f}}|$.

For any state $\mathcal{P} = (S_{\mathrm{c}}, S_{\mathrm{f}})$, define the auxiliary state $\mathcal{P}^\flat \coloneqq (S_{\mathrm{c}}, S_{\mathrm{c}})$; since $P_I P_{I, s} = P_I$ for every coarse block $I$, its middle operator is the product of exact Haar projections $Q_{\mathcal{P}^\flat} = \prod_{I\text{ coarse}} P_I$.

The proof of \cref{prop:bw-deletion} passes through $\mathcal{P}^\flat$ in three steps:
\begin{enumerate}[nosep]
    \item \emph{Replacing coarse blocks by Haar:}
    We replace $\mathcal P$ by $\mathcal{P}^\flat$ and bound the cost (in terms of $Q_{P}$ and $Q_{\mathcal{P}^\flat}$) of doing so.
    Technically, consider each coarse block $B$ and all fine blocks $I$ inside $B$, we compare $P_{B,s}\prod_{I \subseteq B} P_I$ with $P_B$, the exact Haar projection on $B$ (\cref{lem:bw-block-conversion}). 
    \item \emph{Degree reduction:} 
    We perform degree reduction on $\mathcal{P}^\flat$, one degree at a time (\cref{lem:bw-one-copy}), up to $h$ degrees. 
    This step ends up with $K_{d-h}(\mathcal{P}^\flat, \ell)$.
    \item \emph{Returning from $\mathcal{P}^\flat$ to $\mathcal{P}$:} Since $Q_{\mathcal{P}^\flat} \preceq Q_{\mathcal{P}}$, operator monotonicity gives $K_{d-h}(\mathcal{P}^\flat, \ell) \le K_{d-h}(\mathcal{P}, \ell)$.
\end{enumerate}

\subsection{Degree Reduction for Auxiliary States}\label{app:bw-one-copy}

\begin{lemma}\label{lem:bw-diag-decouple}
Let $D \ge 2$ and $d \ge 1$ be integers, and let $f \in \operatorname{Poly}_{d-1}(D) \otimes \operatorname{Poly}_1(D)$.
For independent Haar unitaries $U, V \in \mathbf{SU}(D)$,
\begin{equation*}
\E_{U \sim \mathbf{SU}(D)} \abs{f(U, U)}^2 \le d^2\, \E_{U, V \sim \mathbf{SU}(D)} \abs{f(U, V)}^2.
\end{equation*}
\end{lemma}
\begin{proof}
As in the proof of \cref{lem:polarization}, write $U = A \diag(z) B^*$ and $V = A \diag(z) \diag(x) B^*$, where $A, B \in \mathbf{SU}(D)$ are independent Haar unitaries, $z \in T_D$ is Haar random, and $x \in T_D$ is the vector of eigenvalues of an independent Haar unitary in $\mathbf{SU}(D)$. 
Since $f$ has bidegree $(d-1, 1)$, expanding $f\bigl(U,V)$ in monomials of $x$ and $z$ gives
\[
f(U, V) = \sum_{\abs{\alpha} = d} \Bigl(\sum_{j=1}^D c_{\alpha, j}(A, B)\, x_j\Bigr) z^\alpha,
\]
where the sum over $\alpha \in \mathbb{Z}_{\ge 0}^D$ runs over total degree $d$, and, importantly, for each $\alpha$ only indices $j$ with $\alpha_j \ge 1$ can appear (so there are at most $d$ nonzero terms in the inner sum). 
Setting $x = (1, \dots, 1)$ gives 
\begin{equation*}
    f(U, U) = \sum_{\abs{\alpha} = d} \bigl(\sum_{j=1}^D c_{\alpha, j}(A, B)\bigr) z^\alpha.
\end{equation*}
By orthonormality of the monomials $z^\alpha$ on $T_D$,
\[
\begin{aligned}
\E_U \abs{f(U, U)}^2 &= \E_{A, B} \sum_{\abs{\alpha} = d} \Bigl|\sum_{j=1}^D c_{\alpha, j}(A, B)\Bigr|^2, \\
\E_{U, V} \abs{f(U, V)}^2 &= \E_{A, B} \sum_{\abs{\alpha} = d} \E_x \Bigl|\sum_{j=1}^D c_{\alpha, j}(A, B)\, x_j\Bigr|^2.
\end{aligned}
\]

It therefore suffices to show that for every vector $v = (v_1, \dots, v_D) \in \mathbb{C}^D$ with at most $d$ nonzero coordinates,
\[
\Bigl|\sum_{j=1}^D v_j\Bigr|^2 \le d^2\, \E_x \Bigl|\sum_{j=1}^D v_j x_j\Bigr|^2.
\]
Due to the symmetry in the distribution of $x$, the pairwise moments satisfy 
\begin{equation*}
    \E_x[\abs{x_j}^2] = 1,\quad \E_x[x_j \overline{x_l}] = \E_x[x_1 \overline{x_2}]\quad \forall j\neq l.
\end{equation*} 
Because $\sum_{j=1}^D x_j = \Tr(W)$ for a Haar unitary $W \in \mathbf{SU}(D)$ and $\E_W \abs{\Tr(W)}^2 = 1$ for $D \ge 2$, we have
\[
1 = \E_x \Bigl|\sum_{j=1}^D x_j\Bigr|^2 = D + D(D - 1)\, \E_x[x_1 \overline{x_2}],
\]
which implies $\E_x[x_1 \overline{x_2}] = -1/D$.
Consequently,
\[
\E_x \Bigl|\sum_{j=1}^D v_j x_j\Bigr|^2
= \sum_{j=1}^D \abs{v_j}^2 - \frac{1}{D} \sum_{j \neq l} v_j \overline{v_l}
= \Bigl(1 + \frac{1}{D}\Bigr) \sum_{j=1}^D \abs{v_j}^2 - \frac{1}{D} \Bigl|\sum_{j=1}^D v_j\Bigr|^2.
\]
Since $v$ has at most $\ell \coloneqq \min(d, D)$ nonzero coordinates, Cauchy--Schwarz gives $\abs{\sum_j v_j}^2 \le \ell \sum_j \abs{v_j}^2$, so
\[
\E_x \Bigl|\sum_{j=1}^D v_j x_j\Bigr|^2
\ge \frac{D + 1 - \ell}{D \ell} \Bigl|\sum_{j=1}^D v_j\Bigr|^2
\ge \frac{1}{d^2} \Bigl|\sum_{j=1}^D v_j\Bigr|^2.
\]
This completes the proof.
\end{proof}

\begin{lemma}\label{lem:bw-one-copy}
Let $\mathcal B$ be a partition of the register into blocks and let $\xi$ be the distribution of $LUR$, where $U=\bigotimes_{B\in\mathcal B} U_B$ has independent Haar factors on the blocks and is independent of $(L,R)$.
Then for $d\ge1$,
\[
K_d(\xi)\le d^{2|\mathcal B|}K_{d-1}(\xi).
\]
\end{lemma}
\begin{proof}
Fix $q \in \operatorname{Poly}_d(N)$ with $\norm{q}_\eta = 1$, and let 
\begin{equation*}
    q^{[1]}(X, Y) = [\lambda^1]\, q(X + \lambda Y)
\end{equation*}
be its first-order polarization (as defined in \cref{eq:polarization}), so that $q^{[1]}(X, X) = d\, q(X)$.
Conditional on $(L, R)$, the map $\tilde{f}_{L, R}(U, V) \coloneqq q^{[1]}(LUR, LVR)/d$ satisfies $\tilde{f}_{L, R}(U, U) = q(LUR)$ and has bidegree $(d - 1, 1)$ in each block factor $(U_B, V_B)$.
Applying \cref{lem:bw-diag-decouple} sequentially to each block $B \in \mathcal{B}$ decouples the two arguments at cost $d^{2|\mathcal{B}|}$:
\[
\E_U \abs{q(LUR)}^2 = d^{-2} \E_U \abs{q^{[1]}(LUR, LUR)}^2 \le d^{2|\mathcal{B}| - 2}\, \E_{U, V} \abs{q^{[1]}(LUR, LVR)}^2,
\]
where $V = \bigotimes_{B \in \mathcal{B}} V_B$ is an independent copy of $U$. 

Because the second argument of $q^{[1]}$ has degree $1$ and the product Haar distribution is an exact $1$-design, we may replace $LVR$ by an independent global Haar unitary $U_2 \sim \eta$.
Averaging over $(L, R)$ and applying the $h = 1$ case of \cref{eq:polarization_finish} gives
\[
\E_{X \sim \xi} \abs{q(X)}^2
\le d^{2|\mathcal{B}| - 2}\, \E_{X_1 \sim \xi,\, U_2 \sim \eta} \abs{q^{[1]}(X_1, U_2)}^2
\le d^{2|\mathcal{B}|} K_{d-1}(\xi).
\]
Taking the supremum over $q$ proves the lemma.
\end{proof}

\subsection{Replace Coarse Blocks by Haar}\label{app:bw-block-conversion}

We bound the cost of replacing each coarse block by the exact Haar block.
\begin{lemma}\label{lem:bw-block-conversion}
Let $1 \le d \le k$ and $s \ge 1$.
Let $B$ be a coarse block containing $r \ge 1$ fine blocks, and let $P_B$, $P_{B, s}$, and $F_B \coloneqq \prod_{\substack{I\text{ fine}\\ I \subseteq B}} P_I$ be the corresponding projector defined for $d$-copies of $B$. 
Let $\mathcal{CJ}(\cdot)$ denote the Choi reshuffling\footnote{We slightly abuse notation so that when $\Mom_\xi$ is the moment operator of a distribution $\xi$, $\mathcal{CJ}(\Mom_\xi)$ is the Choi matrix of the twirl channel $\Phi_\xi$.}.
Then there exist a constant $\Lambda$ such that
\begin{align}
&-\Lambda \mathcal{CJ}(P_B) \preceq \mathcal{CJ}(P_{B, s} F_B) \preceq \Lambda \mathcal{CJ}(P_B), \notag\\
&\Lambda \leq \exp\bigl(C (r - 1) \min(s, d) \log(ed)\bigr), \label{eq:bw-block-conversion}
\end{align}
where $C > 0$ is an absolute constant.
\end{lemma}
\begin{proof}
When $r = 1$, we have $F_B = P_B$ and $P_{B, s} F_B = P_B$, so \cref{eq:bw-block-conversion} holds with $\Lambda = 1$.
In the following we assume $r \ge 2$.
Write $D \coloneqq 2^{|B|}$ for the Hilbert-space dimension of $B$, let $\eta_B$ be the Haar measure on $\mathbf{SU}(D)$, and let $\eta_K$ be the product of the Haar measures on the $r$ fine blocks inside $B$.

When $d \le s$, we have $P_{B,s} = I$, so $P_{B,s} F_B = F_B$ is the moment operator of $\eta_K$.
Applying \cref{lem:bw-one-copy} $d$ times gives $K_d(\eta_K) \le (d!)^{2r}$, i.e., $0 \preceq \mathcal{CJ}(F_B) \preceq (d!)^{2r} \mathcal{CJ}(P_B)$.
Since $d! \le d^d$ and $r \le 2(r-1)$, \cref{eq:bw-block-conversion} follows.

Now assume $s < d \le k$.
Define the signed measure by convolution $\nu \coloneqq (\kappa\, d\eta_B) * \eta_K$ on $\mathbf{SU}(D)$, where
\[
\kappa(U) \coloneqq \sum_{\pi} d_\pi \overline{\chi_\pi(U)},
\]
with $\pi$ running over the irreducible representations of $\mathbf{SU}(D)$ of least balanced degree at most $s$. 
This set of representations is closed under taking duals, so $\kappa$ is real-valued, and every such $\pi$ occurs in $(\mathbb{C}^D)^{\otimes s} \otimes \overline{(\mathbb{C}^D)^{\otimes s}}$, giving 
\begin{equation*}
    \sum_\pi d_\pi \le D^{2s},\quad \abs{\kappa(U)} \le \sum_\pi d_\pi^2 \le D^{4s}.
\end{equation*}
By Schur orthogonality, 
\begin{equation*}
    \int_{\mathbf{SU}(D)} \kappa(U)(U^{\otimes m} \otimes \bar{U}^{\otimes m})\, d\eta_B(U) = P_{B, s}^{(m)}.
\end{equation*} for every $m \ge 1$, where the superscript $(m)$ denotes the corresponding operator on $m$ copies of $B$.
Convolving with $\eta_K$ multiplies on the right by $F_B^{(m)}$, so the $m$-th moment operator of $\nu$ is $Q_m \coloneqq P_{B, s}^{(m)} F_B^{(m)}$ for every $m \ge 1$.
Since convolving with the probability measure $\eta_K$ does not increase the $\infty$-norm of the density, we have
\[
\norm*{\frac{d\nu}{d\eta_B}}_\infty \le \norm{\kappa}_\infty \le D^{4s}.
\]

For each $s \le j \le d$, let $\Lambda_j$ be the smallest constant such that
\[
\abs{\int_{\mathbf{SU}(D)} \abs{q(U)}^2\, d\nu(U)} \le \Lambda_j \norm{q}_{\eta_B}^2
\qquad \text{for all } q \in \operatorname{Poly}_j(D).
\]
By \cref{lem:choi_poly}, this is equivalent to $-\Lambda_j \mathcal{CJ}(P_B^{(j)}) \preceq \mathcal{CJ}(Q_j) \preceq \Lambda_j \mathcal{CJ}(P_B^{(j)})$, so it suffices to show $\log \Lambda_d \le C(r - 1) s \log(ed)$.

If $D < C_0 (1 + d)^2$ (for an absolute constant $C_0$ chosen below), the density bound immediately gives $\abs{\int \abs{q}^2\, d\nu} \le D^{4s} \norm{q}_{\eta_B}^2$ for every $q \in \operatorname{Poly}_d(D)$, so $\Lambda_d \le D^{4s}$ and $\log \Lambda_d \le 4s \log D \le C(r - 1) s \log(ed)$.

Assume finally that $D \ge C_0 (1 + d)^2$.
By the $d \le s$ argument above, we already have the base bound $\Lambda_s \le (s!)^{2r}$.
We will prove a one-step recursion
\[
\Lambda_j \le \frac{j + 1/2}{j - s - 1/2}\, \Lambda_{j-1}
\qquad (s < j \le d).
\]
Fix $j$.
Because $Q_j \succeq 0$, the polar-decomposition argument of \cref{lem:polar_cs} (with $Q_j$ in place of $\Mom_\xi - P_{[n]}$) shows that $\Lambda_j$ is attained at $q = q_X$ for some $X \in \mathcal{A}_j(B) \coloneqq \mathrm{span}\{U^{\otimes j} : U \in \mathbf{SU}(D)\}$ with $X \succeq 0$ and $\norm{q_X}_{\eta_B} = 1$.
Consider the first-order polarization of $q_X$
\[
q_X^{[1]}(U, V) = [\lambda]q_X(U+\lambda V) = \sum_{u=1}^j \Tr\bigl(X^* (U^{\otimes(u-1)} \otimes V \otimes U^{\otimes(j-u)})\bigr).
\]
For each fixed $V \in \mathbf{SU}(D)$, the polynomial $U \mapsto q_X^{[1]}(U, V)$ lies in $\operatorname{Poly}_{j-1}(D)$.
Applying the definition of $\Lambda_{j-1}$ for each $V$ and averaging over $V \sim \eta_B$ gives
\begin{equation}\label{eq:bw-pol-nu}
\int_{\mathbf{SU}(D)} \E_{V \sim \eta_B} \abs{q_X^{[1]}(U, V)}^2\, d\nu(U)
\le \Lambda_{j-1} \int_{\mathbf{SU}(D)} \E_{V \sim \eta_B} \abs{q_X^{[1]}(U, V)}^2\, d\eta_B(U).
\end{equation}

We evaluate $\E_{V \sim \eta_B} \abs{q_X^{[1]}(U, V)}^2$ for fixed $U \in \mathbf{SU}(D)$.
On $(\mathbb{C}^D)^{\otimes j} \otimes \overline{(\mathbb{C}^D)^{\otimes j}}$, use subscripts $u$ and $v$ to index the $u$-th component of $(\mathbb{C}^D)^{\otimes j}$ and the $v$-th component of $\overline{(\mathbb{C}^D)^{\otimes j}}$.
For each $1 \le u, v \le j$, let $\ket{\Omega_{B, u, v}} \coloneqq D^{-1/2} \sum_{x=1}^D \ket{x}_u \otimes \ket{x}_v$ and $\Omega_{B, u, v} \coloneqq \ket{\Omega_{B, u, v}}\bra{\Omega_{B, u, v}} \otimes I$ (acting as the identity on the remaining $2j - 2$ components), and set $T_j \coloneqq \sum_{u, v = 1}^j \Omega_{B, u, v}$.
Now expand $\abs{q_X^{[1]}(U, V)}^2$ as a double sum over $1 \le u, v \le j$.
Averaging the $(u, v)$ term over $V \sim \eta_B$ replaces $V_u \otimes \bar{V}_v$ by $\E_{V \sim \eta_B}[V_u \otimes \bar{V}_v] = \ket{\Omega_{B, u, v}}\bra{\Omega_{B, u, v}}$.
Since $(U_u \otimes \bar{U}_v)\ket{\Omega_{B, u, v}} = \ket{\Omega_{B, u, v}}$, we can insert $U_u \otimes \bar{U}_v$ in front of this projection, turning the $(u, v)$ term into $\Tr\bigl((X \otimes \bar{X})(U^{\otimes j} \otimes \bar{U}^{\otimes j}) \Omega_{B, u, v}\bigr)$.
Summing over $u, v$ yields
\[
\E_{V \sim \eta_B} \abs{q_X^{[1]}(U, V)}^2 = \Tr\bigl((X \otimes \bar{X}) (U^{\otimes j} \otimes \bar{U}^{\otimes j}) T_j\bigr).
\]
Substituting this identity into \cref{eq:bw-pol-nu} and integrating against $d\nu(U)$ on the left and $d\eta_B(U)$ on the right gives
\[
\Tr\bigl((X \otimes \bar{X}) Q_j T_j\bigr) \le \Lambda_{j-1} \Tr\bigl((X \otimes \bar{X}) P_B^{(j)} T_j\bigr).
\]

In \cref{lem:bw-bell-sum} of \cref{app:spectral-gap}, we show that on every irreducible subspace of $\mathbf{SU}(D)$ of least balanced degree $g \ge 0$, the operator $T_j - (j - g)I$ has norm $O(j^2 / D)$, which is at most $1/2$ for $C_0$ sufficiently large (recall $D \ge C_0(1+d)^2$). 
Since $T_j$ commutes with $U^{\otimes j} \otimes \bar{U}^{\otimes j}$ for all $U \in \mathbf{SU}(D)$, it commutes with both $Q_j$ and $P_B^{(j)}$.
Moreover, the range of $Q_j = P_{B, s}^{(j)} F_B^{(j)}$ lies in the sum of irreducible subspaces of least balanced degree at most $s$, while $P_B^{(j)}$ projects onto the trivial ($g = 0$) subspace.
Hence
\[
Q_j T_j \succeq (j - s - 1/2) Q_j,
\qquad
P_B^{(j)} T_j \preceq (j + 1/2) P_B^{(j)}.
\]
Because $X \otimes \bar{X} \succeq 0$, $\Tr((X \otimes \bar{X}) Q_j) = \Lambda_j$, and $\Tr((X \otimes \bar{X}) P_B^{(j)}) = \norm{q_X}_{\eta_B}^2 = 1$, it follows that $(j - s - 1/2)\Lambda_j \le (j + 1/2)\Lambda_{j-1}$, proving the one-step recursion.

Finally, for every $s < j \le d$, using $\log(1 + x) \le x$ and $j - s - 1/2 \ge (j - s)/2$ gives
\[
\log \Lambda_j - \log \Lambda_{j-1}
\le \log \frac{j + 1/2}{j - s - 1/2}
= \log\Bigl(1 + \frac{s + 1}{j - s - 1/2}\Bigr)
\le \frac{2(s + 1)}{j - s}.
\]
Summing from $j = s + 1$ to $d$ and substituting $\Lambda_s \le (s!)^{2r}$ yields $\log \Lambda_d \le \log \Lambda_s + 2(s + 1) \sum_{m=1}^{d-s} \frac{1}{m} \le C(r - 1) s \log(ed)$, completing the proof.
\end{proof}

\subsection{Proof of Proposition~\ref{prop:bw-deletion}}
\begin{proof}[Proof of \cref{prop:bw-deletion}]
For each coarse block $B$, let $r_B \ge 1$ be the number of fine blocks inside $B$, so $\sum_B (r_B - 1) = f - a$.
Applying \cref{lem:bw-block-conversion} to each factor of $Q_{\mathcal{P}} = \prod_{B} (P_{B, s} F_B)$, taking the tensor product of the resulting two-sided Choi bounds, and conjugating the corresponding moment operators by $\Mom^\ell$ gives
\[
K_d(\mathcal{P}, \ell)
\le \exp\Bigl(C \min(s, d) \log(ed) \sum_{B\text{ coarse}} (r_B - 1)\Bigr) K_d(\mathcal{P}^\flat, \ell)
\le \exp\bigl(C s(f - a) \log(ed)\bigr) K_d(\mathcal{P}^\flat, \ell).
\]
Next, if $a = 0$, then $Q_{\mathcal{P}^\flat} = P_{[n]}$ and $K_d(\mathcal{P}^\flat, \ell) = 1 = K_{d-h}(\mathcal{P}^\flat, \ell)$; if $a \ge 1$, there are $a + 1 \le 2a$ coarse blocks, so applying \cref{lem:bw-one-copy} $h$ times gives
\[
K_d(\mathcal{P}^\flat, \ell) \le d^{2(a+1)h} K_{d-h}(\mathcal{P}^\flat, \ell) \le \exp\bigl(4 h a \log(ed)\bigr)\, K_{d-h}(\mathcal{P}^\flat, \ell).
\]
Finally, since $P_B \preceq P_{B, s} F_B$ on every coarse block, we have $Q_{\mathcal{P}^\flat} \preceq Q_{\mathcal{P}}$ and hence $K_{d-h}(\mathcal{P}^\flat, \ell) \le K_{d-h}(\mathcal{P}, \ell)$.
Combining the three bounds yields \cref{eq:deletion-cuts}.
\end{proof}

\section{Shallow Unitary Designs with Ancillas}\label{app:shallow-ancilla}

In this appendix, we record a direct combination of existing results showing that, with arbitrary one- and two-qubit gates, all-to-all connectivity, and clean ancillas, relative $\varepsilon$-approximate unitary $k$-designs at inverse-polynomial error can be implemented in circuit depth $O(\log k + \log\log(n/\varepsilon))$.

We first record some results from previous literature as black-box inputs.

\begin{fact}[Gluing~{\cite[Lemmas~3 and~8]{SchusterHaferkampHuang}}]\label{fact:shh-gluing}
Let $X, Y, Z$ be disjoint qubit registers with $|Y| \ge b$, and suppose $k^2 \le 2^{b-1}$.
Let $U_{XY}$ and $U_{YZ}$ be independent relative approximate unitary $k$-designs on $XY$ and $YZ$ with relative errors $\varepsilon_{XY}$ and $\varepsilon_{YZ}$, respectively.
Then $U_{XY} U_{YZ}$ (and by symmetry $U_{YZ} U_{XY}$) forms a relative $\varepsilon$-approximate unitary $k$-design on $XYZ$ with
\[
1 + \varepsilon \le (1 + \varepsilon_{XY})(1 + \varepsilon_{YZ})\bigl(1 + 2 k^2 / 2^b\bigr).
\]
\end{fact}

\begin{fact}[Linear-depth unitary synthesis~{\cite[Theorem~1.2]{YuanZiZhang}}]\label{fact:yzz-synthesis}
For any $s \ge 1$ and $b \ge 0$, every $s$-qubit unitary $U \in \mathbf{U}(2^s)$ can be implemented exactly (restoring all ancillas to $\ket{0}$) using single-qubit and CNOT gates with $b$ clean ancillas in depth $O\bigl(s + 4^s / (s + b)\bigr)$.
In particular, depth $O(s)$ is achieved with $b = O(4^s / s)$ clean ancillas.
\end{fact}

\begin{fact}[magic-augmented unitary designs~{\cite[Theorem~2]{LiuHelsen}}]\label{fact:lh-clifford}
Let $k \ge 2$, $\ell \ge \lceil 8 \log_2 k \rceil$, and let $m$ be a multiple of $\ell$ satisfying $k \le m - 1$.
Let $C_m$ be a uniformly random $m$-qubit Clifford unitary, and let $V_j, W_j \in \mathbf{U}(2^\ell)$ ($1 \le j \le m/\ell$) be independent relative $\varepsilon''$-approximate unitary $k$-designs with $\varepsilon'' \le 2^{-2\ell k}$ (in particular, exact Haar-random $\ell$-qubit unitaries).
Then the $m$-qubit ensemble
\[
U = \left(\bigotimes_{j=1}^{m/\ell} V_j\right) C_m \left(\bigotimes_{j=1}^{m/\ell} W_j\right)
\]
forms a relative $\delta$-approximate unitary $k$-design with $\delta \le 2^{-c_1 m + c_2 k}$ for absolute constants $c_1, c_2 > 0$.
\end{fact}

\begin{fact}[Log-depth Clifford synthesis~{\cite[Corollary~1.2]{JiangEtAl}}]\label{fact:jiang-clifford}
For any $m \ge 1$ and $b \ge 0$, every $m$-qubit Clifford unitary can be implemented exactly using one- and two-qubit gates with $b$ clean ancillas in depth 
\begin{equation*}
    O\left(\max\Big\{\log m,\ \frac{m^2}{(m+b)\log(m+b)}\Big\}\right).
\end{equation*}
In particular, depth $O(\log m)$ is achieved with $b = m^2$ clean ancillas.
\end{fact}

Now we provide a circuit construction with optimal depth.

\begin{theorem}[Shallow relative $k$-designs with clean ancillas]\label{thm:shallow-ancilla-designs}
Fix $\alpha > 0$.
For all sufficiently large $n$, every $k \ge 2$, and every $n^{-\alpha} \le \varepsilon < 1$, there exists an ensemble $\mu$ on $\mathbf{U}(2^n)$ that forms a relative $\varepsilon$-approximate unitary $k$-design, such that every circuit in the support of $\mu$ uses one- and two-qubit gates with clean ancillas and has depth
\[
D = O_\alpha\bigl(\min\{n,\,\log k + \log\log(n/\varepsilon)\}\bigr).
\]
\end{theorem}

\begin{figure}[htbp]
\centering
\begin{tikzpicture}[
    >=Stealth,
    patch1/.style={rectangle, draw=blue!75!black, fill=blue!12, thick, rounded corners=2.5pt, align=center, font=\small},
    patch2/.style={rectangle, draw=teal!75!black, fill=teal!12, thick, rounded corners=2.5pt, align=center, font=\small},
    patch3/.style={rectangle, draw=orange!80!black, fill=orange!12, thick, dashed, rounded corners=2.5pt, align=center, font=\small},
    haar/.style={rectangle, draw=blue!75!black, fill=blue!12, thick, rounded corners=2pt, align=center, font=\scriptsize},
    cliff/.style={rectangle, draw=teal!75!black, fill=teal!12, thick, rounded corners=2.5pt, align=center, font=\small},
    wire/.style={draw=gray!55, line width=0.5pt},
    lbl/.style={font=\footnotesize\sffamily, text=black!80}
]

\begin{scope}[xshift=0cm, yshift=0cm]
    \foreach \y in {3.00, 3.175, 3.35, 2.20, 2.375, 2.55, 1.40, 1.575, 1.75, 0.60, 0.775, 0.95} {
        \draw[wire] (0.55,\y) -- (6.35,\y);
    }
    \foreach \y in {0.05, 0.20} {
        \draw[wire] (0.55,\y) -- (6.35,\y);
    }

    \node[font=\footnotesize, anchor=east] at (0.45, 3.175) {$B_1$};
    \node[font=\footnotesize, anchor=east] at (0.45, 2.375) {$B_2$};
    \node[font=\footnotesize, anchor=east] at (0.45, 1.575) {$B_3$};
    \node[font=\footnotesize, anchor=east] at (0.45, 0.775) {$B_4$};
    \node[font=\footnotesize, anchor=east] at (0.45, 0.125) {$R$};

    \draw[decorate, decoration={brace, amplitude=3pt}, gray!70!black]
        (-0.22, 2.85) -- (-0.22, 3.50) node[midway, left=3pt, font=\scriptsize] {$b$};
    \draw[decorate, decoration={brace, amplitude=2.5pt}, gray!70!black]
        (-0.22, -0.05) -- (-0.22, 0.30) node[midway, left=3pt, font=\scriptsize] {$<b$};

    \draw[dotted, gray!80, thick] (0.55, 0.375) -- (6.35, 0.375);

    \draw[patch1] (1.05, 2.05) rectangle (2.45, 3.50) node[pos=0.5] {$2b$};
    \draw[patch1] (1.05, 0.45) rectangle (2.45, 1.90) node[pos=0.5] {$2b$};

    \draw[patch2] (2.95, 1.25) rectangle (4.35, 2.70) node[pos=0.5] {$2b$};

    \draw[patch3] (4.85, -0.05) rectangle (6.25, 1.40) node[pos=0.5] {$2b$};

    \draw[decorate, decoration={brace, amplitude=3.5pt}, orange!80!black]
        (6.48, 1.40) -- (6.48, 0.375) node[midway, right=4pt, font=\scriptsize, text=orange!70!black, align=left] {overlap\\$\ge b$};

    \node[lbl] at (1.75, 3.85) {Round 1};
    \node[lbl] at (3.65, 3.85) {Round 2};
    \node[lbl] at (5.55, 3.85) {Tail (if $b \nmid n$)};

    \node[font=\footnotesize, anchor=north] at (3.55, -0.45) {(a) Blocked brickwall on $n$ qubits};
\end{scope}

\begin{scope}[xshift=8.55cm, yshift=0cm]
    \foreach \y in {3.22, 3.10, 2.98, 2.42, 2.30, 2.18, 1.62, 1.50, 1.38, 0.82, 0.70, 0.58} {
        \draw[wire] (0.0,\y) -- (5.5,\y);
    }

    \foreach \idx/\yc in {1/3.10, 2/2.30, 3/1.50, 4/0.70} {
        \draw[haar] (0.45, \yc-0.30) rectangle (1.35, \yc+0.30) node[pos=0.5] {$W_{\idx}$};
    }

    \draw[cliff] (2.05, 0.40) rectangle (3.45, 3.40) node[pos=0.5] {$C_m$};

    \foreach \idx/\yc in {1/3.10, 2/2.30, 3/1.50, 4/0.70} {
        \draw[haar] (4.15, \yc-0.30) rectangle (5.05, \yc+0.30) node[pos=0.5] {$V_{\idx}$};
    }

    \draw[decorate, decoration={brace, amplitude=3pt}, gray!70!black]
        (-0.12, 2.80) -- (-0.12, 3.40) node[midway, left=3pt, font=\scriptsize] {$\ell$};
    \draw[decorate, decoration={brace, amplitude=4pt}, gray!70!black]
        (5.62, 3.40) -- (5.62, 0.40) node[midway, right=4pt, font=\scriptsize] {$2b$};

    \node[lbl, align=center] at (0.90, 3.85) {Haar ($\ell$)};
    \node[lbl, align=center] at (2.75, 3.85) {Clifford ($2b$)};
    \node[lbl, align=center] at (4.60, 3.85) {Haar ($\ell$)};

    \node[font=\scriptsize, text=blue!75!black] at (0.90, 0.05) {$O(\log k)$};
    \node[font=\scriptsize, text=teal!75!black] at (2.75, 0.05) {$O(\log m)$};
    \node[font=\scriptsize, text=blue!75!black] at (4.60, 0.05) {$O(\log k)$};

    \node[font=\footnotesize, anchor=north] at (2.75, -0.45) {(b) Local $2b$-qubit patch ($k < \sqrt{n}$)};
\end{scope}
\end{tikzpicture}
\caption{Blocked brickwall construction for \cref{thm:shallow-ancilla-designs}. (a) Two brickwall rounds of $2b$-qubit patches on consecutive $b$-qubit cells, plus an optional final patch if $b \nmid n$. (b) Local $2b$-qubit magic-augmented patch (\cref{fact:lh-clifford}) for $k < \sqrt{n}$.}\label{fig:blocked-brickwall}
\end{figure}
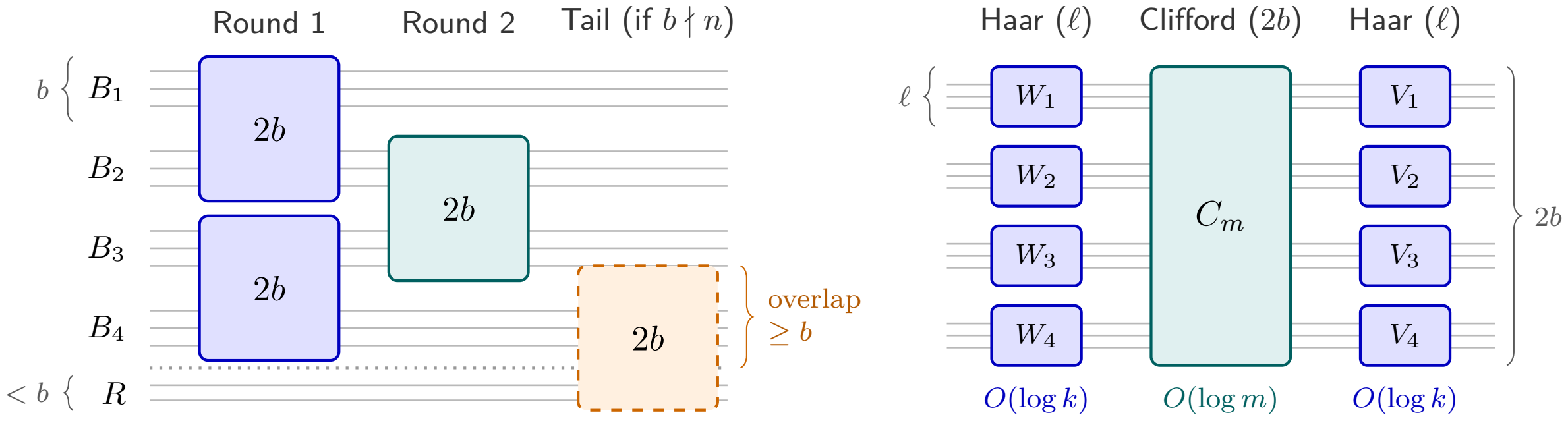

\begin{proof}
We first note that, following~\cite{SchusterHaferkampHuang}, iterating \cref{fact:shh-gluing} glues any two-round blocked brickwall of independent relative $\delta_{\mathrm{loc}}$-approximate $k$-designs on consecutive cells $B_1, \dots, B_r$ of size at least $b$ each, together with an optional third-round patch covering a remainder $R = [n] \setminus \bigcup_{i=1}^r B_i$ that overlaps $\bigcup_{i=1}^r B_i$ on at least $b$ qubits (\cref{fig:blocked-brickwall}(a)).
Specifically, as long as $k^2 \le 2^{b-1}$, gluing all $M \le n$ patches produces a relative $\varepsilon_{\mathrm{tot}}$-approximate $k$-design on $[n]$ with
\[
1 + \varepsilon_{\mathrm{tot}} \le (1 + \delta_{\mathrm{loc}})^M \bigl(1 + 2 k^2 / 2^b\bigr)^{M - 1}.
\]
In particular, the condition
\begin{equation}\label{eq:gluing-suff}
\delta_{\mathrm{loc}} \le \frac{\varepsilon}{4n}
\qquad\text{and}\qquad
\frac{2 k^2}{2^b} \le \frac{\varepsilon}{4n}
\end{equation}
will automatically imply $k^2 \le 2^{b-1}$ and $\varepsilon_{\mathrm{tot}} \le \varepsilon$ for $\varepsilon \in (0, 1)$, hence guarantees a relative $\varepsilon$-approximate $k$-design on $[n]$.

We now apply this construction in two regimes of $k$, differing only in the choice of cell size $b$ and how each $2b$-qubit patch is implemented.
For any $b \le n/2$, we set $r \coloneqq \lfloor n/b \rfloor \ge 2$, partition the first $rb$ qubits into $r$ consecutive cells of size $b$, and apply the two-round blocked brickwall of $2b$-qubit patches on $[rb]$, followed (if $rb < n$) by one additional $2b$-qubit patch on the last $2b$ qubits (\cref{fig:blocked-brickwall}(a)).

\paragraph{Case 1: $k \ge \sqrt{n}$.}
Set $b \coloneqq \lceil \log_2(8 n k^2 / \varepsilon) \rceil = \lceil \log_2(n/\varepsilon) + 2\log_2 k + 3 \rceil$.
If $n < 2b$, we sample a single exact Haar-random unitary on all $n$ qubits, which by \cref{fact:yzz-synthesis} has depth $O(n) = O(b)$.
If $n \ge 2b$, we use the blocked brickwall above with exact Haar-random $2b$-qubit patches ($\delta_{\mathrm{loc}} = 0$), which satisfies \eqref{eq:gluing-suff} by the choice of $b$.
Implementing the disjoint patches in parallel within each round via \cref{fact:yzz-synthesis} takes depth $O(b)$.

In both subcases, the depth is
\begin{equation*}
    D = O(\min\{n,\, \log k + \log(n/\varepsilon)\}).
\end{equation*}
Since $k \ge \sqrt{n}$ and $\varepsilon \ge n^{-\alpha}$, we get $\log(n/\varepsilon) \le (\alpha + 1)\log n \le 2(\alpha + 1)\log k$, and hence
\begin{equation*}
    D = O_\alpha(\min\{n,\,\log k\}).
\end{equation*}
(The same bound holds whenever $\log(n/\varepsilon) = O_\alpha(\log k)$, and a single global Haar gate suffices at any precision when $\log k = \Omega(n)$.)

\paragraph{Case 2: $k < \sqrt{n}$.}
Set $\ell \coloneqq \lceil 8 \log_2 k \rceil$, and let $b$ be the smallest multiple of $\ell$ such that $b \ge A\bigl(k + \log(n/\varepsilon)\bigr)$ for a sufficiently large absolute constant $A \ge 1$.
Since $k < \sqrt{n}$ and $\log(n/\varepsilon) \le (\alpha + 1)\log n$, we have $2b \le n$ for all sufficiently large $n$, with $\ell \mid 2b$ and $k \le 2b - 1$.
We use the same blocked brickwall, instantiating each $2b$-qubit patch by the magic-augmented ensemble of \cref{fact:lh-clifford} with exact Haar-random $\ell$-qubit layers (\cref{fig:blocked-brickwall}(b)).
Since $2b \ge 2A\bigl(k + \log(n/\varepsilon)\bigr)$, choosing $A$ sufficiently large ensures both
\[
\delta_{\mathrm{loc}} \le 2^{-2 c_1 b + c_2 k} \le \frac{\varepsilon}{4n}
\qquad\text{and}\qquad
\frac{2 k^2}{2^b} \le \frac{\varepsilon}{4n},
\]
so \eqref{eq:gluing-suff} holds and the global ensemble is a relative $\varepsilon$-approximate $k$-design on $[n]$.
By \cref{fact:yzz-synthesis}, each parallel layer of $\ell$-qubit Haar gates has depth $O(\ell) = O(\log k)$; by \cref{fact:jiang-clifford}, the $2b$-qubit Clifford gate $C_{2b}$ has depth $O(\log b) = O\bigl(\log k + \log\log(n/\varepsilon)\bigr)$.
Since there are at most three parallel rounds of patches, the total depth is $O\bigl(\log k + \log\log(n/\varepsilon)\bigr)$.

\end{proof}

\bibliographystyle{alpha-doi-arxiv}
\bibliography{references}

\end{document}